\documentclass[11pt]{article}

\usepackage[T1]{fontenc}
\usepackage[utf8]{inputenc}
\usepackage{lmodern}
\usepackage{amsmath,amssymb,amsthm,mathtools}
\usepackage[margin=1in]{geometry}
\usepackage{microtype}
\usepackage{xspace}
\usepackage{booktabs,tabularx,array}
\usepackage{graphicx}
\usepackage{placeins}
\usepackage{caption}
\usepackage{subcaption}
\usepackage{algorithm}
\usepackage{algpseudocode}
\usepackage{tikz}
\usetikzlibrary{arrows.meta,calc,fit,positioning,shapes.geometric,decorations.pathreplacing}
\usepackage{xcolor}
\usepackage[numbers,square,sort&compress]{natbib}
\usepackage{hyperref}
\usepackage[nameinlink,capitalise,noabbrev]{cleveref}

\hypersetup{
  colorlinks=true,
  linkcolor=blue,
  citecolor=red,
  urlcolor=blue,
  pdftitle={Fully Dynamic Huffman Coding in Truly Sublinear Time}
}

\newtheorem{theorem}{Theorem}[section]
\newtheorem{lemma}[theorem]{Lemma}

\newtheorem{corollary}[theorem]{Corollary}
\newtheorem{observation}[theorem]{Observation}

\newtheorem*{maininformal}{Theorem~\ref{thm:main}}

\theoremstyle{definition}
\newtheorem{definition}[theorem]{Definition}
\newtheorem{remark}[theorem]{Remark}
\newtheorem{example}[theorem]{Example}

\newcommand{\softO}{\widetilde{O}}
\newcommand{\Naturals}{\mathbb{N}}
\newcommand{\MinimumEncodedLength}{\mu}
\newcommand{\Snap}[1]{\overline{#1}}          
\newcommand{\nbar}{\bar{n}}
\newcommand{\low}{\operatorname{\mathsf{low}}}          
\newcommand{\high}{\operatorname{\mathsf{high}}}        
\newcommand{\opt}{\operatorname{\mathsf{opt}}}          
\newcommand{\core}{\operatorname{\mathsf{core}}}        
\newcommand{\cost}{\operatorname{\mathsf{cost}}}
\newcommand{\width}{\operatorname{\mathsf{width}}}
\newcommand{\Tag}{\operatorname{\mathsf{tag}}}
\newcommand{\pkg}{\operatorname{\mathsf{pkg}}}
\newcommand{\fresh}{\operatorname{\mathsf{fresh}}}
\newcommand{\pairs}{\operatorname{\mathsf{pairs}}}
\newcommand{\merge}{\operatorname{\mathsf{merge}}}
\newcommand{\MPC}{\textsf{MPC}\xspace}
\newcommand{\why}[1]{\text{\small(#1)}}

\allowdisplaybreaks

\title{Fully Dynamic Huffman Coding in Truly Sublinear Time}
\author{Masoud Seddighin\footnote{Tehran Institute of Advanced Studies} \and Saeed Seddighin}
\date{}

\begin{document}

\maketitle

\begin{abstract}
Huffman coding takes the frequencies of the characters of a text and finds a prefix-free binary code that makes the encoded text as short as possible. We study the dynamic version of this problem: frequencies are inserted and deleted one at a time, and after every change we must report the length of an optimal encoding. Running Huffman's algorithm again after each change takes linear time. We give the first algorithms that do this in truly sublinear time. Let $n$ be the number of frequencies.
\begin{itemize}
\item If the frequencies are polynomially bounded in $n$, our algorithm handles every change exactly in $\softO(n^{3/4})$ amortized time.
\item If the frequencies are not polynomially bounded, our algorithm handles every change exactly in $\softO(n^{0.9985})$ amortized time, regardless of how large the frequencies are.
\end{itemize}
\end{abstract}
\thispagestyle{empty}

\section{Introduction}
\label{sec:introduction}

Huffman coding is one of the oldest and most fundamental problems in computer science~\cite{huffman1952,cormen2009}. Given the frequencies of the characters of a text, the goal is to assign a binary codeword to each character so that no codeword is a prefix of another and the total encoded length of the text is minimized. Huffman coding is widely used in practical compression systems, including file compression.

The celebrated Huffman algorithm solves this problem with a remarkably simple greedy rule. It repeatedly takes the two smallest frequencies, merges them into a single node whose frequency is their sum, and puts this node back. When one node is left, the merges form a binary tree, and the codeword of a character is the sequence of left/right turns on the path from the root to its leaf. If the frequencies are given in sorted order, the algorithm runs in linear time~\cite{vanleeuwen1976}.

The frequencies that drive a compressor rarely stay fixed. A stream is compressed while its statistics evolve, and a collection of documents changes as documents are added and removed. From a theoretical point of view, Huffman coding belongs to a broader class of problems with simple and efficient static algorithms that become surprisingly hard in the dynamic setting. This class includes the longest increasing subsequence, distance to monotonicity, edit distance, longest common subsequence, and subset sum problems, which have all been studied in the dynamic setting~\cite{mitzenmacher2020,mitzenmacher2021erdos,kociumaka2021,gawrychowski2021,charalampopoulos2020,saleh2022}. Huffman coding has also recently been studied in the massively parallel computation (\MPC) model~\cite{seddighin2026mpc}, where its iterative nature is again the main obstacle.

In the fully dynamic version of the problem, we maintain a multiset $A$ of positive integer frequencies. An \emph{insertion} adds a frequency to $A$, and a \emph{deletion} removes one frequency from $A$. After every update we must report the optimal encoded length $\MinimumEncodedLength(A)$, that is, the smallest total length of an encoding with a prefix-free binary code. We write $n$ for the number of frequencies and $u$ for an upper bound on every frequency. The goal is to make the time per update truly sublinear in $n$.

The classical algorithm does not adapt well to this setting. Huffman's algorithm builds its tree through a long chain of dependent merges, and a single insertion or deletion can change the order of almost all of them. So the straightforward solution is to run Huffman's algorithm again after every update, which takes $\Omega(n)$ time. Several works handle changing frequencies in restricted ways. The dynamic Huffman coding algorithm of Knuth~\cite{knuth1985dynamic}, which builds on the adaptive schemes of Faller~\cite{faller1973} and Gallager~\cite{gallager1978} and was later refined by Vitter~\cite{vitter1987}, maintains an optimal tree when a single frequency changes by $+1$ or $-1$, in time proportional to the depth of its leaf. Inserting or deleting a frequency of value $x$ through such unit steps takes $\Omega(x)$ steps, which can be much larger than $n$. Cormack and Horspool~\cite{cormack1984adaptive} and El-Sonbaty and Belal~\cite{elsonbaty2005updating} also consider updating a Huffman code after a frequency changes, or after a frequency is inserted or deleted. Their algorithms are faster than rebuilding in special cases, such as small changes, but in general an update can take $\Omega(n)$ time or more. No algorithm with truly sublinear update time was known for inserting and deleting arbitrary frequencies.

To the best of our knowledge, we give the first algorithm that maintains the exact optimal cost under arbitrary insertions and deletions in truly sublinear amortized time, without restrictions on the frequencies.

\begin{maininformal}[restated informally]
There is an exact, deterministic algorithm for fully dynamic Huffman coding whose amortized time per insertion or deletion is $\softO(n^{0.9985})$, with no assumption on the size of the frequencies.
\end{maininformal}

We have not tried to optimize the exponent $0.9985$. If the frequencies are polynomially bounded in $n$, the same algorithm takes $\softO(n^{3/4})$ amortized time per insertion or deletion; more precisely, $O(n^{3/4}\log^6(nu))$. If, in addition, frequencies are only inserted, a simpler version of the algorithm takes $\softO(\sqrt n)$ amortized time per insertion (\cref{sec:warmup}).

In addition to the optimal cost, our algorithm can also report the code itself. After every update, it fixes one optimal prefix-free code, and at any point in time the codeword $c$ of any character in this code can be reported in $\softO(n^{0.991})+O(|c|)$ time, without increasing the update time. For polynomially bounded frequencies, a codeword can be reported in $O(\log n)$ time (\cref{sec:codewords}).

Our algorithm does not maintain a Huffman tree. Instead, it builds on the package-merge algorithm of Larmore and Hirschberg~\cite{larmore1990package}, which was designed for length-limited Huffman codes and characterizes optimal costs as prefix sums of a few sorted lists. Our use of this coin-collecting view, rather than the merge process, is in the spirit of the \MPC algorithm for Huffman coding of Seddighin and Seddighin~\cite{seddighin2026mpc}. Huffman coding has also been studied in other parallel models; see~\cite{teng1987,larmore1995,milidiu1999,berman2007} and the references therein. Our epoch-based rebuilding follows the block-based framework of Mitzenmacher and Seddighin~\cite{mitzenmacher2020}.

Large frequencies need one more idea. The depth of an optimal tree can be as large as $n-1$, for instance when the frequencies grow like the Fibonacci numbers, and the running time of the package-merge approach grows polynomially with this depth. For such frequencies we cut the computation of Huffman's algorithm into bands of values that communicate through short lists, and we handle the few bands with many frequencies by a new formula in which the input of a band appears only once. When the frequencies are polynomially bounded, there is only one band and it has no input, so this case is a special case of the general algorithm.

The rest of the paper is organized as follows. \Cref{sec:preliminaries} fixes notation, and \cref{sec:overview} gives an informal overview of our techniques. \Cref{sec:prefix-sums} reduces Huffman coding to prefix sums of the package-merge lists, and \cref{sec:oracle} builds a fast oracle for cheapest coin selections over a fixed set of coins. \Cref{sec:warmup} handles polynomially bounded frequencies that are only inserted, as a warm-up. \Cref{sec:deletions,sec:analysis} handle polynomially bounded frequencies with insertions and deletions. Finally, \cref{sec:value-bands,sec:static-bands,sec:prefix-paths,sec:fast-paths,sec:unbounded-analysis} handle frequencies of arbitrary size and prove \cref{thm:main}, and \cref{sec:codewords} shows how to report codewords.

\section{Preliminaries}
\label{sec:preliminaries}

Let $A$ be a multiset of $n$ positive integer frequencies. We always write it in sorted order,
\[
  A=(f_1,f_2,\dots,f_n),\qquad f_1\le f_2\le\dots\le f_n,
\]
and we think of $f_i$ as the frequency of one character of the text. Equal values are different elements of $A$: $f_i$ and $f_{i'}$ with $i\ne i'$ belong to different characters even if $f_i=f_{i'}$. Among equal values we fix the order once and for all (for example, by the time of insertion), so the sorted order is always well defined. In the dynamic setting, indices refer to the \emph{current} sorted order. An insertion or a deletion shifts the indices of all larger frequencies by one, so an index is only meaningful between two updates. A deletion names the element to be removed, for example by its character.

A \emph{prefix-free code} assigns a binary codeword to every index $i$ so that no codeword is a prefix of another. If $f_i$ receives a codeword of length $d_i$, the encoded length is $\sum_{i=1}^nf_i\,d_i$. We write $\MinimumEncodedLength(A)$ for the smallest encoded length over all prefix-free codes, and set $\MinimumEncodedLength(A)=0$ when $n\le1$. By the Kraft--McMillan inequality~\cite{kraft1949,mcmillan1956}, positive integers $d_1,\dots,d_n$ are the lengths of a prefix-free code if and only if $\sum_{i=1}^n2^{-d_i}\le1$. Therefore
\begin{equation}
\label{eq:kraft}
  \MinimumEncodedLength(A)=\min\Big\{\sum_{i=1}^nf_i\,d_i \;:\; d_i\in\Naturals \text{ and } \sum_{i=1}^n2^{-d_i}\le 1\Big\}.
\end{equation}
The lengths in a Huffman tree are the depths of its leaves, so we also call $d_i$ the \emph{depth} of $f_i$. With this notation, ``the $j$ smallest frequencies of $A$'' are simply $f_1,\dots,f_j$.

For a list or multiset $Z$ of numbers and an integer $0\le j\le |Z|$, we write
\begin{align*}
  \low_j(Z)&=\text{the sum of the $j$ smallest entries of $Z$},\\
  \high_j(Z)&=\text{the sum of the $j$ largest entries of $Z$}.
\end{align*}
For $j>|Z|$ we set both $\low_j(Z)=+\infty$ and $\high_j(Z)=+\infty$. For a set $J$ of entries, $\cost(J)$ is the sum of its entries.

Lowercase letters denote numbers and uppercase letters denote multisets, lists, and sets. All logarithms are base two, and inside $O(\cdot)$ a logarithm is taken to be at least one. The algorithm knows the bound $u$ on all frequencies. Every number that the algorithm stores is an integer of $O(\log(nu))$ bits, and we assume that arithmetic and comparisons on such integers take constant time. A function that is undefined at some argument takes the value $+\infty$ there.

\section{Overview of Our Approach}
\label{sec:overview}

In this section we explain the main ideas informally, in four steps. We first explain why Huffman costs are prefix sums of a few sorted lists (\cref{sec:prefix-sums,sec:oracle}). We then handle polynomially bounded frequencies that are only inserted (\cref{sec:warmup}), and polynomially bounded frequencies with insertions and deletions (\cref{sec:deletions,sec:analysis}). Finally, we handle frequencies of arbitrary size (\cref{sec:value-bands,sec:static-bands,sec:prefix-paths,sec:fast-paths,sec:unbounded-analysis}), and we explain at the end how to report codewords (\cref{sec:codewords}).

\subsection{Huffman costs are prefix sums}

Huffman's algorithm builds its tree through a long chain of dependent merges. A single update may change the order of all these merges, so we do not maintain the tree. Instead, we use the package-merge view of Larmore and Hirschberg~\cite{larmore1990package}, which expresses $\MinimumEncodedLength(A)$ through a few sorted lists.

Let $M_0$ be the frequencies of $A$ in sorted order. To obtain $M_i$ from $M_{i-1}$, pair the entries of $M_{i-1}$ from the left (the first with the second, the third with the fourth, and so on), replace every pair by its sum, and drop a final unpaired entry if there is one. We call these sums \emph{packages}. Then merge the packages with a fresh copy of $A$ into one sorted list:
\[
  M_i=\merge\big(A,\ \pairs(M_{i-1})\big).
\]For example, let $A=(1,2,3,4)$, so $M_0=(1,2,3,4)$. Pairing from the left gives $\pairs(M_0)=(1{+}2,\ 3{+}4)=(3,7)$. Merging these packages with a fresh copy of $A$ gives
\[
  M_1=\merge\big((1,2,3,4),\,(3,7)\big)=(1,2,3,3,4,7),
\]
where the fresh $3$ is placed before the package $3$ (on ties, fresh entries come first). In the next round, $\pairs(M_1)=(1{+}2,\ 3{+}3,\ 4{+}7)=(3,6,11)$, and $M_2=\merge\big((1,2,3,4),(3,6,11)\big)=(1,2,3,3,4,6,11)$. If a list has odd length, its last entry has no partner and is dropped; for instance, $\pairs\big((1,2,3)\big)=(3)$.

\begin{figure}[t]
  \centering
  \begin{tikzpicture}[
      coin/.style={draw, minimum width=8mm, minimum height=6.5mm, font=\small, inner sep=1pt},
      pkg/.style={coin, fill=blue!14, draw=blue!60!black},
    ]
    \def\dx{0.95}
    \node[anchor=east] at (-0.5,0) {$M_0$};
    \foreach \v [count=\i] in {1,2,3,4} \node[coin] at (\dx*\i-\dx,0) {$\v$};
    \node[anchor=east] at (-0.5,-1.1) {$M_1$};
    \node[coin] at (0,-1.1) {$1$};
    \node[coin] at (\dx,-1.1) {$2$};
    \node[coin] at (2*\dx,-1.1) {$3$};
    \node[pkg]  at (3*\dx,-1.1) {$3$};
    \node[coin] at (4*\dx,-1.1) {$4$};
    \node[pkg]  at (5*\dx,-1.1) {$7$};
    \node[anchor=east] at (-0.5,-2.2) {$M_2$};
    \node[coin] at (0,-2.2) {$1$};
    \node[coin] at (\dx,-2.2) {$2$};
    \node[coin] at (2*\dx,-2.2) {$3$};
    \node[pkg]  at (3*\dx,-2.2) {$3$};
    \node[coin] at (4*\dx,-2.2) {$4$};
    \node[pkg]  at (5*\dx,-2.2) {$6$};
    \node[pkg]  at (6*\dx,-2.2) {$11$};
    \draw[decorate, decoration={brace, mirror, amplitude=5pt}]
      (-0.4,-2.65) -- (5*\dx+0.4,-2.65)
      node[midway, below=6pt, font=\small] {$\sigma_2(6)=1+2+3+3+4+6=19=\MinimumEncodedLength(A)$};
    \node[anchor=west, align=left, font=\small] at (7.6,-1.1)
      {packages of $M_0$: $1{+}2=3$,\ $3{+}4=7$\\[2pt]
       packages of $M_1$: $1{+}2=3$,\ $3{+}3=6$,\ $4{+}7=11$\\[2pt]
       shaded entries are packages,\\ white entries are fresh copies of $A$};
  \end{tikzpicture}
  \caption{The package-merge lists for $A=(1,2,3,4)$ and $k=3$. Huffman's algorithm merges $1+2$, then $3+3$, then $4+6$, for a total cost of $3+6+10=19$. The same number is the sum of the first $2n-2=6$ entries of $M_2$.}
  \label{fig:package-merge}
\end{figure}
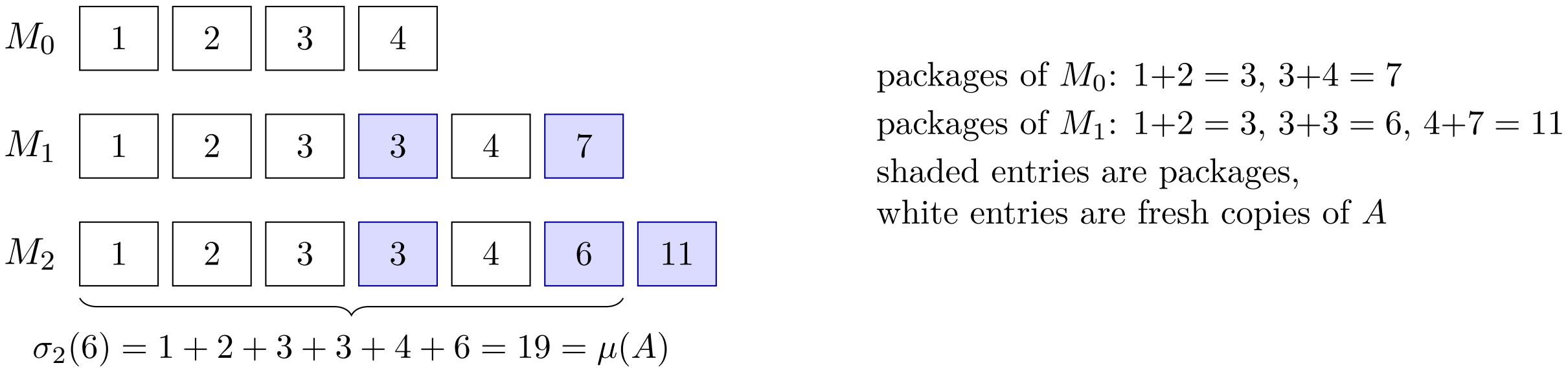

Let $\sigma_i(t)$ be the sum of the first $t$ entries of $M_i$. Building on the work of Larmore and Hirschberg~\cite{larmore1990package}, we prove in \cref{sec:prefix-sums} (\cref{cor:answer}) that if $k$ is larger than the depth of an optimal tree, then
\[
  \MinimumEncodedLength(A)=\sigma_{k-1}(2n-2).
\]
\Cref{fig:package-merge} shows an example. This identity is the starting point of our algorithm: we only need to evaluate one prefix sum of the top list after each update.

Pairing from the left is fragile. Take $M_0=(1,2,3,4,5,6)$, whose packages are $(3,7,11)$. Deleting the frequency $1$ gives $(2,3,4,5,6)$, whose packages are $(5,9)$. Every package changed, and this damage propagates to all higher levels.

The prefix sums, however, change in a simple way. Before the deletion they are\[(0,1,3,6,10,15,21),\]and after it they are $(0,2,5,9,14,20)$. The new value at $t$ is the old value at $t+1$ minus $1$. Moreover, packages can be read off from prefix sums: the $p$th package of $M_{i-1}$ is $\sigma_{i-1}(2p)-\sigma_{i-1}(2p-2)$. So we never store the packages. At every level we store a \emph{description of the function} $\sigma_i$, and we compute any package from two of its values.

\subsection{Bounded frequencies, insertions only}

We now explain how to maintain $\sigma_{k-1}(2n-2)$ when frequencies are only inserted. The package-merge lists also solve a coin problem. Each frequency $f_r$ gives one coin at every level $i$; this coin has \emph{width} $2^i$ and \emph{cost} $f_r$. Let $\opt_i(x)$ be the minimum cost of a set of coins of levels $0,\dots,i$ whose widths add up to exactly $x$. Larmore and Hirschberg~\cite{larmore1990package} showed that
\[
  \opt_i(t\cdot 2^i)=\sigma_i(t),
\]
and we prove this in \cref{sec:prefix-sums} (\cref{lem:package-merge}).

We first describe what the algorithm stores. It works in \emph{epochs}. At the start of an epoch we take a snapshot $\Snap A=(\bar f_1,\dots,\bar f_{\nbar})$ of the frequencies, and from its coins we build a single oracle for the function
\begin{align*}
  \core(i,x)={}&\text{the minimum cost of a set of \emph{snapshot} coins}\\
  &\text{of levels $0,\dots,i$ with total width exactly $x$}.
\end{align*}
We write the level $i$ as an argument rather than as an index, because one oracle answers queries for every level $i$ and every width $x$.
The snapshot has $\nbar$ frequencies. If we denote the number of levels by $k$, so that the levels are $0,1,\dots,k-1$, then every frequency gives $k$ coins, one per level, and the snapshot has $\nbar k$ coins. Recall that $k$ only has to be larger than the depth of an optimal tree, and since the frequencies are polynomially bounded, $k=O(\log n)$ suffices (\cref{lem:depth}). The oracle is built in time nearly linear in the number of coins, and it answers a query in polylogarithmic time. More precisely, it is built in $O\big(\nbar k\cdot k(k+\log\nbar)\log\nbar\big)$ time and answers every query in $O(k\log\nbar)$ time (\cref{lem:oracle}). At the start of the epoch, the current frequencies are exactly the snapshot, so $\opt_i(x)=\core(i,x)$ for every level $i$ and every $x$. In particular, the oracle gives every prefix sum of the snapshot lists: $\bar\sigma_i(t)=\opt_i(t\cdot2^i)=\core(i,t\cdot2^i)$. After an update the two functions differ, since $\opt_i$ also uses the coins of the new frequencies, while $\core$ does not. During the epoch we only add a few new frequencies; the oracle is never changed. We first explain how to handle a single insertion, and then how to handle several of them.

Suppose first that one frequency $\hat f$ has been inserted since the snapshot. At every level, $\hat f$ adds one fresh coin of cost $\hat f$, so $k$ new coins appear in total, one of width $2^{i'}$ for every level $i'$. A set of coins of levels $0,\dots,i$ uses at most one of these new coins per level, say those of the levels in a set $L\subseteq\{0,\dots,i\}$, and all its other coins are snapshot coins. This immediately gives a correct, but slow, way to evaluate $\sigma_i$:
\begin{equation}
\label{eq:overview-naive}
  \sigma_i(t)=\opt_i(t\cdot2^i)=\min_{L\subseteq\{0,\dots,i\}}\Big(|L|\cdot\hat f+\core\Big(i,t\cdot2^i-\sum_{i'\in L}2^{i'}\Big)\Big).
\end{equation}
Every term of this minimum is the cost of an actual set of coins, and the best term is the optimum. But evaluating it takes $2^{i+1}$ calls to the oracle, and since $k=\Theta(\log n)$, this is polynomial in $n$, often larger than $n$ itself. With several inserted frequencies, the choices multiply.

We avoid the minimum altogether: for an actual prefix of $M_i$, we can tell in advance which term of~\eqref{eq:overview-naive} wins. Look at level $0$ first. Here $M_0$ is the sorted list of frequencies, and $\hat f$ sits at some position $\pi_0$. A prefix of length $t<\pi_0$ does not contain $\hat f$, so $\sigma_0(t)=\bar\sigma_0(t)$. A prefix of length $t\ge\pi_0$ contains $\hat f$ and $t-1$ snapshot frequencies, so $\sigma_0(t)=\hat f+\bar\sigma_0(t-1)$. For example, inserting $\hat f=4$ into $(1,2,3,4,5,6)$ gives prefix sums that equal the old ones for $t\le4$, and equal the old value at $t-1$ plus $4$ for $t\ge5$. In both cases, we can write
\begin{equation}
\label{eq:overview-piece}
  \sigma_i(t)=c_0+\core(i,t\cdot 2^i-x_0),
\end{equation}
with $i=0$ and $(x_0,c_0)=(0,0)$ before $\pi_0$, and $(x_0,c_0)=(1,\hat f)$ from $\pi_0$ on. In words: $x_0$ is the width of the copies of $\hat f$ that the prefix uses, and $c_0$ is their cost; the oracle takes care of all snapshot coins. This is the term of~\eqref{eq:overview-naive} with $L=\emptyset$ or $L=\{0\}$.

\begin{figure}[t]
  \centering
\begin{tikzpicture}[x=1cm,y=1cm,font=\small,
  ent/.style={draw, minimum width=8.8mm, minimum height=6.4mm, inner sep=0pt},
  pc/.style={draw=black!50, inner sep=0pt, font=\scriptsize, align=center}]
\node[anchor=east] at (-0.6,0.00) {$M_{0}$};
\node[ent, fill=white] (m00) at (0.000,0.00) {$1$};
\node[font=\tiny, text=black!45] at (0.000,0.46) {1};
\node[ent, fill=white] (m01) at (1.320,0.00) {$2$};
\node[font=\tiny, text=black!45] at (1.320,0.46) {2};
\node[ent, fill=orange!35] (m02) at (2.820,0.00) {$4$};
\node[font=\tiny, text=black!45] at (2.820,0.46) {3};
\node[ent, fill=white] (m03) at (4.140,0.00) {$5$};
\node[font=\tiny, text=black!45] at (4.140,0.46) {4};
\node[ent, fill=white] (m04) at (5.640,0.00) {$6$};
\node[font=\tiny, text=black!45] at (5.640,0.46) {5};
\node[ent, fill=white] (m05) at (6.960,0.00) {$8$};
\node[font=\tiny, text=black!45] at (6.960,0.46) {6};
\node[anchor=east, font=\tiny, text=black!45] at (-0.6,0.46) {$t$};
\node[anchor=east, font=\scriptsize, text=black!60] at (-0.6,-0.73) {pieces};
\node[pc, fill=black!4, minimum width=2.470cm, minimum height=0.62cm] at (0.815,-0.730) {$(0,0)$\\[-1pt]{\tiny $L=\emptyset$}};
\node[pc, fill=black!14, minimum width=5.290cm, minimum height=0.62cm] at (4.735,-0.730) {$(1,4)$\\[-1pt]{\tiny $L=\{0\}$}};
\node[anchor=east] at (-0.6,-2.05) {$M_{1}$};
\node[ent, fill=white] (m10) at (0.000,-2.05) {$1$};
\node[font=\tiny, text=black!45] at (0.000,-1.59) {1};
\node[ent, fill=white] (m11) at (1.320,-2.05) {$2$};
\node[font=\tiny, text=black!45] at (1.320,-1.59) {2};
\node[ent, fill=blue!10, draw=blue!55!black] (m12) at (2.820,-2.05) {$3$};
\node[font=\tiny, text=black!45] at (2.820,-1.59) {3};
\node[ent, fill=orange!35] (m13) at (4.140,-2.05) {$4$};
\node[font=\tiny, text=black!45] at (4.140,-1.59) {4};
\node[ent, fill=white] (m14) at (5.640,-2.05) {$5$};
\node[font=\tiny, text=black!45] at (5.640,-1.59) {5};
\node[ent, fill=white] (m15) at (6.960,-2.05) {$6$};
\node[font=\tiny, text=black!45] at (6.960,-1.59) {6};
\node[ent, fill=white] (m16) at (8.460,-2.05) {$8$};
\node[font=\tiny, text=black!45] at (8.460,-1.59) {7};
\node[ent, fill=blue!10, draw=blue!55!black] (m17) at (9.780,-2.05) {$9$};
\fill[orange!90!black] ($(m17.north east)+(-0.11,-0.11)$) circle (2.1pt);
\node[font=\tiny, text=black!45] at (9.780,-1.59) {8};
\node[ent, fill=blue!10, draw=blue!55!black, dashed] (m18) at (11.280,-2.05) {$14$};
\node[font=\tiny, text=black!45] at (11.280,-1.59) {9};
\node[anchor=east, font=\tiny, text=black!45] at (-0.6,-1.59) {$t$};
\node[pc, fill=black!4, minimum width=3.880cm, minimum height=0.62cm] at (1.520,-2.780) {$(0,0)$\\[-1pt]{\tiny $L=\emptyset$}};
\node[pc, fill=black!14, minimum width=5.600cm, minimum height=0.62cm] at (6.300,-2.780) {$(2,4)$\\[-1pt]{\tiny $L=\{1\}$}};
\node[pc, fill=black!4, minimum width=2.560cm, minimum height=0.62cm] at (10.420,-2.780) {$(3,8)$\\[-1pt]{\tiny $L=\{0,1\}$}};
\node[anchor=east] at (-0.6,-4.10) {$M_{2}$};
\node[ent, fill=white] (m20) at (0.000,-4.10) {$1$};
\node[font=\tiny, text=black!45] at (0.000,-3.64) {1};
\node[ent, fill=white] (m21) at (1.320,-4.10) {$2$};
\node[font=\tiny, text=black!45] at (1.320,-3.64) {2};
\node[ent, fill=blue!10, draw=blue!55!black] (m22) at (2.640,-4.10) {$3$};
\node[font=\tiny, text=black!45] at (2.640,-3.64) {3};
\node[ent, fill=orange!35] (m23) at (3.960,-4.10) {$4$};
\node[font=\tiny, text=black!45] at (3.960,-3.64) {4};
\node[ent, fill=white] (m24) at (5.280,-4.10) {$5$};
\node[font=\tiny, text=black!45] at (5.280,-3.64) {5};
\node[ent, fill=white] (m25) at (6.600,-4.10) {$6$};
\node[font=\tiny, text=black!45] at (6.600,-3.64) {6};
\node[ent, fill=blue!10, draw=blue!55!black] (m26) at (7.920,-4.10) {$7$};
\fill[orange!90!black] ($(m26.north east)+(-0.11,-0.11)$) circle (2.1pt);
\node[font=\tiny, text=black!45] at (7.920,-3.64) {7};
\node[ent, fill=white] (m27) at (9.240,-4.10) {$8$};
\node[font=\tiny, text=black!45] at (9.240,-3.64) {8};
\node[ent, fill=blue!10, draw=blue!55!black] (m28) at (10.560,-4.10) {$11$};
\node[font=\tiny, text=black!45] at (10.560,-3.64) {9};
\node[ent, fill=blue!10, draw=blue!55!black] (m29) at (11.880,-4.10) {$17$};
\fill[orange!90!black] ($(m29.north east)+(-0.11,-0.11)$) circle (2.1pt);
\node[font=\tiny, text=black!45] at (11.880,-3.64) {10};
\node[anchor=east, font=\tiny, text=black!45] at (-0.6,-3.64) {$t$};
\node[pc, fill=black!4, minimum width=3.700cm, minimum height=0.62cm] at (1.430,-4.830) {$(0,0)$\\[-1pt]{\tiny $L=\emptyset$}};
\node[pc, fill=black!14, minimum width=3.920cm, minimum height=0.62cm] at (5.280,-4.830) {$(4,4)$\\[-1pt]{\tiny $L=\{2\}$}};
\node[pc, fill=black!4, minimum width=3.920cm, minimum height=0.62cm] at (9.240,-4.830) {$(6,8)$\\[-1pt]{\tiny $L=\{1,2\}$}};
\node[pc, fill=black!14, minimum width=1.060cm, minimum height=0.62cm] at (11.770,-4.830) {$(7,12)$\\[-1pt]{\tiny $L=\{0,1,2\}$}};
\begin{scope}[ent/.append style={minimum width=4.5mm, minimum height=3.6mm}, font=\scriptsize]
\node[ent, fill=white] (lg0) at (-0.20,-5.60) {};
\node[right=1mm of lg0] (lt0) {snapshot frequency};
\node[ent, fill=orange!35, right=3mm of lt0] (lg1) {};
\node[right=1mm of lg1] (lt1) {inserted $\hat f=4$};
\node[ent, fill=blue!10, draw=blue!55!black, right=3mm of lt1] (lg2) {};
\node[right=1mm of lg2] (lt2) {package};
\node[circle, fill=orange!90!black, inner sep=0pt, minimum size=4.2pt, right=4mm of lt2] (ld0) {};
\node[right=0.5mm of ld0] {package uses a coin of $\hat f$};
\end{scope}
\end{tikzpicture}
  \caption{The pieces after inserting $\hat f=4$ into the snapshot $(1,2,5,6,8)$, for the levels $0$, $1$ and $2$. Each row shows the list $M_i$, whose entries are paired from the left to form the packages of the next level; a dashed entry has no partner. The small gray numbers are the prefix lengths $t$, and the bar below an entry shows the piece of the prefix that ends there (the empty prefix always has the pair $(0,0)$). Every piece is labeled with its pair $(x_0,c_0)$ and with the set $L$ of levels whose coin of $\hat f$ the prefix uses, so that $x_0=\sum_{i'\in L}2^{i'}$ and $c_0=4|L|$. For example, the prefix of length $7$ of $M_2$ uses the coin of $\hat f$ of level $2$ directly and the coin of level $1$ through the package $7=3+4$, so $\sigma_2(7)=28=8+\core(2,7\cdot4-6)=8+20$.}
  \label{fig:one-insertion}
\end{figure}
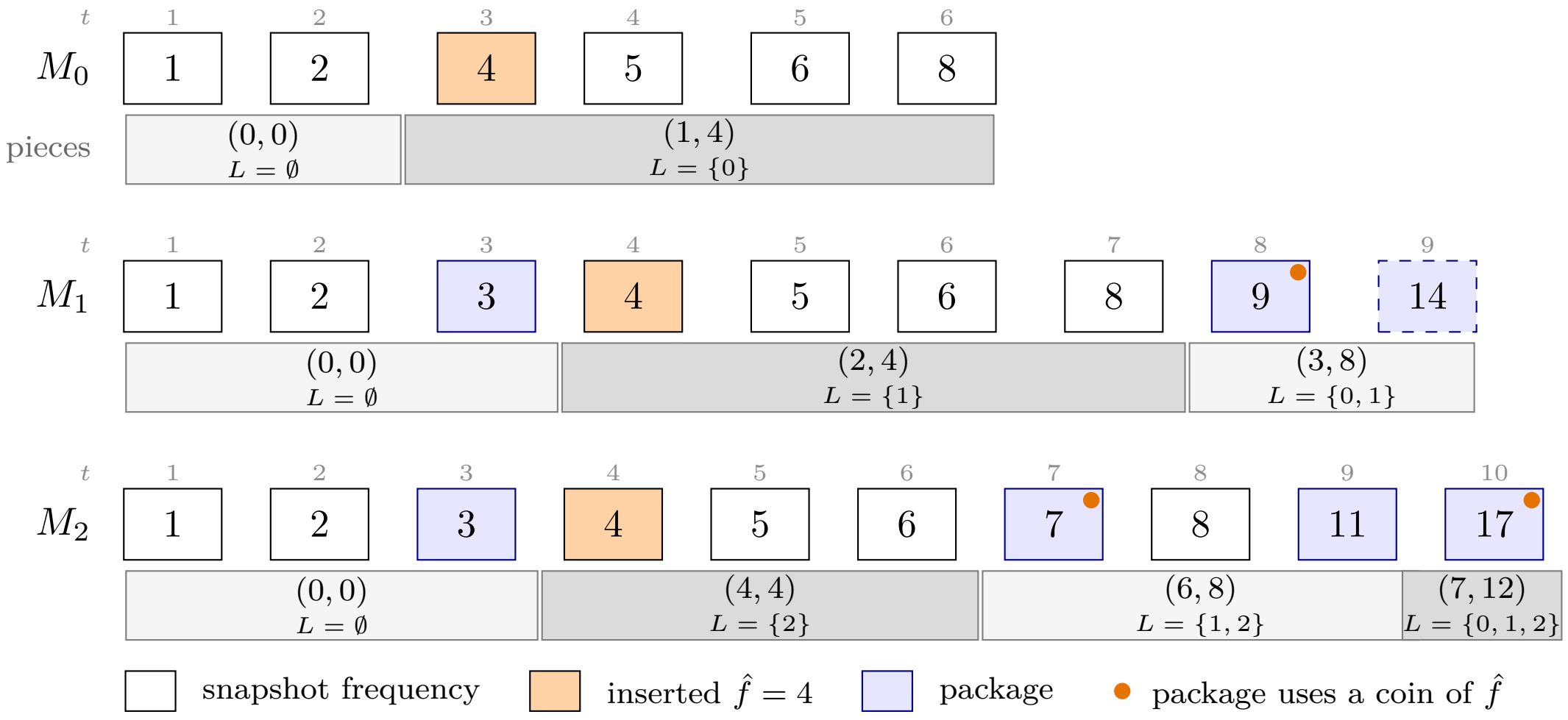

The same formula works at every level. A prefix of $M_i$ consists of some fresh coins and some packages, and the packages stand for a prefix of $M_{i-1}$ of twice their number. Unfolding level by level, the prefix uses the coin of $\hat f$ at the levels of some set $L$, and~\eqref{eq:overview-piece} holds with
\[
  x_0=\sum_{i'\in L}2^{i'}\qquad\text{and}\qquad c_0=|L|\cdot\hat f,
\]
that is, the prefix picks out one term of~\eqref{eq:overview-naive}. How does $L$ depend on $t$? At level $i$ itself, the prefix uses $\hat f$ exactly when $t$ is at least the position $\pi_i$ of $\hat f$ in $M_i$. At lower levels, it depends on the prefix of $M_{i-1}$ that the packages stand for, and the length of that prefix grows with $t$. So, by induction, as $t$ grows, every level of $L$ is switched on once and never switched off. This means that $[0,|M_i|]$ splits into at most $i+2$ intervals, which we call \emph{pieces}, and on each piece $\sigma_i$ is given by~\eqref{eq:overview-piece} with fixed $(x_0,c_0)$. The boundaries of the pieces at level $i$ are the position $\pi_i$ and the points where the package part of the prefix crosses a boundary of level $i-1$; each of them is found by binary search. \Cref{fig:one-insertion} shows the pieces of three levels for a small example.

After the insertion, we compute the pieces of levels $0,1,\dots,k-1$ in this order and read off $\sigma_{k-1}(2n-2)$. This takes $O(k^2)$ binary searches, each of which evaluates $\sigma_{i-1}$ through its pieces and one oracle call. So every value $\sigma_i(t)$ costs a single oracle call instead of $2^{i+1}$, and a single insertion is handled in time polylogarithmic in $n$, plus polynomial in $k$, instead of linear in $n$.

\begin{figure}[t]
  \centering
\begin{tikzpicture}[x=1cm,y=1cm,font=\small,
  ent/.style={draw, minimum width=8.8mm, minimum height=6.4mm, inner sep=0pt},
  pc/.style={draw=black!50, inner sep=0pt, font=\scriptsize, align=center}]
\node[anchor=east] at (-0.6,0.00) {$M_{0}$};
\node[ent, fill=white] (m00) at (0.000,0.00) {$1$};
\node[font=\tiny, text=black!45] at (0.000,0.46) {1};
\node[ent, fill=white] (m01) at (1.140,0.00) {$2$};
\node[font=\tiny, text=black!45] at (1.140,0.46) {2};
\node[ent, fill=orange!35] (m02) at (2.460,0.00) {$4$};
\node[font=\tiny, text=black!45] at (2.460,0.46) {3};
\node[ent, fill=white] (m03) at (3.600,0.00) {$5$};
\node[font=\tiny, text=black!45] at (3.600,0.46) {4};
\node[ent, fill=white] (m04) at (4.920,0.00) {$6$};
\node[font=\tiny, text=black!45] at (4.920,0.46) {5};
\node[ent, fill=white] (m05) at (6.060,0.00) {$8$};
\node[font=\tiny, text=black!45] at (6.060,0.46) {6};
\node[ent, fill=violet!25, dashed] (m06) at (7.380,0.00) {$10$};
\node[font=\tiny, text=black!45] at (7.380,0.46) {7};
\node[anchor=east, font=\tiny, text=black!45] at (-0.6,0.46) {$t$};
\node[anchor=east, font=\scriptsize, text=black!60] at (-0.6,-0.65) {pieces};
\node[pc, fill=black!4, minimum width=2.200cm, minimum height=0.46cm] at (0.680,-0.650) {$(0,0)$};
\node[pc, fill=black!14, minimum width=4.880cm, minimum height=0.46cm] at (4.260,-0.650) {$(1,4)$};
\node[pc, fill=black!4, minimum width=1.060cm, minimum height=0.46cm] at (7.270,-0.650) {$(2,14)$};
\node[anchor=east] at (-0.6,-1.85) {$M_{1}$};
\node[ent, fill=white] (m10) at (0.000,-1.85) {$1$};
\node[font=\tiny, text=black!45] at (0.000,-1.39) {1};
\node[ent, fill=white] (m11) at (1.140,-1.85) {$2$};
\node[font=\tiny, text=black!45] at (1.140,-1.39) {2};
\node[ent, fill=blue!10, draw=blue!55!black] (m12) at (2.460,-1.85) {$3$};
\node[font=\tiny, text=black!45] at (2.460,-1.39) {3};
\node[ent, fill=orange!35] (m13) at (3.600,-1.85) {$4$};
\node[font=\tiny, text=black!45] at (3.600,-1.39) {4};
\node[ent, fill=white] (m14) at (4.920,-1.85) {$5$};
\node[font=\tiny, text=black!45] at (4.920,-1.39) {5};
\node[ent, fill=white] (m15) at (6.060,-1.85) {$6$};
\node[font=\tiny, text=black!45] at (6.060,-1.39) {6};
\node[ent, fill=white] (m16) at (7.380,-1.85) {$8$};
\node[font=\tiny, text=black!45] at (7.380,-1.39) {7};
\node[ent, fill=blue!10, draw=blue!55!black] (m17) at (8.520,-1.85) {$9$};
\fill[orange!90!black] ($(m17.north east)+(-0.11,-0.11)$) circle (2.1pt);
\node[font=\tiny, text=black!45] at (8.520,-1.39) {8};
\node[ent, fill=violet!25] (m18) at (9.840,-1.85) {$10$};
\node[font=\tiny, text=black!45] at (9.840,-1.39) {9};
\node[ent, fill=blue!10, draw=blue!55!black] (m19) at (10.980,-1.85) {$14$};
\node[font=\tiny, text=black!45] at (10.980,-1.39) {10};
\node[anchor=east, font=\tiny, text=black!45] at (-0.6,-1.39) {$t$};
\node[pc, fill=black!4, minimum width=3.430cm, minimum height=0.46cm] at (1.295,-2.500) {$(0,0)$};
\node[pc, fill=black!14, minimum width=4.880cm, minimum height=0.46cm] at (5.490,-2.500) {$(2,4)$};
\node[pc, fill=black!4, minimum width=1.190cm, minimum height=0.46cm] at (8.565,-2.500) {$(3,8)$};
\node[pc, fill=black!14, minimum width=2.200cm, minimum height=0.46cm] at (10.300,-2.500) {$(5,18)$};
\node[anchor=east] at (-0.6,-3.70) {$M_{2}$};
\node[ent, fill=white] (m20) at (0.000,-3.70) {$1$};
\node[font=\tiny, text=black!45] at (0.000,-3.24) {1};
\node[ent, fill=white] (m21) at (1.140,-3.70) {$2$};
\node[font=\tiny, text=black!45] at (1.140,-3.24) {2};
\node[ent, fill=blue!10, draw=blue!55!black] (m22) at (2.280,-3.70) {$3$};
\node[font=\tiny, text=black!45] at (2.280,-3.24) {3};
\node[ent, fill=orange!35] (m23) at (3.420,-3.70) {$4$};
\node[font=\tiny, text=black!45] at (3.420,-3.24) {4};
\node[ent, fill=white] (m24) at (4.560,-3.70) {$5$};
\node[font=\tiny, text=black!45] at (4.560,-3.24) {5};
\node[ent, fill=white] (m25) at (5.700,-3.70) {$6$};
\node[font=\tiny, text=black!45] at (5.700,-3.24) {6};
\node[ent, fill=blue!10, draw=blue!55!black] (m26) at (6.840,-3.70) {$7$};
\fill[orange!90!black] ($(m26.north east)+(-0.11,-0.11)$) circle (2.1pt);
\node[font=\tiny, text=black!45] at (6.840,-3.24) {7};
\node[ent, fill=white] (m27) at (7.980,-3.70) {$8$};
\node[font=\tiny, text=black!45] at (7.980,-3.24) {8};
\node[ent, fill=violet!25] (m28) at (9.120,-3.70) {$10$};
\node[font=\tiny, text=black!45] at (9.120,-3.24) {9};
\node[ent, fill=blue!10, draw=blue!55!black] (m29) at (10.260,-3.70) {$11$};
\node[font=\tiny, text=black!45] at (10.260,-3.24) {10};
\node[ent, fill=blue!10, draw=blue!55!black] (m210) at (11.400,-3.70) {$17$};
\fill[orange!90!black] ($(m210.north east)+(-0.11,-0.11)$) circle (2.1pt);
\node[font=\tiny, text=black!45] at (11.400,-3.24) {11};
\node[ent, fill=blue!10, draw=blue!55!black] (m211) at (12.540,-3.70) {$24$};
\fill[violet] ($(m211.north east)+(-0.11,-0.11)$) circle (2.1pt);
\node[font=\tiny, text=black!45] at (12.540,-3.24) {12};
\node[anchor=east, font=\tiny, text=black!45] at (-0.6,-3.24) {$t$};
\node[pc, fill=black!4, minimum width=3.250cm, minimum height=0.46cm] at (1.205,-4.350) {$(0,0)$};
\node[pc, fill=black!14, minimum width=3.380cm, minimum height=0.46cm] at (4.560,-4.350) {$(4,4)$};
\node[pc, fill=black!4, minimum width=2.240cm, minimum height=0.46cm] at (7.410,-4.350) {$(6,8)$};
\node[pc, fill=black!14, minimum width=2.240cm, minimum height=0.46cm] at (9.690,-4.350) {$(10,18)$};
\node[pc, fill=black!4, minimum width=1.100cm, minimum height=0.46cm] at (11.400,-4.350) {$(11,22)$};
\node[pc, fill=black!14, minimum width=0.970cm, minimum height=0.46cm] at (12.475,-4.350) {$(13,32)$};
\begin{scope}[ent/.append style={minimum width=4.5mm, minimum height=3.6mm}, font=\scriptsize]
\node[ent, fill=white] (lg0) at (-0.20,-5.00) {};
\node[right=1mm of lg0] (lt0) {snapshot};
\node[ent, fill=orange!35, right=3mm of lt0] (lg1) {};
\node[right=1mm of lg1] (lt1) {inserted $\hat f_1=4$};
\node[ent, fill=violet!25, right=3mm of lt1] (lg2) {};
\node[right=1mm of lg2] (lt2) {inserted $\hat f_2=10$};
\node[ent, fill=blue!10, draw=blue!55!black, right=3mm of lt2] (lg3) {};
\node[right=1mm of lg3] (lt3) {package};
\node[circle, fill=orange!90!black, inner sep=0pt, minimum size=4.2pt, right=4mm of lt3] (ld0) {};
\node[circle, fill=violet, inner sep=0pt, minimum size=4.2pt, right=0.6mm of ld0] (ld1) {};
\node[right=0.5mm of ld1] {uses a coin of $\hat f_1$ or $\hat f_2$};
\end{scope}
\end{tikzpicture}
  \caption{The pieces after inserting $\hat f_1=4$ and $\hat f_2=10$ into the snapshot of \cref{fig:one-insertion}. Now $x_0$ and $c_0$ add up the widths and the costs of the coins of both inserted frequencies that the prefix uses. A new piece starts when the prefix reaches an inserted entry of its own level, or a package that uses an inserted coin of the level below. The coin of $\hat f_2$ of level $0$ is never used in $M_1$, since $10$ is the unpaired last entry of $M_0$. The top level has six pieces; for example, the last piece uses the coins of $\hat f_1$ of levels $0,1,2$ and those of $\hat f_2$ of levels $1,2$, so $x_0=7+6=13$, $c_0=3\cdot4+2\cdot10=32$, and $\sigma_2(12)=98=32+\core(2,12\cdot4-13)=32+66$.}
  \label{fig:two-insertions}
\end{figure}
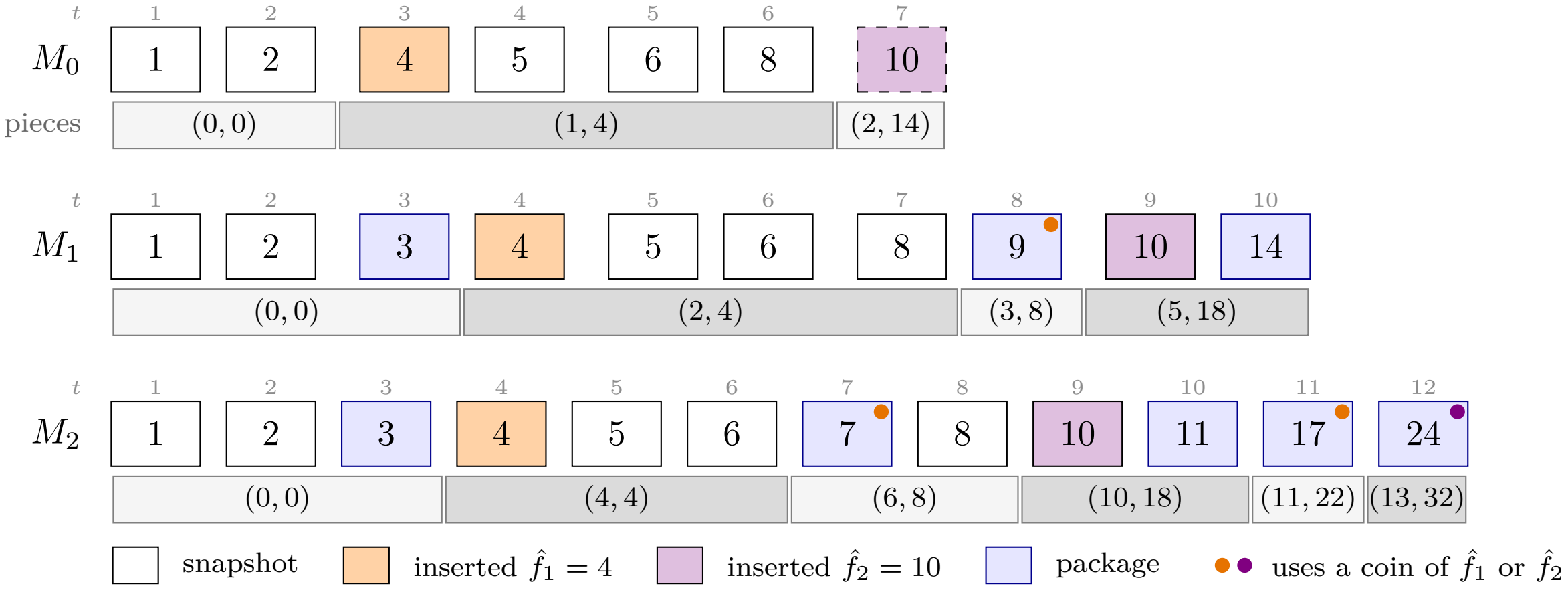

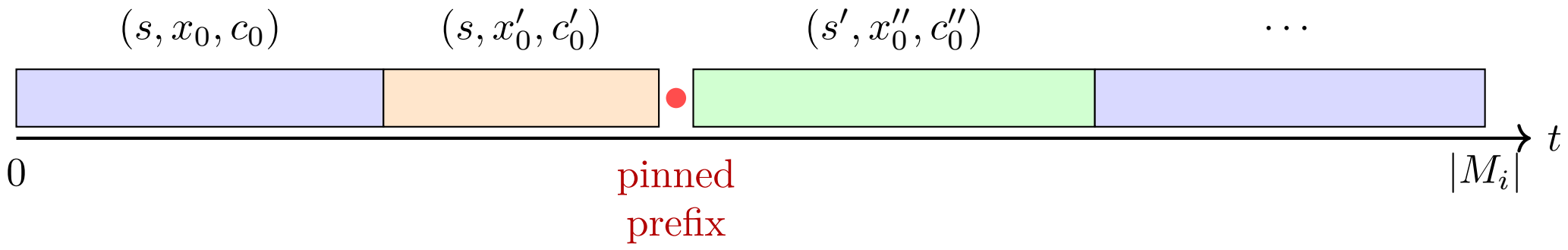
\begin{figure}[t]
  \centering
  \begin{tikzpicture}[font=\small]
    \draw[->, thick] (0,0) -- (13.2,0) node[right] {$t$};
    \foreach \a/\b/\col/\lab in {
        0/3.2/blue!15/{$(s,x_0,c_0)$},
        3.2/5.6/orange!20/{$(s,x_0',c_0')$},
        5.9/9.4/green!18/{$(s',x_0'',c_0'')$},
        9.4/12.8/blue!15/{$\cdots$}} {
      \fill[\col] (\a,0.1) rectangle (\b,0.6);
      \draw (\a,0.1) rectangle (\b,0.6);
      \node at ({(\a+\b)/2},0.95) {\lab};
    }
    \fill[red!70] (5.75,0.35) circle (2.5pt);
    \node[red!70!black, align=center] at (5.75,-0.55) {pinned\\prefix};
    \node at (0,-0.3) {$0$};
    \node at (12.8,-0.3) {$|M_i|$};
  \end{tikzpicture}
  \caption{The prefix indices of one level are cut into a few intervals called pieces. On a piece, every value $\sigma_i(t)$ is given by one shifted copy of a precomputed function, as in~\eqref{eq:overview-piece}. With deletions, a few prefixes are \emph{pinned}: their value is stored directly.}
  \label{fig:pieces}
\end{figure}

Now suppose that $q$ frequencies have been inserted since the snapshot. Nothing changes in principle. A prefix of $M_i$ uses some inserted coins at some levels; $x_0$ is their total width and $c_0$ their total cost, and~\eqref{eq:overview-piece} still holds. The pair $(x_0,c_0)$ changes only when the prefix passes one of the $q$ inserted coins of level $i$, or when the package part of the prefix crosses a boundary of level $i-1$. So level $i$ has at most $q$ more pieces than level $i-1$, and the top level has $O(kq)$ pieces. We find them by bisection: we attach to every prefix a short \emph{tag} that determines its pair $(x_0,c_0)$, and if two prefixes have the same tag, then every prefix between them has the same tag. \Cref{fig:two-insertions} shows the pieces for two inserted frequencies, and \cref{fig:pieces} illustrates a level that is cut into pieces in general.

There is one subtle point in proving that these formulas are correct, and it drives all our proofs. The oracle evaluates a function whose minimum may spread the target width over the levels in a different way than the actual prefix does. So it is not enough to check that the formula~\eqref{eq:overview-piece} is correct for the prefixes in a piece. We must also show that the formula never \emph{underestimates} the true coin cost, at any width. We therefore prove every piece formula in two parts: a \emph{global bound}, which says that the formula is an upper bound on $\opt_i(x)$ for every width $x$, and a \emph{local equality}, which says that it is exact on its own piece. The global bound at level $i-1$ is what makes the local equality at level $i$ work.

It remains to balance the costs. The number of pieces grows with the number of insertions, so we cannot keep the same snapshot forever. Each insertion rebuilds all pieces from scratch, in time roughly proportional to their number, that is, $\softO(q)$ when $k$ is polylogarithmic. After every $q$ insertions a new epoch starts, with a new snapshot and a new oracle, which takes $\softO(n)$ time. We spread this cost over the $q$ insertions of the previous epoch, so each insertion pays $\softO(n/q)$ for it. Choosing $q=\sqrt n$ balances the two costs and gives $\softO(\sqrt n)$ time per insertion. We prove this formally in \cref{sec:warmup} (\cref{thm:insertions}).

\Cref{alg:overview-insertions} summarizes the algorithm. Every piece is stored as an interval of prefix lengths together with its pair $(x_0,c_0)$, and a value $\sigma_i(t)$ is evaluated by finding the piece that contains $t$ and making one query to the oracle.

\begin{algorithm}[H]
\caption{Bounded frequencies, insertions only (overview)}
\label{alg:overview-insertions}
\begin{algorithmic}[1]
\Procedure{StartEpoch}{}
  \State $\Snap A\gets$ the current frequencies;\ \ $q\gets\sqrt{|\Snap A|}$
  \State build the oracle for $\core(i,x)$, for all levels $i$ at once \Comment{\cref{lem:oracle}}
\EndProcedure
\Procedure{Insert}{$\hat f$}
  \State \textbf{if} $q$ insertions have passed since the snapshot \textbf{then} \Call{StartEpoch}{}
  \State add $\hat f$ to the list of inserted frequencies
  \State $\Pi_{-1}\gets$ the single piece $[0,0]$ with pair $(0,0)$
  \For{$i=0,1,\dots,k-1$}
    \State $\Pi_i\gets$ \Call{BuildLevel}{$i$}
  \EndFor
  \State \Return $\sigma_{k-1}(2n-2)$, evaluated with $\Pi_{k-1}$
\EndProcedure
\Procedure{BuildLevel}{$i$} \Comment{bisection on tags}
  \State split $[0,|M_i|]$ recursively until both ends of every interval have the same tag
  \State \Return the resulting intervals, each with its pair $(x_0,c_0)$
\EndProcedure
\end{algorithmic}
\end{algorithm}

A tag of a prefix of $M_i$ is computed from the number of packages it contains, which is found by a binary search over the packages $\sigma_{i-1}(2p)-\sigma_{i-1}(2p-2)$, using $\Pi_{i-1}$ and the oracle. This is the only place where the levels interact.

\FloatBarrier
\subsection{Bounded frequencies with deletions}

With deletions, the approach above breaks. The oracle was built from the snapshot, so it may use a coin whose frequency has since been deleted. We cannot simply subtract such a coin, because the oracle chooses its coins internally.

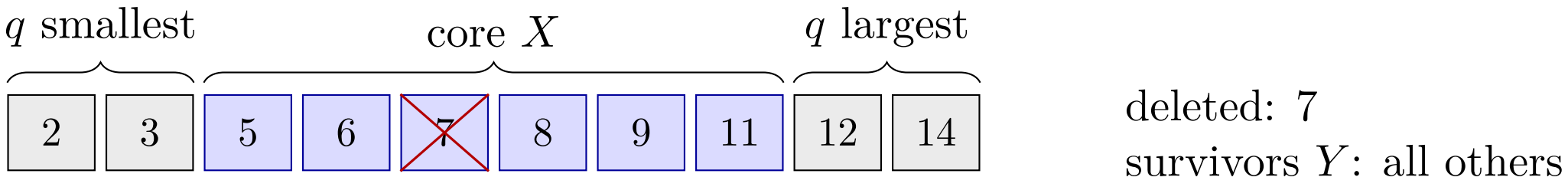
\begin{figure}[t]
  \centering
  \begin{tikzpicture}[
      c/.style={draw, minimum width=7.5mm, minimum height=6.5mm, font=\small, inner sep=1pt},
      m/.style={c, fill=black!8},
      k/.style={c, fill=blue!14, draw=blue!60!black},
    ]
    \def\dx{0.85}
    \foreach \v [count=\i] in {2,3} \node[m] (a\i) at (\dx*\i,0) {$\v$};
    \foreach \v [count=\i from 3] in {5,6,7,8,9,11} \node[k] (a\i) at (\dx*\i,0) {$\v$};
    \foreach \v [count=\i from 9] in {12,14} \node[m] (a\i) at (\dx*\i,0) {$\v$};
    \draw[red!70!black, semithick] (a5.south west) -- (a5.north east);
    \draw[red!70!black, semithick] (a5.north west) -- (a5.south east);
    \draw[decorate, decoration={brace, amplitude=5pt}] ($(a1.north west)+(0,0.1)$) -- ($(a2.north east)+(0,0.1)$) node[midway, above=5pt] {$q$ smallest};
    \draw[decorate, decoration={brace, amplitude=5pt}] ($(a3.north west)+(0,0.1)$) -- ($(a8.north east)+(0,0.1)$) node[midway, above=5pt] {core $X$};
    \draw[decorate, decoration={brace, amplitude=5pt}] ($(a9.north west)+(0,0.1)$) -- ($(a10.north east)+(0,0.1)$) node[midway, above=5pt] {$q$ largest};
    \node[anchor=west, align=left] at (10.0,0) {deleted: $7$\\survivors $Y$: all others};
  \end{tikzpicture}
  \caption{The fresh coins of one block, with $q=2$. The oracle only knows the core $X$. After the coin $7$ is deleted, the survivors $Y=(2,3,5,6,8,9,11,12,14)$ still contain a cheaper coin than $X$ for every rank from the left, and a more expensive one for every rank from the right.}
  \label{fig:block}
\end{figure}

We fix this by giving the oracle fewer coins. At every level, we cut the snapshot list $\Snap M_i$ into \emph{blocks} of $b$ consecutive positions. Inside a block we drop the $q$ smallest and the $q$ largest fresh coins, and we call the remaining fresh coins the \emph{core} of the block (\cref{fig:block}). The oracle only uses core coins. The dropped coins are handled individually, just like inserted coins.

Trimming makes the survivors \emph{dominate} the core. Since at most $q$ coins were deleted, the $a$th smallest survivor is at most the $a$th smallest core coin, and the $a$th largest survivor is at least the $a$th largest core coin. This has a useful consequence. Suppose a prefix of $M_i$ uses \emph{none} of the survivors of a block. Then any choice of core coins that the oracle makes in this block can be replaced by the same number of the cheapest survivors at no larger cost. Suppose instead that the prefix uses \emph{all} the survivors. Then the oracle's choice can again be replaced by real survivors, after adding a fixed offset in width and cost. So in both cases the oracle's answer is achievable with the real coins, and it is exact at the prefixes we care about. The only bad prefixes are those that use some but not all survivors of a damaged block. We call such prefixes \emph{pinned}, and we store their values directly (\cref{fig:pieces}). \Cref{ex:pins-needed} shows that they really need special treatment.

It remains to choose the parameters. With $q$ updates per epoch and blocks of length $b$, each level has the following irregular events: $O(q\cdot n/b)$ trimmed coins, $q$ inserted coins, and $O(q(b+q))$ pinned prefixes, since at most $q$ blocks are damaged and each spans about $b$ prefixes. The number of pieces per level is therefore $O(qn/b+qb)$, which is $O(n^{3/4})$ for $b=\sqrt n$ and $q=n^{1/4}$. Each update rebuilds all pieces from scratch in time roughly proportional to their number. A new epoch starts after every $q$ updates, and its $\softO(n)$ preprocessing is spread over the $q$ updates of the previous epoch. Both costs are $\softO(n^{3/4})$ per update. \Cref{alg:overview-deletions} shows the algorithm; the differences from \cref{alg:overview-insertions} are the core lists, the deleted frequencies, and the pinned prefixes.

\begin{algorithm}[t]
\caption{Bounded frequencies, insertions and deletions (overview)}
\label{alg:overview-deletions}
\begin{algorithmic}[1]
\Procedure{StartEpoch}{}
  \State $\Snap A\gets$ the current frequencies;\ \ $q\gets|\Snap A|^{1/4}$;\ \ $b\gets|\Snap A|^{1/2}$
  \State compute the snapshot lists $\Snap M_0,\dots,\Snap M_{k-1}$
  \For{$i=0,1,\dots,k-1$}
    \State cut $\Snap M_i$ into blocks of $b$ positions, and trim $q$ fresh coins from each end of every block
    \State $C_i\gets$ the remaining fresh coins of all blocks \Comment{the core list of level $i$}
  \EndFor
  \State build the oracle for the cheapest coins of the core lists \Comment{\cref{lem:oracle}}
\EndProcedure
\Procedure{Update}{insert or delete one frequency}
  \State \textbf{if} $q$ updates have passed since the snapshot \textbf{then} \Call{StartEpoch}{}
  \State add the frequency to the list of inserted frequencies, or to the list of deleted ones
  \State $\Pi_{-1}\gets$ the single piece $[0,0]$ with pair $(0,0)$
  \For{$i=0,1,\dots,k-1$}
    \State find the trimmed and inserted coins of level $i$, and its damaged blocks
    \State $\Pi_i\gets$ \Call{BuildLevel}{$i$} \Comment{now pinned prefixes are pieces of their own}
  \EndFor
  \State \Return $\sigma_{k-1}(2n-2)$, evaluated with $\Pi_{k-1}$
\EndProcedure
\end{algorithmic}
\end{algorithm} We prove this formally in \cref{sec:deletions,sec:analysis} (\cref{thm:bounded}).

\subsection{Frequencies of arbitrary size}
\label{sec:overview-unbounded}

The algorithm above works with $k=O(\log(nu))$ package-merge levels, and its running time grows polynomially with $k$. This is unavoidable for it: $k$ must exceed the depth of an optimal tree, which can be as large as $n-1$ when the frequencies grow exponentially. In the rest of this section we explain how to remove the dependence on $u$. We describe the algorithm at the level of its main steps and name the data structures it uses; their construction is given in \cref{sec:value-bands,sec:static-bands,sec:prefix-paths,sec:fast-paths}.

We first cut the problem by value. For a threshold $\tau$, run Huffman's algorithm until the next merge would have sum at least $\tau$, and let $Q(\tau)$ be the sorted list of the remaining entries below $\tau$. We call $Q(\tau)$ the \emph{queue} at $\tau$, and write $m(\tau)=|Q(\tau)|$. All its entries except at most one lie in $[\tau/2,\tau)$, since two smaller ones could still be merged. For thresholds $\tau<\tau'$, the queue at $\tau'$ is obtained from $Q(\tau)$ and the frequencies $W$ in $[\tau,\tau')$ by merging the two smallest entries for as long as their sum is below $\tau'$ (\cref{lem:composition}). So the whole computation is a chain of \emph{bands}: each band receives a queue from below, performs its merges, and passes a queue upward, and $\MinimumEncodedLength(A)$ is the total cost of the merges of all bands.

At the start of an epoch, we place the thresholds on a grid of powers of two with spacing $d=n^{\Theta(1)}$ in the exponent, and choose the offset of the grid that makes the queues short. Every entry of Huffman's algorithm lies in exactly one interval $[2^{e-1},2^{e})$, so the queue sizes over all exponents add up to $O(n)$, and some offset of the grid sees only $O(n/d)$ of them. Neighbouring cells with few frequencies are grouped into one band. A queue size changes by more than a constant only close above an update, so the total size of all queues stays $O(n/d+q^2)$ during an epoch of $q$ updates (\cref{lem:bands}). When the frequencies are polynomially bounded, all of them fit into a single band that receives nothing from below, and this band is handled by \cref{alg:overview-deletions}. So that algorithm is a special case of the general one.

We treat bands in three different ways. A band is \emph{small} if it has at most $n^{0.83}$ frequencies at the start of the epoch, and \emph{large} otherwise, so there are at most $n^{0.17}$ large bands. A small band is \emph{dirty} if an update of the current epoch lies in it or just below it, and \emph{clean} otherwise; each update makes $O(1)$ bands dirty. After every update, we process all bands from the lowest to the highest, as in \cref{alg:overview-general}.
\begin{itemize}
\item A dirty small band simply runs the merges of Huffman's algorithm on its incoming queue and its frequencies. This costs $O(n^{0.83})$ plus the size of its queue.
\item A clean small band uses a static index, built at the start of the epoch, that turns its incoming queue into its outgoing queue in time nearly linear in the sizes of the two queues (\cref{alg:overview-static}).
\item A large band uses the prefix-path algorithm of \cref{alg:overview-large}.
\end{itemize}

\begin{algorithm}[t]
\caption{Frequencies of arbitrary size (overview)}
\label{alg:overview-general}
\begin{algorithmic}[1]
\Procedure{StartEpoch}{}
  \State run Huffman's algorithm on the snapshot, choose the grid offset, and form the bands \Comment{\cref{sec:value-bands}}
  \ForAll{clean small bands $B$}
    \State build the static index of $B$ \Comment{\cref{sec:static-bands}}
  \EndFor
  \ForAll{large bands $B$}
    \State compute the sorted list of $B$, its core list $C$, and the coin oracle of $C$ \Comment{\cref{sec:prefix-paths}}
    \State build the index for targets near thresholds \Comment{\cref{sec:fast-paths}}
  \EndFor
\EndProcedure
\Procedure{StartShortEpoch}{}
  \ForAll{large bands $B$}
    \State recompute the sorted list of $B$ as a reference, and build the jump index \Comment{\cref{sec:fast-paths}}
  \EndFor
\EndProcedure
\Procedure{Update}{insert or delete one frequency}
  \State start a new epoch or short epoch if one has ended, and record the update
  \State $Q\gets$ empty list;\ \ $\mu\gets0$
  \ForAll{bands $B$, from the lowest to the highest}
    \If{$B$ is small and dirty}
      \State $(Q,c)\gets$ the result of running Huffman's merges on $Q$ and the frequencies of $B$
    \ElsIf{$B$ is small and clean}
      \State $(Q,c)\gets$ \Call{StaticBand}{$B,Q$} \Comment{\cref{alg:overview-static}}
    \Else
      \State $(Q,c)\gets$ \Call{LargeBand}{$B,Q$} \Comment{\cref{alg:overview-large}}
    \EndIf
    \State $\mu\gets\mu+c$
  \EndFor
  \State \Return $\mu$
\EndProcedure
\end{algorithmic}
\end{algorithm}

Both kinds of indexed bands reduce their task to \emph{forest costs}. Let $Q$ be the incoming queue of a band $[\tau,\tau')$, with $m$ entries, let $W$ be its frequencies, and let $c_j$ be the total cost of the first $j$ merges on $Q\cup W$, ignoring the threshold $\tau'$. The $j$th merged entry is $c_j-c_{j-1}$. Let $j_+$ be the number of merges with sum below $\tau'$. Then the band costs $c_{j_+}$, and its outgoing queue consists of the largest remaining entries among $Q$, $W$ and the merged entries. Only the merges with sums in $[\tau'/2,\tau')$ and one more can contribute to it, and there are only $O(1+m(\tau'))$ of them. So a band only needs the forest costs $c_j$ for $j$ in a window $[j_0,j_+]$ of $O(1+m(\tau'))$ indices (\cref{lem:recover-queue}).

We now explain how a band without updates is processed. For a clean band, $W$ is fixed during the epoch, and we express every forest cost through the cheapest-coin function of $W$. Fix a depth cap $k$ that exceeds the height of the forests of the band; since a band spans $d$ binary exponents, $k=O(d+\log n)$. Let $\phi(x)$ be the cheapest set of coins of total width exactly $x$, where every frequency of $W$ provides one coin of each width $1,2,\dots,2^{k-1}$. In an optimal forest, the entries of $Q$ have only a few different depths: there are numbers $\ell$, $p$ and $e\le2$ such that, from the largest to the smallest entry of $Q$, $m-p$ entries have depth $\ell$, $p-e$ entries have depth $\ell+1$, and $e$ entries have depth $\ell+2$ (\cref{lem:incoming-depths}). The entries of $Q$ then use a known part of the total width, and the frequencies of $W$ use the rest, which gives
\begin{align*}
  c_j
  &=\min_{\ell,p,e}\Big(\phi\big((j-m)\,2^k+(4m-2p-e)\,2^{k-\ell-2}\big)\\
  &\hspace{6em}+\ell\cdot\low_m(Q)+\low_p(Q)+\low_e(Q)\Big).
    && \why{\cref{lem:forest-formula}}
\end{align*}
Only $O(1)$ values of $\ell$ occur in the window, and for fixed $\ell$ and $e$ the matrix of these values, with rows $j$ and columns $p$, is Monge~\cite{aggarwal1987}. So all row minima are found with $O(m+m(\tau'))$ evaluations of $\phi$ (\cref{lem:monge}). A direct evaluation of $\phi$ would cost $O(k)$, but all arguments here have a special form, and an index built at the start of the epoch evaluates $\phi$ at them in polylogarithmic time (\cref{lem:skip}). \Cref{alg:overview-static} summarizes the procedure.

\begin{algorithm}[t]
\caption{A band without updates (overview)}
\label{alg:overview-static}
\begin{algorithmic}[1]
\Procedure{StaticBand}{$B,Q$}
  \State find $j_0$, $j_+$ and the depths $\ell$ that occur in the window \Comment{precomputed envelopes, \cref{sec:static-bands}}
  \ForAll{the $O(1)$ choices of $\ell$ and $e$}
    \State find the row minima of the Monge matrix for $j\in[j_0,j_+]$ \Comment{\cref{lem:monge}}
    \State evaluating each entry with the index for $\phi$ \Comment{\cref{lem:skip}}
  \EndFor
  \State $c_j\gets$ the smallest of these minima, for every $j\in[j_0,j_+]$
  \State \Return the outgoing queue and the cost $c_{j_+}$, read off from $c_{j_0},\dots,c_{j_+}$ \Comment{\cref{lem:recover-queue}}
\EndProcedure
\end{algorithmic}
\end{algorithm}

We now turn to bands with updates. A large band may contain updates, so its index cannot be static. One may try \cref{alg:overview-deletions} on the band and treat the incoming queue as inserted frequencies. But then every entry of the queue becomes an event at every level of the band, which costs the size of the queue times the number of levels, and an adversary can make this product almost linear in $n$. We avoid this with a formula in which the queue appears only once.

Merge the leaves of the band, including its incoming queue $Q$, with all its merged entries into one sorted list $Z$. Let $\pi(t)$ be the sum of the first $t$ entries of $Z$, and let $\chi(t)$ be twice the number of merged entries among them. The children of these merged entries are exactly the first $\chi(t)$ entries of $Z$, and the forest costs are $c_j=\pi(2j)$. Following the path $t,\chi(t),\chi(\chi(t)),\dots$ eventually reaches a prefix that lies inside $Q$; we call its length the \emph{base rank} $\beta(t)$, and the number of steps the \emph{generation} of $t$. We replace the frequencies of the band by one fixed sorted list $C$, the \emph{core list}, obtained by trimming the frequencies in blocks as in \cref{sec:deletions}, and we use the same list at every level. Unfolding the path of $t$ for $a$ steps then gives
\begin{align*}
  \pi(t)
  &=v_{\mathsf{path}}+\min_{\kappa}\Big(\low_\kappa(Q)+\phi_a\big(2^{a-1}t-\delta_{\mathsf{path}}/2-\kappa/2\big)\Big),
    && \why{\cref{lem:prefix-formula}}
\end{align*}
where $\phi_a$ is the cheapest-coin function of $C$ on $a$ levels, and $\delta_{\mathsf{path}}$ and $v_{\mathsf{path}}$ collect the count and the cost of the frequencies outside $C$ along the path. The minimum is over even base ranks $\kappa\le m$, and its smallest minimizer is the base rank $\beta(t)$. If the path is stopped earlier, at a rank whose value is stored, the formula uses that rank in place of $\kappa$, and the base rank is read from what is stored there. The point is that the incoming queue now appears once, through the single free variable $\kappa$, instead of once at every level. As in \cref{sec:deletions}, the ranks of each generation are cut into \emph{pieces} on which $\delta_{\mathsf{path}}$ and $v_{\mathsf{path}}$ are fixed, and a few ranks whose path crosses a damaged block are evaluated directly.

With this formula, the band needs $\pi(2j)$ for the $O(1+m(\tau'))$ indices $j$ of its window, which lie in $O(1)$ generations. Within a generation the base rank is nondecreasing, so we evaluate the middle row with all candidates, and recurse on both halves with the candidates restricted by its minimizer, as in \cref{lem:monge}. Two costs remain for a single row: the number of candidates $\kappa$, which can be as large as $m$, and the number of levels $a$ of $\phi_a$, which can be as large as $k$. We reduce both with data structures that we construct in \cref{sec:fast-paths}; here we only explain why they work.

To reduce the number of candidates, we keep a \emph{reference copy} of the band: its sorted list, recomputed after every $q'$ updates, for a small $q'$. Each of these updates moves every position of the sorted list by only $O(1)$, so the path of a rank in the current list stays within $O(q')$ of the path in the reference copy at every step. Following the reference path and widening it by $O(q')$ per step gives an interval, called a \emph{corridor}, that surely contains the base rank $\beta(t)$. A corridor may contain many candidates, but only few of them are actual base ranks: a composition of monotone maps that are known up to a small error per step can only produce a few distinct values within the error. Moreover, a candidate that is not the base rank of any rank of one generation is not the base rank of any rank of the next one. So we cut the candidates into groups, and whenever a whole group lies inside some corridor, we keep only its few attained members and \emph{retire} the rest. After this, every corridor contains few candidates, which already gives a slow but sufficient way to evaluate $\pi$ and $\chi$ at any single rank.

To reduce the number of levels, we let a row skip $r$ levels at once. At every level, the oracle of $\phi_a$ makes one choice, the number of coins it takes, and this choice changes only when the target crosses a threshold. If the target stays far from all thresholds, the next $r$ choices depend only on an approximate target. This approximate target can be predicted from the reference copy: the recent updates only shift the offsets along the path by a constant, and this shift cancels out in the formula. So for every rank of the reference copy we precompute the effect of the next $r$ levels, and we contract these jumps into one \emph{jump index}, rebuilt with every reference copy. If instead the target is close to a threshold, a tiny error can change a choice, and prediction fails. For this case we use a second table, built once per epoch, that records the behaviour of the next $r$ levels for all targets near each threshold. It is small because the total width spent in the first levels of the oracle is monotone in the target, so this behaviour changes only at a few targets. Finally, we prescribe in advance a few \emph{cuts}, ranks where a path stops early and uses a stored exact value, so that every long path is always in one of these two situations.

With these, a row with $z$ candidates costs $\softO(z+k/r+q'r)$ (\cref{lem:row}): every jump advances $r$ levels, and only near the $q'$ recent updates do we take single steps. \Cref{alg:overview-large} summarizes the procedure.

\begin{algorithm}[t]
\caption{A band with updates (overview)}
\label{alg:overview-large}
\begin{algorithmic}[1]
\Procedure{LargeBand}{$B,Q$}
  \State compute the generations and their pieces, with the offsets of the core list \Comment{\cref{sec:prefix-paths}}
  \State retire base-rank candidates and place the cuts \Comment{\cref{sec:fast-paths}}
  \State find $j_0$ and $j_+$ by binary search, using single evaluations of $\pi$
  \ForAll{generations $G$ that contain a rank $2j$ with $j\in[j_0,j_+]$}
    \State \Call{Rows}{the ranks $2j\in G$, all candidates $\kappa$}
  \EndFor
  \State \Return the outgoing queue and the cost $c_{j_+}=\pi(2j_+)$, read off from the rows \Comment{\cref{lem:recover-queue}}
\EndProcedure
\Procedure{Rows}{ranks $t_1<\dots<t_h$, candidate range $K$}
  \State $t\gets$ the middle rank;\ \ evaluate $\pi(t)$ and $\beta(t)$ over $\kappa\in K$ \Comment{jumps of $r$ levels, \cref{lem:row}}
  \State \Call{Rows}{the ranks before $t$, the candidates in $K$ that are at most $\beta(t)$}
  \State \Call{Rows}{the ranks after $t$, the candidates in $K$ that are at least $\beta(t)$}
\EndProcedure
\end{algorithmic}
\end{algorithm}

Finally, the update time is the sum of three kinds of costs: the work that is linear in the queue sizes, which is $\softO(n/d+q^2)$ per update; the work on dirty small bands, which is $O(q\,n^{0.83})$; and the work on the large bands. The preprocessing at the start of an epoch and of a short epoch is spread over the updates of the previous one. The bottleneck is the tradeoff in the large bands. Reading all rows costs about $(n/d)(k/r+q'r)$ per update, and rebuilding the jump index costs about $nr^2$ every $q'$ updates. With $d=n^{0.009}$, $r=n^{0.0015}$ and $q'=n^{0.0045}$, both are $n^{0.9985}$, and the other parameters are chosen so that no other term is larger. This gives an amortized time of $\softO(n^{0.9985})$ per update (\cref{sec:unbounded-analysis}). We made no attempt to optimize this exponent.

Finally, the algorithm can report codewords (\cref{sec:codewords}). We fix the Huffman tree in which merged entries of equal value are merged in the order of their creation, since other ways of breaking ties can give different depths, and we fix the canonical code of this tree: listing the frequencies from the largest to the smallest, every frequency of depth $d$ receives the next interval of length $2^{-d}$ in $[0,1)$, and its codeword is the first $d$ bits of the start of this interval. To compute it, we only need the depth of the frequency and the sum of $2^{-d'}$ over all larger frequencies. Both come from the same sorted list as before: the entries of depth larger than $j$ in the Huffman tree are exactly the first $t_j$ entries of the sorted list of all entries, where $t_0=2n-2$ and $t_{j+1}$ is twice the number of merged entries among the first $t_j$. This path can be very long, but at every threshold $\tau$ it is described by two numbers: the entries of the queue $Q(\tau)$ have only two different depths, and a few of the smallest ones are one level deeper. These two numbers already give the sum of $2^{-d'}$ over all frequencies above $\tau$. After every update, we compute them for all thresholds from the top down, with one more evaluation per band. A query then follows the path only inside the band of the queried frequency, which takes truly sublinear time, and writes out the codeword.

\newpage
\section{From Huffman Codes to Prefix Sums}
\label{sec:prefix-sums}

In this section we fix a multiset $A$ of $n\ge2$ frequencies and a number $k$ of levels. We show that $\MinimumEncodedLength(A)$ is a prefix sum of a list built by the package-merge algorithm of Larmore and Hirschberg~\cite{larmore1990package}. The results are classical; we include short proofs because we use the exact statements later.

\subsection{How deep can a Huffman tree be?}

\begin{lemma}
\label{lem:depth}
Let $A$ have total frequency at most $w$. Then the tree built by Huffman's algorithm has depth at most $2\log w+1$.
\end{lemma}

\begin{proof}
For a node $x$ of the tree, let $w_x$ be its weight, that is, the sum of the frequencies below it. Take any node $x$ that has a grandparent. When Huffman's algorithm merges $x$ with a sibling $y$, these two are the two smallest available nodes, so every other available node has weight at least $w_x$. The parent of $x$ is later merged with some node $z$. Every node available at that time was either available already, and then has weight at least $w_x$, or was created later as a sum of such nodes. Hence $w_z\ge w_x$, and the grandparent of $x$ has weight
\[
  w_x+w_y+w_z\ \ge\ w_x+w_z\ \ge\ 2w_x.
\]
So weights at least double every two steps toward the root. A leaf has weight at least $1$ and the root has weight at most $w$. A leaf at depth $d$ therefore satisfies $2^{\lfloor d/2\rfloor}\le w$, which gives $d\le 2\log w+1$.
\end{proof}

\subsection{The coin formulation}

Fix $k\ge1$. Every frequency $f_r$ of $A$ gives one \emph{coin} at each level $i\in\{0,\dots,k-1\}$. The coin of $f_r$ at level $i$ has \emph{width} $2^i$ and \emph{cost} $f_r$. (We index frequencies by $r$ here and below, because $i$ denotes a level.) Coins of the same frequency at different levels are different coins and can be chosen independently. The width and cost of a set of coins are the sums over its coins. For $-1\le i\le k-1$ and an integer $x$, let
\[
  \opt_i(x)=\text{the minimum cost of a set of coins of levels $0,\dots,i$ whose total width is exactly $x$}.
\]
If no such set exists, $\opt_i(x)=+\infty$. In particular $\opt_{-1}(0)=0$ and $\opt_{-1}(x)=+\infty$ for $x\ne0$.

\begin{lemma}
\label{lem:coins}
If $k$ is larger than the depth of some optimal tree for $A$, then $\MinimumEncodedLength(A)=\opt_{k-1}\big((n-1)2^k\big)$.
\end{lemma}

\begin{proof}
First we show $\opt_{k-1}((n-1)2^k)\le\MinimumEncodedLength(A)$. Take an optimal tree of depth less than $k$, and let $d_r$ be the depth of $f_r$. An optimal tree is full, so Kraft's inequality~\cite{kraft1949,mcmillan1956} holds with equality: $\sum_r 2^{-d_r}=1$. For every $r$, choose the $d_r$ coins of $f_r$ of the highest levels $k-1,k-2,\dots,k-d_r$. They have total cost $f_r\,d_r$ and total width
\[
  2^{k-1}+2^{k-2}+\dots+2^{k-d_r}=2^k-2^{k-d_r}.
\]
Summing over all $r$, the total cost is $\MinimumEncodedLength(A)$ and the total width is
\begin{align*}
  \sum_{r=1}^n\big(2^k-2^{k-d_r}\big)
  &= n\,2^k-2^k\sum_{r=1}^n2^{-d_r}\\
  &= n\,2^k-2^k && \why{Kraft equality}\\
  &= (n-1)2^k.
\end{align*}

Next we show $\MinimumEncodedLength(A)\le\opt_{k-1}((n-1)2^k)$. Take a set of coins of width exactly $(n-1)2^k$, and let $d_r$ be the number of its coins that belong to $f_r$. Its cost is $\sum_r f_r\,d_r$. Replace the $d_r$ coins of $f_r$ by the $d_r$ coins of $f_r$ with the highest levels. This keeps the cost and can only increase the width, so
\begin{align*}
  (n-1)2^k
  &\le \sum_{r=1}^n\big(2^k-2^{k-d_r}\big) && \why{highest levels have the largest widths}\\
  &= n\,2^k-2^k\sum_{r=1}^n2^{-d_r}.
\end{align*}
Rearranging gives $\sum_r2^{-d_r}\le1$. Since $n\ge2$, this also forces $d_r\ge1$ for every $r$. By~\eqref{eq:kraft}, there is a prefix-free code with lengths $d_1,\dots,d_n$, whose encoded length is $\sum_r f_r\,d_r$.
\end{proof}

\subsection{The package-merge lists}

We now define the lists of \cref{sec:overview} formally. All lists are sorted in nondecreasing order. For a sorted list $Z$, let $\pairs(Z)$ be the list of sums $Z[1]+Z[2],\ Z[3]+Z[4],\dots$, where a final unpaired entry is dropped. The entries of $\pairs(Z)$ are called \emph{packages}. Since $Z$ is sorted, so is $\pairs(Z)$. Let $M_{-1}$ be the empty list and, for $i\ge0$,
\[
  M_i=\merge\big(A,\ \pairs(M_{i-1})\big).
\]
When a fresh frequency and a package are equal, the fresh frequency comes first. Entries of $M_i$ that come from $A$ are called \emph{fresh}. Finally,
\[
  \sigma_i(t)=\text{the sum of the first $t$ entries of $M_i$},\qquad 0\le t\le|M_i|.
\]
Note that $|M_i|=n+\lfloor|M_{i-1}|/2\rfloor<2n$. The sum of the first $p$ packages of $M_{i-1}$ is $\sigma_{i-1}(2p)$, and the $p$th package equals $\sigma_{i-1}(2p)-\sigma_{i-1}(2p-2)$.

\begin{lemma}
\label{lem:package-merge}
For every $i\ge-1$ and every integer $t\ge0$, we have $\opt_i(t\cdot2^i)=\sigma_i(t)$ if $t\le|M_i|$, and $\opt_i(t\cdot2^i)=+\infty$ if $t>|M_i|$.
\end{lemma}

\begin{proof}
We use induction on $i$. For $i=-1$, the only set of coins is the empty set, and $|M_{-1}|=0$, so the claim holds. Let $i\ge0$. A set of coins of levels $0,\dots,i$ with total width $t\cdot2^i$ splits into its coins of level $i$, say $j\le n$ of them, and its coins of lower levels. The level-$i$ coins have width $j\cdot2^i$, so the lower coins have width $(t-j)2^i=2p\cdot2^{i-1}$ with $p=t-j$. The cheapest choice for the level-$i$ part is the $j$ smallest frequencies. Therefore
\[
  \opt_i(t\cdot 2^i)=\min_{\substack{p+j=t\\ 0\le j\le n,\ p\ge0}}\Big(\opt_{i-1}(2p\cdot2^{i-1})+\low_j(A)\Big).
\]
By induction, the term with a given $p$ is finite if and only if $2p\le|M_{i-1}|$, that is, $p\le\lfloor|M_{i-1}|/2\rfloor$, which is the number of packages of $M_{i-1}$. So the minimum is finite if and only if $t\le n+\lfloor|M_{i-1}|/2\rfloor=|M_i|$. In this case,
\begin{align*}
  \opt_i(t\cdot 2^i)
  &=\min_{p+j=t}\Big(\sigma_{i-1}(2p)+\low_j(A)\Big)
     && \why{induction}\\
  &=\min_{p+j=t}\Big(\text{first $p$ packages of $M_{i-1}$}+\text{first $j$ entries of $A$}\Big)\\
  &=\sigma_i(t),
     && \why{merging takes the $t$ smallest}
\end{align*}
where $p$ ranges over the numbers of packages and $j$ over $0,\dots,n$. The last step holds because both lists are sorted: among all ways to pick a prefix of each list with $t$ entries in total, the cheapest one takes the $t$ smallest entries of their merge.
\end{proof}

Combining \cref{lem:coins,lem:package-merge} with $(n-1)2^k=(2n-2)2^{k-1}$ gives the identity we use.

\begin{corollary}
\label{cor:answer}
If $k$ is larger than the depth of some optimal tree for $A$ and $n\ge2$, then $\MinimumEncodedLength(A)=\sigma_{k-1}(2n-2)$.
\end{corollary}

The following description of a prefix of $M_i$ is used throughout.

\begin{observation}
\label{obs:split}
For $0\le t\le|M_i|$, let $p(t)$ be the number of packages and $j(t)=t-p(t)$ the number of fresh entries among the first $t$ entries of $M_i$. Then the fresh entries are the $j(t)$ smallest frequencies of $A$, and
\[
  \sigma_i(t)=\sigma_{i-1}\big(2p(t)\big)+\low_{j(t)}(A).
\]
Both $p(t)$ and $j(t)$ are nondecreasing in $t$.
\end{observation}

\section{An Oracle for Cheapest Coins}
\label{sec:oracle}

Our pieces need fast evaluations of cheapest-coin functions over a \emph{fixed} set of coins. In this section we build such an oracle. The setting is self-contained.

Let $C_0,C_1,\dots,C_r$ be nonempty sorted lists of positive integers. A coin of list $C_\ell$ has width $2^\ell$ and its cost is its value. For $0\le\ell\le r$ and an integer $x$, let
\[
  g_\ell(x)=\text{the minimum cost of a set of coins from $C_0,\dots,C_\ell$ with total width exactly $x$}.
\]
Let $\mathsf{cap}_\ell=\sum_{\ell'\le\ell}|C_{\ell'}|\,2^{\ell'}$ be the total width of all these coins.

\begin{observation}
\label{obs:domain}
The function $g_\ell$ is finite exactly on the integer interval $[0,\mathsf{cap}_\ell]$.
\end{observation}

\begin{proof}
Every list is nonempty, so $\mathsf{cap}_{\ell-1}\ge1+2+\dots+2^{\ell-1}=2^\ell-1$. By induction, $g_{\ell-1}$ is finite on $[0,\mathsf{cap}_{\ell-1}]$. Adding $j$ coins of width $2^\ell$ shifts this interval by $j\,2^\ell$, and consecutive shifts overlap or touch because the interval has length at least $2^\ell-1$. So the union over $j=0,\dots,|C_\ell|$ is all of $[0,\mathsf{cap}_\ell]$.
\end{proof}

\subsection{Going up one level}

Write $a=2^\ell$ for the width of the coins of $C_\ell$, and let $w_1\le\dots\le w_m$ be the entries of $C_\ell$. Choosing $j$ coins of $C_\ell$ costs at least $\low_j(C_\ell)$, so
\begin{equation}
\label{eq:one-level}
  g_\ell(x)=\min_{0\le j\le m}\Big(\low_j(C_\ell)+g_{\ell-1}(x-j\,a)\Big).
\end{equation}
For a function $g$ and a step $a$, we write $\Delta_a g(x)=g(x)-g(x-a)$. The key structural fact is that these differences are sorted.

\begin{lemma}[Sorted differences]
\label{lem:sorted-differences}
For every $0\le\ell\le r$, the function $\Delta_{2^{\ell+1}}g_\ell(x)$ is nondecreasing in $x$ on $[2^{\ell+1},\mathsf{cap}_\ell]$.
\end{lemma}

\begin{proof}
We use induction on $\ell$. For $\ell=0$, $g_0(x)=\low_x(C_0)$, so $\Delta_2g_0(x)=C_0[x-1]+C_0[x]$. This is a sum of two consecutive entries of a sorted list, hence nondecreasing.

Now let $\ell\ge1$, write $a=2^\ell$, $\gamma=g_{\ell-1}$, $g=g_\ell$ and $c=\mathsf{cap}_{\ell-1}$. By induction, $\Delta_a\gamma(x)$ is nondecreasing on $[a,c]$. We first show that $\Delta_ag(x)$ is nondecreasing on $[a,\mathsf{cap}_\ell]$.

Fix a residue $0\le\rho<a$ and look at the arithmetic progression $\rho,\rho+a,\rho+2a,\dots$. Note $\rho\le a-1\le c$ by \cref{obs:domain}. Along this progression, $\gamma$ increases by the entries of the list
\[
  E_\rho=\big(\Delta_a\gamma(\rho+a),\ \Delta_a\gamma(\rho+2a),\ \dots\big),
\]
which stops at the last argument that is at most $c$. The list $E_\rho$ is sorted by the induction hypothesis. So $\gamma(\rho+ha)=\gamma(\rho)+\low_h(E_\rho)$. Plugging this into~\eqref{eq:one-level} at $x=\rho+ha$ gives
\begin{align*}
  g(\rho+h a)
  &=\min_{j}\Big(\low_j(C_\ell)+\gamma(\rho+(h-j)a)\Big)\\
  &=\gamma(\rho)+\min_{j}\Big(\low_j(C_\ell)+\low_{h-j}(E_\rho)\Big)\\
  &=\gamma(\rho)+\low_h\big(\merge(C_\ell,E_\rho)\big).
     && \why{$t$ smallest of two sorted lists}
\end{align*}
So along the progression, the differences of $g$ are exactly the entries of $E'_\rho=\merge(C_\ell,E_\rho)$, in order: $\Delta_ag(\rho+ha)=E'_\rho[h]$.

It remains to compare different residues. For a number $y$, let $\#_\rho(y)$ be the number of entries of $E_\rho$ that are at most $y$. Reading $\Delta_a\gamma(a),\Delta_a\gamma(a+1),\dots,\Delta_a\gamma(c)$ in order, we see the first entries of $E_0,E_1,\dots,E_{a-1}$, then their second entries, and so on. This sequence is sorted, so the entries at most $y$ form a prefix of it. In terms of counts, this means
\begin{equation}
\label{eq:counts}
  \#_0(y)\ \ge\ \#_1(y)\ \ge\ \dots\ \ge\ \#_{a-1}(y)\ \ge\ \#_0(y)-1\qquad\text{for every }y.
\end{equation}
Conversely, if~\eqref{eq:counts} holds for every $y$ (and the list lengths satisfy the same pattern), then reading the lists in this interleaved order gives a sorted sequence. Indeed, since every list is sorted, the entries at most $y$ are the first $\#_\rho(y)$ entries of every $E_\rho$, and~\eqref{eq:counts} says exactly that their positions form a prefix of the interleaved order. If the sequence were not sorted, some entry would be larger than the next one, and for $y$ equal to the next one this set of positions would not be a prefix. Merging every $E_\rho$ with the same list $C_\ell$ adds the same number, the number of entries of $C_\ell$ at most $y$, to every count. So~\eqref{eq:counts} still holds for the lists $E'_\rho$, and their lengths still follow the same pattern. Hence the interleaved sequence of the $E'_\rho$, which is $\Delta_ag(a),\Delta_ag(a+1),\dots,\Delta_ag(\mathsf{cap}_\ell)$, is sorted.

Finally, for $x\in[2a,\mathsf{cap}_\ell]$,
\[
  \Delta_{2a}g(x)=\Delta_ag(x)+\Delta_ag(x-a),
\]
a sum of two nondecreasing functions of $x$. This proves the lemma for $\ell$.
\end{proof}

A convexity property of the same flavor, layered convexity, is used in the \MPC algorithm of Seddighin and Seddighin~\cite{seddighin2026mpc}. The dynamic oracle needs more than convexity along each residue class. The proof shows that the differences $\Delta_ag_\ell$ with step $a=2^\ell$ are sorted on the whole range, across all residues modulo $a$, because the lists of the residues interleave as in~\eqref{eq:counts}. This gives a single increasing sequence of thresholds per level (\cref{lem:thresholds}), so that a query takes one binary search per level. It also makes the differences with step $2^{\ell+1}$ sorted, so that the property carries over from one level to the next.

\subsection{One threshold per coin}

\Cref{lem:sorted-differences} tells us which $j$ is optimal in~\eqref{eq:one-level}. We extend $\Delta_ag_{\ell-1}(y)$ by $+\infty$ for $y>\mathsf{cap}_{\ell-1}$, only to define the thresholds. For $1\le j\le m$, define the threshold
\[
  \theta_j=(j-1)a+\min\{y\ge a:\ \Delta_ag_{\ell-1}(y)\ge w_j\}.
\]
The minimum exists and is at most $\mathsf{cap}_{\ell-1}+1$.

\begin{lemma}
\label{lem:thresholds}
The thresholds satisfy $\theta_1<\theta_2<\dots<\theta_m$. For $0\le x\le\mathsf{cap}_\ell$, the value $j^*=|\{j:\theta_j\le x\}|$ is the largest $j$ that attains the minimum in~\eqref{eq:one-level}.
\end{lemma}

\begin{proof}
Write $c=\mathsf{cap}_{\ell-1}$, so that $\mathsf{cap}_\ell=c+ma$. A count $j$ is \emph{feasible} if $0\le x-ja\le c$, so that the term of $j$ in~\eqref{eq:one-level} is finite by \cref{obs:domain}. The feasible counts form the range $[j_{\mathsf{lo}},j_{\mathsf{hi}}]$, where
\[
  j_{\mathsf{lo}}=\max\Big\{0,\Big\lceil\frac{x-c}{a}\Big\rceil\Big\}\qquad\text{and}\qquad j_{\mathsf{hi}}=\min\Big\{m,\Big\lfloor\frac xa\Big\rfloor\Big\},
\]
which is nonempty since $0\le x\le c+ma$. Let $\mathsf{val}(j)=\low_j(C_\ell)+g_{\ell-1}(x-ja)$ for feasible $j$. For $j_{\mathsf{lo}}<j\le j_{\mathsf{hi}}$, both $j-1$ and $j$ are feasible, and
\[
  \mathsf{val}(j)-\mathsf{val}(j-1)=w_j-\Delta_ag_{\ell-1}(y_j),\qquad y_j=x-(j-1)a\in[a,c].
\]
As $j$ grows, $w_j$ grows and $y_j$ shrinks, so $\Delta_ag_{\ell-1}(y_j)$ shrinks by \cref{lem:sorted-differences}. Hence these steps are nondecreasing in $j$, that is, $\mathsf{val}$ is convex on $[j_{\mathsf{lo}},j_{\mathsf{hi}}]$, and its largest minimizer is $j_{\mathsf{lo}}$ plus the number of steps that are at most zero. A step $j$ is at most zero if and only if $\Delta_ag_{\ell-1}(y_j)\ge w_j$. Since $y_j\in[a,c]$ and $\Delta_ag_{\ell-1}$ is nondecreasing there, this happens if and only if $y_j\ge\theta_j-(j-1)a$, that is, $x\ge\theta_j$.

It remains to compare with the counts outside the feasible range. If $j\le j_{\mathsf{lo}}$ and $j\ge1$, then $x-(j-1)a>c$, so $\theta_j-(j-1)a\le c+1\le x-(j-1)a$, that is, $\theta_j\le x$. If $j>j_{\mathsf{hi}}$, then $x-(j-1)a<a\le\theta_j-(j-1)a$, that is, $\theta_j>x$. Together with the first part,
\[
  \{j:\theta_j\le x\}=\{1,\dots,j_{\mathsf{lo}}\}\cup\{j\in(j_{\mathsf{lo}},j_{\mathsf{hi}}]:\ \text{step $j$ is at most zero}\},
\]
since the steps that are at most zero form a prefix of $(j_{\mathsf{lo}},j_{\mathsf{hi}}]$. So $j^*$ is the largest minimizer.

For the order of the thresholds: $\theta_j-(j-1)a$ is nondecreasing in $j$ because $w_j$ is, and $(j-1)a$ is strictly increasing.
\end{proof}

\subsection{The oracle}

\begin{lemma}
\label{lem:oracle}
Let $C_0,\dots,C_r$ be nonempty sorted lists, each of length at most $n$, with entries at most $u$. After preprocessing in $O(n\,r^2(r+\log n)\log n)$ time, the oracle answers each query ``$g_\ell(x)$'' for any $\ell\le r$ and any integer $x$ in $O(r\log n)$ time. It uses $O(nr)$ space.
\end{lemma}

\begin{proof}
We store, for every level $\ell\ge1$, the thresholds $\theta_1,\dots,\theta_{|C_\ell|}$, and for every level the prefix sums of $C_\ell$.

To answer a query, if $x\notin[0,\mathsf{cap}_\ell]$, return $+\infty$. Otherwise, by \cref{lem:thresholds}, binary search gives $j^*$, and $g_\ell(x)=\low_{j^*}(C_\ell)+g_{\ell-1}(x-j^*2^\ell)$. We continue at level $\ell-1$ with the target $x-j^*2^\ell$. At level $0$, $g_0(x)=\low_x(C_0)$. Each level costs $O(\log n)$, so a query costs $O(r\log n)$.

For the preprocessing, we build the levels from the bottom up. The thresholds of level $\ell$ only need queries to levels below $\ell$, which are already built. One threshold is a binary search for the smallest $y$ in $[a,\mathsf{cap}_{\ell-1}+1]$ with $\Delta_ag_{\ell-1}(y)\ge w_j$; this search is valid because $\Delta_ag_{\ell-1}$ is nondecreasing. Since $\mathsf{cap}_{\ell-1}\le n\,2^{r}$, the search takes $O(r+\log n)$ steps, and each step makes two queries. There are at most $n\,r$ thresholds in total. Multiplying gives the bound.
\end{proof}

\begin{remark}
\label{rem:prefix-levels}
Building the oracle for $C_0,\dots,C_r$ also gives the oracle for $C_0,\dots,C_\ell$ for every $\ell<r$: a query simply starts at level $\ell$.
\end{remark}

\section{Bounded Frequencies, Insertions Only}
\label{sec:warmup}

In this section only insertions are allowed. This case already contains the two main ideas, pieces and their construction by bisection, without the complications caused by deletions. We prove the following theorem.

\begin{theorem}
\label{thm:insertions}
If only insertions are allowed, the optimal encoded length can be maintained in $O(\sqrt n\,\log^6(nu))$ amortized time per insertion.
\end{theorem}

\subsection{Epochs, snapshots, and the oracle}

The algorithm works in \emph{epochs}. At the start of an epoch, let $\Snap A=(\bar f_1,\dots,\bar f_{\nbar})$ be the current multiset in sorted order (the \emph{snapshot}), so $\nbar=|\Snap A|$. The snapshot keeps this indexing for the whole epoch. If $\nbar<4$, the epoch consists of a single update, after which we run Huffman's algorithm from scratch. Otherwise we set
\[
  q=\lfloor\sqrt{\nbar}\,\rfloor,\qquad k=2\big\lceil\log\big((\nbar+q)u\big)\big\rceil+2,
\]
and the epoch consists of the next $q$ insertions. During the epoch $A=\Snap A\cup I$, where $I$ is the set of at most $q$ frequencies inserted during the epoch. The total frequency is always at most $(\nbar+q)u$, so by \cref{lem:depth} the Huffman tree has depth less than $k$, and \cref{cor:answer} applies with this $k$ throughout the epoch.

At the start of the epoch we build the oracle of \cref{lem:oracle} for the lists $C_0=C_1=\dots=C_{k-1}=\Snap A$, that is, every snapshot frequency gives a coin at every level. In the language of \cref{sec:oracle}, for $0\le i\le k-1$ the function
\[
  \core(i,x)=g_i(x)
\]
is the minimum cost of a set of \emph{snapshot} coins of levels $0,\dots,i$ with total width exactly $x$; a single oracle answers it for every $i$ and $x$. At the start of the epoch, $A=\Snap A$, and so $\opt_i(x)=\core(i,x)$ for all $i$ and $x$. We also set $\core(-1,0)=0$ and $\core(-1,x)=+\infty$ for $x\ne0$. Since there are no deletions, every snapshot coin is a real coin of the current multiset, so
\begin{equation}
\label{eq:core-real}
  \opt_i(x)\le\core(i,x)\qquad\text{for every $i$ and $x$}.
\end{equation}
The coins of the inserted frequencies are called \emph{markers}.

\subsection{Pieces}

\begin{definition}[Pieces, insertions only]
\label{def:piece-warmup}
Let $-1\le i\le k-1$. A \emph{piece} of level $i$ is an integer interval $[l,r]\subseteq[0,|M_i|]$ together with a pair $(x_0,c_0)$ of integers. Its \emph{formula} is
\[
  \phi(x)=c_0+\core(i,x-x_0).
\]
The piece is \emph{valid} if (a) $\opt_i(x)\le\phi(x)$ for every integer $x$ (\emph{global bound}), and (b) $\phi(t\cdot2^i)=\sigma_i(t)$ for every $t\in[l,r]$ (\emph{local equality}).
\end{definition}

We store, for every level $i$, a list $\Pi_i$ of valid pieces whose intervals partition $[0,|M_i|]$. By local equality, $\Pi_i$ lets us evaluate $\sigma_i(t)$ for any $t$: find the piece that contains $t$ by binary search, and evaluate its formula with one oracle query. At level $-1$, $\Pi_{-1}$ consists of the single piece $[0,0]$ with pair $(0,0)$, which is valid.

The following rule assigns a pair to every prefix of level $i\ge0$, using the pieces of level $i-1$. Recall from \cref{obs:split} that the first $t$ entries of $M_i$ consist of $p(t)$ packages and the $j(t)$ smallest frequencies of $A$.

\begin{definition}[The pair of a prefix]
\label{def:pair-warmup}
Let $t\in[0,|M_i|]$, $p=p(t)$ and $j=j(t)$. Let $(x',c')$ be the pair of the piece of $\Pi_{i-1}$ that contains $2p$. Let $e$ be the number of markers among the $j$ smallest frequencies of $A$, and let $v$ be their total cost. The pair of $t$ is
\[
  \big(x'+e\cdot2^i,\ c'+v\big).
\]
\end{definition}

In words: the new shift adds the width of the inserted coins that the prefix uses at level $i$, and the new base cost adds their cost.

\begin{lemma}[Representation, insertions only]
\label{lem:representation-warmup}
Let $i\ge0$ and assume that every piece of $\Pi_{i-1}$ is valid. Let $t\in[0,|M_i|]$ have pair $(x_0,c_0)$ and formula $\phi(x)=c_0+\core(i,x-x_0)$. Then $\opt_i(x)\le\phi(x)$ for every integer $x$, and $\phi(t\cdot2^i)=\sigma_i(t)$.
\end{lemma}

\begin{proof}
Use the notation of \cref{def:pair-warmup}, and let $\phi'(y)=c'+\core(i-1,y-x')$ be the formula of the lower piece.

We first prove the global bound. Fix $x$ with $\phi(x)<\infty$, and let $Z$ be a cheapest set of snapshot coins of levels $0,\dots,i$ with width $x-x_0$. Split $Z$ into its level-$i$ coins $Z_i$ and its lower coins $Z_<$, and let $z$ be the width of $Z_<$. Then $Z_<$ is a set of snapshot coins of levels below $i$ with width $z$, so
\begin{align*}
  c'+\cost(Z_<)
  &\ge c'+\core(i-1,z)
    && \why{$Z_<$ is one candidate}\\
  &=\phi'(x'+z)\\
  &\ge\opt_{i-1}(x'+z).
    && \why{global bound of the lower piece}
\end{align*}
So there is a set $S_<$ of real coins of levels below $i$ with width $x'+z$ and cost at most $c'+\cost(Z_<)$. Add to it the coins $Z_i$, which are real level-$i$ coins because nothing was deleted, and the level-$i$ coins of the $e$ markers counted in $v$. The result is a set of real coins of levels $0,\dots,i$ with
\begin{align*}
  \width
  &=(x'+z)+|Z_i|\,2^i+e\,2^i\\
  &=x'+e\,2^i+\width(Z)
    && \why{$\width(Z)=z+|Z_i|\,2^i$}\\
  &=x_0+(x-x_0)=x,\\[3pt]
  \cost
  &\le c'+\cost(Z_<)+\cost(Z_i)+v=c_0+\cost(Z)=\phi(x).
\end{align*}
Hence $\opt_i(x)\le\phi(x)$.

Next we prove local equality. By the global bound and \cref{lem:package-merge}, $\phi(t\cdot2^i)\ge\opt_i(t\cdot2^i)=\sigma_i(t)$. For the converse, we exhibit a set of snapshot coins. Since $2p$ lies in the lower piece, its local equality gives $\phi'(2p\cdot2^{i-1})=\sigma_{i-1}(2p)$, so there is a set $Z_<$ of snapshot coins of levels below $i$ with
\[
  \width(Z_<)=p\cdot2^i-x',\qquad c'+\cost(Z_<)=\sigma_{i-1}(2p).
\]
Let $Z_i$ be the level-$i$ coins of the snapshot frequencies among the $j$ smallest frequencies of $A$. These are the $j$ smallest frequencies without the $e$ markers, so $|Z_i|=j-e$ and $\cost(Z_i)=\low_j(A)-v$. The set $Z=Z_<\cup Z_i$ has
\begin{align*}
  \width(Z)&=p\cdot2^i-x'+(j-e)2^i\\
           &=t\cdot2^i-(x'+e\,2^i)
             && \why{$p+j=t$}\\
           &=t\cdot2^i-x_0,
\end{align*}
and therefore
\begin{align*}
  \phi(t\cdot2^i)
  &\le c_0+\cost(Z)\\
  &=\big(c'+\cost(Z_<)\big)+\big(v+\cost(Z_i)\big)\\
  &=\sigma_{i-1}(2p)+\low_j(A)\\
  &=\sigma_i(t).
    && \why{\cref{obs:split}}
\end{align*}
\end{proof}

So every prefix gets a correct formula. A piece is a run of consecutive prefixes with the same pair; by the lemma, such a piece is valid.

\subsection{Few pieces, found by bisection}

The pair of $t$ is determined by two numbers, which we call its \emph{tag}:
\[
  \Tag(t)=\big(\text{index in $\Pi_{i-1}$ of the piece containing $2p(t)$},\ \ e(t)\big),
\]
where $e(t)$ is the number of markers among the $j(t)$ smallest frequencies. Indeed, $v$ is determined by $e$, since the markers used are always the $e$ smallest markers.

\begin{lemma}
\label{lem:tags-warmup}
Both coordinates of $\Tag(t)$ are nondecreasing in $t$. Consequently, if $\Tag(l)=\Tag(r)$ for $l\le r$, then every $t\in[l,r]$ has the same tag. Moreover, $[0,|M_i|]$ splits into at most $|\Pi_{i-1}|+q$ maximal intervals of constant tag.
\end{lemma}

\begin{proof}
By \cref{obs:split}, $p(t)$ and $j(t)$ are nondecreasing, and so are both coordinates. The first coordinate takes at most $|\Pi_{i-1}|$ values and the second at most $q+1$ values. A nondecreasing pair of such coordinates changes at most $(|\Pi_{i-1}|-1)+q$ times.
\end{proof}

We build $\Pi_i$ with the following bisection.

\begin{algorithm}[H]
\caption{Building the pieces of level $i$}
\label{alg:build-level}
\begin{algorithmic}[1]
\Procedure{BuildLevel}{$i$}
  \State $\Pi_i\gets$ empty list
  \State \Call{Visit}{$0,\ |M_i|$}
  \State \Return $\Pi_i$
\EndProcedure
\Procedure{Visit}{$l,r$}
  \If{$\Tag(l)=\Tag(r)$}
    \State append $[l,r]$ with the pair of $l$ to $\Pi_i$, merging it with the last piece if the pairs are equal
  \Else
    \State $\mathsf{mid}\gets\lfloor(l+r)/2\rfloor$
    \State \Call{Visit}{$l,\mathsf{mid}$};\ \ \Call{Visit}{$\mathsf{mid}+1,r$}
  \EndIf
\EndProcedure
\end{algorithmic}
\end{algorithm}

\begin{lemma}
\label{lem:bisection}
\Cref{alg:build-level} outputs a partition of $[0,|M_i|]$ into valid pieces, with $|\Pi_i|\le|\Pi_{i-1}|+q$. It evaluates $O\big((|\Pi_{i-1}|+q)\log n\big)$ tags.
\end{lemma}

\begin{proof}
Every emitted interval has equal tags at its ends, so by \cref{lem:tags-warmup} all its prefixes have the same tag and hence the same pair. By \cref{lem:representation-warmup}, it is a valid piece. The intervals are emitted from left to right and cover $[0,|M_i|]$. Every emitted interval lies inside one maximal constant-tag interval, and merging equal neighbors can only reduce the count, so $|\Pi_i|\le|\Pi_{i-1}|+q$ by \cref{lem:tags-warmup}.

For the number of evaluations, look at one depth of the recursion. The intervals visited at this depth are disjoint, and an interval is split only if it contains a boundary between two maximal constant-tag intervals. So at most $|\Pi_{i-1}|+q$ intervals are split per depth. The recursion depth is $O(\log n)$, and each visited interval evaluates two tags.
\end{proof}

Starting from $|\Pi_{-1}|=1$, induction gives $|\Pi_i|\le(i+1)q+1$ for every level.

\subsection{Evaluating a tag}

To evaluate $\Tag(t)$, we need $p(t)$. Write $\pkg_p$ for the $p$th package of $M_{i-1}$ and $\fresh_j$ for the $j$th smallest frequency of $A$.

\begin{observation}
\label{obs:find-p}
Let $\mathsf{lo}=\max(0,t-n)$ and $\mathsf{hi}=\min(t,\lfloor|M_{i-1}|/2\rfloor)$. Then $p(t)$ is the smallest $p\in[\mathsf{lo},\mathsf{hi}]$ such that $p=\mathsf{hi}$ or $\pkg_{p+1}\ge\fresh_{t-p}$.
\end{observation}

\begin{proof}
The condition is monotone in $p$: as $p$ grows, $\pkg_{p+1}$ grows and $\fresh_{t-p}$ shrinks. At $p=p(t)$ it holds, because the last fresh entry of the prefix comes before the first package outside it, and on ties fresh entries come first. At $p=p(t)-1$ it fails, because the last package of the prefix comes before the first fresh entry outside it, and a package can only come before an equal fresh entry if it is strictly smaller. By monotonicity it fails for all smaller $p$ as well.
\end{proof}

\begin{lemma}
\label{lem:eval-warmup}
Given $\Pi_{i-1}$, one tag of level $i$ can be evaluated in $O(k\log^2n)$ time, after $O(q\log n)$ preprocessing per update.
\end{lemma}

\begin{proof}
Keep $\Snap A$ in a sorted array with prefix sums, and $I$ in a sorted array with prefix sums. Once per update, compute the index in $A$ of every marker by binary search. Then $\fresh_j$, $e$ for a given $j$, and $\low_j(A)$ take $O(\log n)$ time each. A package $\pkg_p=\sigma_{i-1}(2p)-\sigma_{i-1}(2p-2)$ costs two evaluations of $\sigma_{i-1}$, and each evaluation finds its piece in $\Pi_{i-1}$ by binary search and makes one oracle query, in $O(k\log n)$ time (\cref{lem:oracle}). By \cref{obs:find-p}, $p(t)$ is found by a binary search with $O(\log n)$ steps, so in $O(k\log^2n)$ time. The rest of the tag takes $O(\log n)$ time.
\end{proof}

\subsection{Proof of \texorpdfstring{\cref{thm:insertions}}{the insertion-only theorem}}

After every insertion, we rebuild $\Pi_0,\Pi_1,\dots,\Pi_{k-1}$ with \cref{alg:build-level}, and report $\sigma_{k-1}(2n-2)$, evaluated with $\Pi_{k-1}$. By \cref{cor:answer}, this is $\MinimumEncodedLength(A)$.

We first bound the time per update. Level $i$ evaluates $O(((i+1)q+1)\log n)$ tags by \cref{lem:bisection}, each in $O(k\log^2n)$ time. Summing over the $k$ levels gives
\begin{align*}
  \sum_{i=0}^{k-1}O\big((i+1)q\log n\big)\cdot O(k\log^2n)
  &=O\big(k^2q\log n\big)\cdot O(k\log^2n)\\
  &=O\big(k^3q\log^3n\big).
\end{align*}

Starting an epoch is more expensive. The oracle has $k$ levels with lists of length $\nbar$, so by \cref{lem:oracle} it takes $O(\nbar k^2(k+\log\nbar)\log\nbar)=O(\nbar k^3\log\nbar)$ time, using $k\ge\log\nbar$.

It remains to amortize. We charge the start of an epoch to the $q_{\mathsf{old}}$ updates of the previous epoch. If the previous epoch started with $\nbar_{\mathsf{old}}\ge4$ frequencies, then $\nbar\le\nbar_{\mathsf{old}}+q_{\mathsf{old}}\le2\nbar_{\mathsf{old}}$, and during the previous epoch $n\ge\nbar_{\mathsf{old}}$. So each of its updates is charged
\begin{align*}
  O\Big(\frac{\nbar k^3\log\nbar}{q_{\mathsf{old}}}\Big)
  &=O\Big(\frac{\nbar_{\mathsf{old}}k^3\log n}{\sqrt{\nbar_{\mathsf{old}}}}\Big)
    && \why{$\nbar\le2\nbar_{\mathsf{old}}$ and $q_{\mathsf{old}}=\Theta(\sqrt{\nbar_{\mathsf{old}}})$}\\
  &=O\big(\sqrt n\,k^3\log n\big).
\end{align*}
If the previous epoch had fewer than $4$ frequencies, the new snapshot has $O(1)$ frequencies and the charge is $O(k^3)$. The update itself costs $O(k^3q\log^3n)=O(\sqrt n\,k^3\log^3n)$, since $q\le\sqrt{\nbar}\le\sqrt{n}$. Finally, $k=O(\log(nu))$, because $\nbar+q\le2n$ during an epoch. Altogether, the amortized time per insertion is
\[
  O\big(\sqrt n\,k^3\log^3n\big)=O\big(\sqrt n\,\log^6(nu)\big).
\]
This proves \cref{thm:insertions}. \hfill$\square$

\section{Handling Deletions}
\label{sec:deletions}

We now allow both insertions and deletions. The overall structure is the same as in \cref{sec:warmup}: epochs, a precomputed oracle, and pieces built by bisection. The new difficulty is that the oracle may use coins that have been deleted. This section shows how trimmed blocks and pinned prefixes resolve it.

\subsection{Epochs, blocks, and cores}

Fix a sufficiently large constant $n_*$. At the start of an epoch let $\Snap A=(\bar f_1,\dots,\bar f_{\nbar})$ be the snapshot, indexed in sorted order once and for all, so $\nbar=|\Snap A|$. If $\nbar<n_*$, the epoch has a single update and we run Huffman's algorithm from scratch. Otherwise we set
\[
  q=\lfloor\nbar^{1/4}\rfloor,\qquad b=\lfloor\nbar^{1/2}\rfloor,\qquad k=2\big\lceil\log\big((\nbar+q)u\big)\big\rceil+2,
\]
and the epoch has $q$ updates. During the epoch, $A=(\Snap A\setminus D)\cup I$, where $D$ is the set of snapshot frequencies $\bar f_r$ that have been deleted, and $I$ is the set of frequencies inserted during the epoch that are still present. Every update adds at most one element to $D\cup I$, so $|D|+|I|\le q$. As before, \cref{lem:depth,cor:answer} apply with this $k$ throughout the epoch.

Let $\Snap M_0,\dots,\Snap M_{k-1}$ be the package-merge lists of the snapshot $\Snap A$. They are computed once per epoch and never change.

\begin{definition}[Blocks and cores]
\label{def:blocks}
Fix a level $i$. Cut the positions $1,2,\dots,|\Snap M_i|$ into \emph{blocks} of $b$ consecutive positions; the last block may be shorter. Let $F$ be the list of fresh entries of $\Snap M_i$ whose positions lie in one block. If $|F|>2q$, the \emph{core} of the block is $F$ without its $q$ smallest and its $q$ largest entries; otherwise the core is empty. The other entries of $F$ form the \emph{margin} of the block. The \emph{core list} $C_i$ is the concatenation of the cores of all blocks of level $i$.
\end{definition}

Since fresh entries appear in $\Snap M_i$ in sorted order, the fresh entries of a block are a run of consecutive frequencies of $\Snap A$, and $C_i$ is sorted. Note that the cores and the core lists are fixed for the whole epoch. They may contain frequencies that are deleted later.

\begin{lemma}
\label{lem:cores-large}
At every level, at most $2q\lceil2\nbar/b\rceil=O(\nbar^{3/4})$ snapshot frequencies lie outside the core list. In particular, every core list is nonempty.
\end{lemma}

\begin{proof}
Since $|\Snap M_i|<2\nbar$, there are at most $\lceil2\nbar/b\rceil$ blocks, and each block leaves out at most $2q$ fresh entries. With $q\le\nbar^{1/4}$ and $b\ge\nbar^{1/2}/2$, this is at most $10\,\nbar^{3/4}$, which is less than $\nbar$ once $\nbar>10^4$. We choose $n_*>10^4$.
\end{proof}

For $0\le s\le i\le k-1$, let
\[
  \core_{s}(i,x)=\text{the minimum cost of a set of core coins of levels $s,\dots,i$ with total width exactly $x$},
\]
where a core coin of level $i'$ is a coin of width $2^{i'}$ whose cost is an entry of $C_{i'}$. We also set $\core_{i+1}(i,0)=0$ and $\core_{i+1}(i,x)=+\infty$ for $x\ne0$. Dividing all widths by $2^s$, the function $x\mapsto\core_s(i,x)$ is the function $g_{i-s}$ of \cref{sec:oracle} for the lists $C_s,C_{s+1},\dots,C_i$. So for every start level $s$ we build one oracle for $C_s,\dots,C_{k-1}$, and by \cref{rem:prefix-levels} it answers $\core_s(i,x)$ for every level $i\ge s$ and every $x$. As in \cref{sec:warmup}, the level $i$ is an argument of the query, and the start level $s$ names the oracle.

\subsection{Damaged blocks}

A block is \emph{damaged} if its core is nonempty and at least one of its fresh entries was deleted. For a damaged block, let $X$ be its core and let $Y$ be the list of its fresh entries that were not deleted, called its \emph{survivors}. Inserted frequencies are never survivors.

The following lemma is where trimming pays off.

\begin{lemma}[Survivors dominate the core]
\label{lem:dominance}
For a damaged block, $|Y|\ge|X|$, and for every $0\le j\le|X|$,
\[
  \low_j(Y)\le\low_j(X)\qquad\text{and}\qquad\high_j(Y)\ge\high_j(X).
\]
\end{lemma}

\begin{proof}
Let $F$ be the fresh entries of the block, in sorted order. At most $q$ of them were deleted, so $|Y|\ge|F|-q\ge|F|-2q=|X|$. Take $1\le a\le|X|$. Among the first $a+q$ entries of $F$, at most $q$ were deleted, so at least $a$ survive. Hence the $a$th smallest survivor is at most $F[a+q]$, which is the $a$th smallest entry of $X$:
\[
  Y[a]\le F[a+q]=X[a].
\]
Summing over $a=1,\dots,j$ gives $\low_j(Y)\le\low_j(X)$. The same argument from the right end shows that the $a$th largest survivor is at least the $a$th largest entry of $X$, and summing gives the second inequality.
\end{proof}

A prefix of the current list $M_i$ contains some of the survivors of a damaged block. Since the survivors are consecutive among the fresh entries of $A$, apart from inserted entries in between, the prefix contains either none of them, all of them, or a nonempty proper part of them. In the first two cases, the core $X$ can be traded for real survivors:

\begin{lemma}[Two replacement rules]
\label{lem:rules}
Consider a damaged block with core $X$ and survivors $Y$, and let $J\subseteq X$ with $|J|=j$. Define
\[
  e_Y=|Y|-|X|\ \ (\ge0)\qquad\text{and}\qquad v_Y=\low_{|Y|}(Y)-\low_{|X|}(X).
\]
\begin{enumerate}
\item (Empty rule) The $j$ cheapest survivors cost at most $\cost(J)$: $\ \low_j(Y)\le\cost(J)$.
\item (Full rule) The $j+e_Y$ cheapest survivors cost at most $\cost(J)+v_Y$: $\ \low_{j+e_Y}(Y)\le v_Y+\cost(J)$.
\end{enumerate}
Both inequalities are equalities in the extreme cases: for $J=\emptyset$ in the empty rule and for $J=X$ in the full rule.
\end{lemma}

\begin{proof}
The empty rule follows from $\low_j(Y)\le\low_j(X)\le\cost(J)$, by \cref{lem:dominance} and because $\low_j(X)$ is the cheapest choice of $j$ entries of $X$. For the full rule, note that leaving out the $|X|-j$ largest survivors leaves exactly $j+e_Y$ survivors. Therefore
\begin{align*}
  \low_{j+e_Y}(Y)
  &=\low_{|Y|}(Y)-\high_{|X|-j}(Y)
     && \why{$|Y|-(j+e_Y)=|X|-j$}\\
  &\le\low_{|Y|}(Y)-\high_{|X|-j}(X)
     && \why{\cref{lem:dominance}}\\
  &=v_Y+\low_{|X|}(X)-\high_{|X|-j}(X)
     && \why{definition of $v_Y$}\\
  &=v_Y+\low_j(X)\\
  &\le v_Y+\cost(J).
\end{align*}
For $J=X$ we have $j=|X|$, and both sides equal $\low_{|Y|}(Y)$.
\end{proof}

The rules cannot be used when a prefix contains a nonempty proper part of $Y$. The following example shows that this is not a weakness of the analysis.

\begin{example}
\label{ex:pins-needed}
Let $q=1$ and let the fresh entries of a block be $(1,3,7,9)$, so its core is $X=(3,7)$. Delete $3$. The survivors are $Y=(1,7,9)$, and $e_Y=1$, $v_Y=17-10=7$. The table compares the true cost of the $j$ cheapest survivors with the two rules, where we use $J$ as the cheapest choice of $X$ that the rule allows.
\begin{center}
\begin{tabular}{@{}lcccc@{}}
\toprule
number $j$ of survivors used & $0$ & $1$ & $2$ & $3$\\
\midrule
true cost $\low_j(Y)$ & $0$ & $\mathbf{1}$ & $\mathbf{8}$ & $17$\\
empty rule, $\low_j(X)$ & $0$ & $3$ & $10$ & $\infty$\\
full rule, $7+\low_{j-1}(X)$ & $\infty$ & $7$ & $10$ & $17$\\
\bottomrule
\end{tabular}
\end{center}
At $j=1$ and $j=2$, both rules overestimate the true cost. Both rules are valid upper bounds, but neither is tight in the middle.
\end{example}

\subsection{Pieces with pins}

Every current coin of level $i$ falls into exactly one of three groups:
\begin{itemize}
\item a \emph{marker}: an inserted frequency, or a survivor that lies outside all damaged blocks and outside the core list $C_i$ (a survivor of a margin, or of a block with an empty core);
\item a survivor of a damaged block;
\item a core coin of an undamaged block. Such a coin is a real coin, since an undamaged block lost nothing.
\end{itemize}
Let $K_i$ be the set of markers of level $i$. By \cref{lem:cores-large},
\begin{equation}
\label{eq:markers}
  |K_i|\le2q\lceil2\nbar/b\rceil+q.
\end{equation}

\begin{definition}[Pieces]
\label{def:piece}
Let $-1\le i\le k-1$. A \emph{piece} of level $i$ is an integer interval $[l,r]\subseteq[0,|M_i|]$ together with a triple $(s,x_0,c_0)$ of integers with $0\le s\le i+1$. Its formula is
\[
  \phi(x)=c_0+\core_{s}(i,x-x_0).
\]
It is \emph{valid} if (a) $\opt_i(x)\le\phi(x)$ for every integer $x$, and (b) $\phi(t\cdot2^i)=\sigma_i(t)$ for every $t\in[l,r]$.
\end{definition}

The number $s$ is the lowest level whose core coins the formula still uses. If $s=i+1$, the formula uses no core coins at all: $\phi(x_0)=c_0$, and $\phi(x)=+\infty$ for $x\ne x_0$. We call such a piece \emph{pinned}. A pinned piece simply stores one value, and it is valid exactly when it is a single prefix $t$ with $x_0=t\cdot2^i$ and $c_0=\sigma_i(t)$, by \cref{lem:package-merge}. At level $-1$, $\Pi_{-1}$ is the single pinned piece $[0,0]$ with triple $(0,0,0)$.

\begin{definition}[The triple of a prefix]
\label{def:triple}
Let $i\ge0$, $t\in[0,|M_i|]$, $p=p(t)$ and $j=j(t)$. The prefix $t$ is \emph{exceptional} if the $j$ smallest frequencies of $A$ contain a nonempty proper part of the survivors of some damaged block. Otherwise it is \emph{ordinary}.
\begin{itemize}
\item If $t$ is exceptional, its triple is $(i+1,\ t\cdot2^i,\ \sigma_i(t))$.
\item If $t$ is ordinary, let $(s,x',c')$ be the triple of the piece of $\Pi_{i-1}$ that contains $2p$. Call a damaged block \emph{full} if all its survivors are among the $j$ smallest frequencies. Let
\begin{align*}
  e&=\big(\text{number of markers among the $j$ smallest}\big)+\sum_{\text{full }Y}e_Y,\\
  v&=\big(\text{cost of the markers among the $j$ smallest}\big)+\sum_{\text{full }Y}v_Y.
\end{align*}
The triple of $t$ is $(s,\ x'+e\cdot2^i,\ c'+v)$.
\end{itemize}
\end{definition}

Compared with the warm-up, a full damaged block now counts as if it were a marker group of $e_Y$ coins and cost $v_Y$, sitting on top of its core. A block that the prefix does not reach contributes nothing. An exceptional prefix is pinned, and the level above restarts its formula from it.

\begin{lemma}[Representation]
\label{lem:representation}
Let $i\ge0$ and assume that every piece of $\Pi_{i-1}$ is valid. Let $t\in[0,|M_i|]$ have triple $(s,x_0,c_0)$ and formula $\phi(x)=c_0+\core_{s}(i,x-x_0)$. Then $\opt_i(x)\le\phi(x)$ for every integer $x$, and $\phi(t\cdot2^i)=\sigma_i(t)$.
\end{lemma}

\begin{proof}
If $t$ is exceptional, the formula is pinned at $t\cdot2^i$ with value $\sigma_i(t)=\opt_i(t\cdot2^i)$, and both claims hold. So let $t$ be ordinary, and use the notation of \cref{def:triple}. Let $\phi'(y)=c'+\core_{s}(i-1,y-x')$ be the formula of the lower piece.

We first prove the global bound. Fix $x$ with $\phi(x)<\infty$, and let $Z$ be a cheapest set of core coins of levels $s,\dots,i$ with width $x-x_0$. Split $Z$ into its level-$i$ coins $Z_i$ and its lower coins $Z_<$, of width $z$. (If $s=i$, then $Z_<=\emptyset$ and $z=0$.) Exactly as in the warm-up,
\begin{align*}
  c'+\cost(Z_<)
  &\ge c'+\core_{s}(i-1,z)
    && \why{$Z_<$ is one candidate}\\
  &=\phi'(x'+z)\\
  &\ge\opt_{i-1}(x'+z),
    && \why{global bound of the lower piece}
\end{align*}
so there is a set $S_<$ of real coins of levels below $i$ with width $x'+z$ and cost at most $c'+\cost(Z_<)$.

Now we turn $Z_i$, which may contain deleted core coins, into a set $S_i$ of real level-$i$ coins. We treat the three groups of coins separately.
\begin{itemize}
\item We keep the coins of $Z_i$ that lie in undamaged blocks. They are real.
\item For a damaged block with core $X$ and survivors $Y$, let $J=Z_i\cap X$. If the block is full, take the $|J|+e_Y$ cheapest survivors; otherwise take the $|J|$ cheapest survivors. By \cref{lem:rules}, this costs at most $\cost(J)+v_Y$ in the first case and at most $\cost(J)$ in the second.
\item We add the markers among the $j$ smallest frequencies.
\end{itemize}
These choices use disjoint real coins. Adding up the three groups, $S_i$ has $|Z_i|+e$ coins and cost at most $\cost(Z_i)+v$, by the definitions of $e$ and $v$. The set $S_<\cup S_i$ has
\begin{align*}
  \width
  &=(x'+z)+\big(|Z_i|+e\big)2^i\\
  &=x'+e\,2^i+\width(Z)
    && \why{$\width(Z)=z+|Z_i|\,2^i$}\\
  &=x_0+(x-x_0)=x,\\[3pt]
  \cost
  &\le c'+\cost(Z_<)+\cost(Z_i)+v=c_0+\cost(Z)=\phi(x).
\end{align*}
Hence $\opt_i(x)\le\phi(x)$.

Next we prove local equality. The global bound and \cref{lem:package-merge} give $\phi(t\cdot2^i)\ge\sigma_i(t)$. For the converse we build a set $Z$ of core coins. By local equality of the lower piece at $2p$, there is a set $Z_<$ of core coins of levels $s,\dots,i-1$ with
\[
  \width(Z_<)=p\cdot2^i-x',\qquad c'+\cost(Z_<)=\sigma_{i-1}(2p).
\]
(If the lower piece is pinned, then $s=i$, $Z_<=\emptyset$, and $x'=p\cdot2^i$.) Since $t$ is ordinary, every damaged block is either full or contributes no survivors to the $j$ smallest frequencies. So the $j$ smallest frequencies of $A$ consist of
\begin{itemize}
\item the markers among them, with total cost as in the definition of $v$;
\item all survivors $Y$ of every full damaged block;
\item some core coins of undamaged blocks; call this set $U$.
\end{itemize}
Let $Z_i=U\cup\bigcup_{\text{full}}X$, a set of level-$i$ core coins. Replacing every full $Y$ by its $X$ changes the number of coins by $-e_Y$ and the cost by $-v_Y$, and removing the markers removes the rest of $e$ and $v$. Hence
\[
  |Z_i|=j-e\qquad\text{and}\qquad\cost(Z_i)=\low_j(A)-v.
\]
The set $Z=Z_<\cup Z_i$ has width $p\cdot2^i-x'+(j-e)2^i=t\cdot2^i-x_0$, and
\begin{align*}
  \phi(t\cdot2^i)
  &\le c_0+\cost(Z)\\
  &=\big(c'+\cost(Z_<)\big)+\big(v+\cost(Z_i)\big)\\
  &=\sigma_{i-1}(2p)+\low_j(A)\\
  &=\sigma_i(t).
    && \why{\cref{obs:split}}
\end{align*}
\end{proof}

\subsection{Counting the pieces}

We need two facts: exceptional prefixes are few, and tags still behave monotonically.

\begin{lemma}[Positions move little]
\label{lem:positions}
For every level $i$ and every real number $y$, the number of entries of $M_i$ that are smaller than $y$ differs from the same number for $\Snap M_i$ by at most $2q+2$. The same holds for ``at most $y$''.
\end{lemma}

\begin{proof}
Let $\epsilon_i$ be the largest such difference at level $i$, over all $y$. Fresh entries: $A$ and $\Snap A$ differ in at most $q$ frequencies. Packages: let $r$ be the number of entries of $M_{i-1}$ smaller than $y/2$. Pairs inside the first $r$ entries have sum smaller than $y$, pairs with both entries at least $y/2$ have sum at least $y$, and at most one pair has one entry on each side. So the number of packages smaller than $y$ is between $r/2-1/2$ and $r/2+1/2$. The same holds for $\Snap M_{i-1}$ with its own count $\bar r$, and $|r-\bar r|\le\epsilon_{i-1}$. Therefore
\[
  \epsilon_i\le q+\Big(\frac{\epsilon_{i-1}}{2}+1\Big),\qquad \epsilon_0\le q.
\]
By induction, $\epsilon_i\le2q+2$, since $q+(2q+2)/2+1=2q+2$. The argument for ``at most $y$'' is identical.
\end{proof}

\begin{corollary}
\label{cor:positions}
For every surviving snapshot frequency $\bar f_r$, its position among the entries of $M_i$ and its position in $\Snap M_i$ differ by at most $2q+2$.
\end{corollary}

\begin{proof}
The position of the fresh entry $\bar f_r$ is one plus the number of fresh entries before it plus the number of packages strictly smaller than $\bar f_r$ (fresh entries come first on ties). The first number changes by at most $q$. By the proof of \cref{lem:positions}, the second changes by at most $\epsilon_{i-1}/2+1\le q+2$.
\end{proof}

\begin{lemma}[Few exceptional prefixes]
\label{lem:few-exceptional}
At every level, at most $q(b+4q+4)$ prefixes are exceptional.
\end{lemma}

\begin{proof}
Every damaged block contains a deleted frequency, so there are at most $q$ damaged blocks. Fix one, and let $\pi_1$ and $\pi_2$ be the positions in $M_i$ of its smallest and largest survivor. A prefix $t$ contains a nonempty proper part of the survivors only if $\pi_1\le t<\pi_2$, which leaves $\pi_2-\pi_1$ choices. In $\Snap M_i$ both survivors lie in the same block, so their positions differ by less than $b$. By \cref{cor:positions}, each position moved by at most $2q+2$, so $\pi_2-\pi_1<b+4q+4$.
\end{proof}

For an ordinary prefix $t$, the triple is determined by its \emph{tag} $\Tag(t)=(\tau_1,\tau_2,\tau_3)$, where
\begin{itemize}
\item $\tau_1$ is the index in $\Pi_{i-1}$ of the piece that contains $2p(t)$,
\item $\tau_2$ is the number of markers among the $j(t)$ smallest frequencies of $A$, and
\item $\tau_3$ is the number of full damaged blocks.
\end{itemize}
Indeed, the markers used are always the smallest ones, and the full damaged blocks are always the first ones in sorted order. For an exceptional prefix $t$, we let $\Tag(t)=(\textsf{pin},t)$, which differs from every other tag.

\begin{lemma}[Tags]
\label{lem:tags}
Let
\[
  m=2q\lceil2\nbar/b\rceil+2q(b+4q+5)=O(\nbar^{3/4}).
\]
\begin{enumerate}
\item If $l\le r$ and $\Tag(l)=\Tag(r)$, then every $t\in[l,r]$ has the same tag.
\item The interval $[0,|M_i|]$ splits into at most $|\Pi_{i-1}|+m$ maximal intervals of constant tag.
\end{enumerate}
\end{lemma}

\begin{proof}
For ordinary prefixes, all three coordinates are nondecreasing in $t$, because $p(t)$ and $j(t)$ are.

(1) If $l=r$ there is nothing to show, and if $l<r$ have equal tags they are both ordinary. Their ordinary coordinates are equal, so every ordinary $t$ between them has the same tag. Suppose some $t\in(l,r)$ is exceptional, because of a damaged block with survivors $Y$. The $j(t)$ smallest frequencies contain some but not all of $Y$. Since $j(l)\le j(t)$, the prefix $l$ does not contain all of $Y$, and since $l$ is ordinary, it contains none of $Y$. Since $j(r)\ge j(t)$, the prefix $r$ contains some of $Y$, and since $r$ is ordinary, it contains all of $Y$. So the third coordinate of $r$ is larger than that of $l$, a contradiction.

(2) Remove the exceptional prefixes. On the remaining prefixes, the tag changes only when a coordinate increases. The first coordinate increases at most $|\Pi_{i-1}|-1$ times, the second at most $|K_i|\le2q\lceil2\nbar/b\rceil+q$ times by~\eqref{eq:markers}, and the third at most $q$ times. Putting back an exceptional prefix adds at most two boundaries, and there are at most $q(b+4q+4)$ of them by \cref{lem:few-exceptional}. In total the number of maximal intervals is at most
\[
  1+(|\Pi_{i-1}|-1)+2q\lceil2\nbar/b\rceil+q+q+2q(b+4q+4)=|\Pi_{i-1}|+m.
\]
For the bound on $m$: $q\nbar/b=O(\nbar^{3/4})$, $qb=O(\nbar^{3/4})$ and $q^2=O(\nbar^{1/2})$.
\end{proof}

With these lemmas, \cref{alg:build-level} works without change, now using the tags and triples of this section.

\begin{lemma}
\label{lem:bisection-full}
\Cref{alg:build-level} outputs a partition of $[0,|M_i|]$ into valid pieces with $|\Pi_i|\le|\Pi_{i-1}|+m$, and evaluates $O((|\Pi_{i-1}|+m)\log n)$ tags. Consequently $|\Pi_i|\le(i+1)m+1$ for every level $i$.
\end{lemma}

\begin{proof}
The proof of \cref{lem:bisection} applies verbatim, using \cref{lem:tags} in place of \cref{lem:tags-warmup} and \cref{lem:representation} in place of \cref{lem:representation-warmup}. An emitted exceptional prefix forms its own pinned piece.
\end{proof}

\section{Running Time for Polynomially Bounded Frequencies}
\label{sec:analysis}

We now put the pieces together and prove the bound for polynomially bounded frequencies. In \cref{sec:value-bands,sec:static-bands,sec:prefix-paths,sec:fast-paths,sec:unbounded-analysis} we use this algorithm as a building block for frequencies of arbitrary size.

\begin{theorem}
\label{thm:bounded}
There is a deterministic algorithm that maintains a multiset $A$ of positive integer frequencies, each at most $u$, under insertions and deletions, and reports $\MinimumEncodedLength(A)$ after every update. Starting from an empty multiset, its amortized time per update is
\[
  O\big(n^{3/4}\log^{6}(nu)\big),
\]
where $n$ is the current number of frequencies. In particular, if $u\le n^{O(1)}$, the amortized update time is $O(n^{3/4}\log^6 n)$.
\end{theorem}

The bound is truly sublinear in $n$ as long as $\log u\le n^{1/24-\varepsilon}$ for a constant $\varepsilon>0$. Our main theorem, \cref{thm:main}, removes this condition. \Cref{alg:update} summarizes one update.

\begin{algorithm}[t]
\caption{One update}
\label{alg:update}
\begin{algorithmic}[1]
\Procedure{Update}{insert or delete one frequency}
  \If{the current epoch has ended}
    \State start a new epoch: take the snapshot $\Snap A$, compute $q,b,k$, the lists $\Snap M_i$, the blocks and core lists, and one oracle for every start level $s$
  \EndIf
  \State record the change in $D$ or $I$ (an inserted frequency that is deleted again leaves $I$)
  \If{$n\le1$} \Return $0$ \EndIf
  \If{$\nbar<n_*$} \Return the cost computed by Huffman's algorithm \EndIf
  \State $\Pi_{-1}\gets$ the single pinned piece $[0,0]$ with triple $(0,0,0)$
  \For{$i=0,1,\dots,k-1$}
    \State compute the markers and damaged blocks of level $i$ \Comment{\cref{lem:events}}
    \State $\Pi_i\gets$ \Call{BuildLevel}{$i$} \Comment{\cref{alg:build-level}, tags of \cref{sec:deletions}}
  \EndFor
  \State \Return $\sigma_{k-1}(2n-2)$, evaluated with $\Pi_{k-1}$ \Comment{\cref{cor:answer}}
\EndProcedure
\end{algorithmic}
\end{algorithm}

\subsection{Starting an epoch}

\begin{lemma}
\label{lem:epoch-start}
An epoch with $\nbar\ge n_*$ can be started in $O(\nbar k^4\log\nbar)$ time. The stored data takes $O(\nbar k^2)$ space.
\end{lemma}

\begin{proof}
We keep all frequencies in a balanced search tree, so the sorted snapshot $\Snap A$ is available in $O(\nbar)$ time. The lists $\Snap M_0,\dots,\Snap M_{k-1}$ each have fewer than $2\nbar$ entries and are built level by level in $O(\nbar k)$ time by merging. One scan of each list gives its blocks, margins, and core list. For every start level $s$, we build the oracle of \cref{lem:oracle} for $C_s,\dots,C_{k-1}$. This has at most $k$ lists of length at most $\nbar$, so it takes $O(\nbar k^2(k+\log\nbar)\log\nbar)=O(\nbar k^3\log\nbar)$ time and $O(\nbar k)$ space, using $k\ge\log\nbar$. There are $k$ start levels.
\end{proof}

\subsection{Work done in one update}

During an epoch we keep the indices $r$ of the deleted snapshot frequencies $\bar f_r\in D$ in a sorted list, and $I$ as a sorted list, each with prefix sums of the frequencies.

\begin{lemma}[Access]
\label{lem:access}
After $O(q\log n)$ preprocessing per update, each of the following takes $O(\log n)$ time: the $j$th smallest frequency of $A$; the value $\low_j(A)$; the index in $A$ of a given surviving snapshot frequency or a given inserted frequency.
\end{lemma}

\begin{proof}
A surviving snapshot frequency $\bar f_r$ has index $r-|\{r'<r:\ \bar f_{r'}\in D\}|$ among the survivors; inverting this map is a binary search over the at most $q$ elements of $D$. Once per update, we compute the index in $A$ of every inserted frequency: its index among $I$ plus the number of survivors smaller than it, found by binary search in $\Snap A$. Then $f_j$ is either an inserted frequency with index $j$, or the survivor with index $j-|\{\text{inserted indices}<j\}|$ among the survivors. The sum $\low_j(A)$ is a prefix sum of $\Snap A$, minus a prefix sum of the deleted frequencies, plus a prefix sum of $I$.
\end{proof}

\begin{lemma}[Events of a level]
\label{lem:events}
In $O(m\log n)$ time per level, we can compute the markers of level $i$ sorted by their index in $A$ with prefix sums of their costs, and the damaged blocks sorted by their position, with the ranks in $A$ of their smallest and largest survivors and prefix sums of the numbers $e_Y$ and $v_Y$.
\end{lemma}

\begin{proof}
The damaged blocks are the blocks with a nonempty core that contain an element of $D$; we find the block of each element of $D$ by binary search over the block boundaries. For a damaged block with fresh entries $F$, we get $|Y|=|F|-|F\cap D|$ and $\low_{|Y|}(Y)=\cost(F)-\cost(F\cap D)$ from prefix sums, and $\low_{|X|}(X)$ from the prefix sums of $C_i$. The markers are the elements of $I$ together with the surviving margin entries of undamaged blocks and the surviving entries of blocks with an empty core. There are at most $|K_i|\le m$ of them, we list them by scanning the stored margins, and each rank costs $O(\log n)$ by \cref{lem:access}. Sorting and prefix sums take $O(m\log n)$ time.
\end{proof}

\begin{lemma}[Evaluating a tag]
\label{lem:eval}
Given $\Pi_{i-1}$ and the events of level $i$, one tag of level $i$ and the corresponding triple can be computed in $O(k\log^2n)$ time.
\end{lemma}

\begin{proof}
As in \cref{lem:eval-warmup}, the number $p(t)$ is found with \cref{obs:find-p} by a binary search of $O(\log n)$ steps. Each step evaluates two values of $\sigma_{i-1}$ with $\Pi_{i-1}$ and one oracle query each, in $O(k\log n)$ time, and accesses one fresh frequency by \cref{lem:access}. Then $j(t)=t-p(t)$. The second and third coordinates of the tag, and whether $t$ is exceptional, are found by binary searches over the sorted events of \cref{lem:events}. The triple then follows from \cref{def:triple} using the stored prefix sums. For an exceptional prefix, $\sigma_i(t)=\sigma_{i-1}(2p)+\low_j(A)$ by \cref{obs:split}.
\end{proof}

\begin{lemma}
\label{lem:update-time}
In an epoch with $\nbar\ge n_*$, one update takes $O(m\,k^3\log^3n)$ time.
\end{lemma}

\begin{proof}
By \cref{lem:bisection-full}, level $i$ evaluates $O(((i+1)m+1)\log n)$ tags, each in $O(k\log^2n)$ time by \cref{lem:eval}, and computes its events in $O(m\log n)$ time. Summing over all levels,
\begin{align*}
  \sum_{i=0}^{k-1}\Big(O\big((i+1)m\log n\big)\cdot O(k\log^2n)+O(m\log n)\Big)
  &=O\big(k^2m\log n\big)\cdot O(k\log^2n)\\
  &=O\big(m\,k^3\log^3n\big).
\end{align*}
The final evaluation of $\sigma_{k-1}(2n-2)$ costs $O(k\log n)$.
\end{proof}

\subsection{Proof of \texorpdfstring{\cref{thm:bounded}}{the theorem for bounded frequencies}}

We first show correctness. If $\nbar<n_*$ or $n\le1$, the answer is computed directly. Otherwise, by induction on $i$, \cref{lem:bisection-full} shows that every piece of every $\Pi_i$ is valid. By local equality, $\Pi_{k-1}$ evaluates $\sigma_{k-1}(2n-2)$ correctly, and by \cref{cor:answer} this equals $\MinimumEncodedLength(A)$. Note that $n\ge\nbar-q\ge2$ and $2n-2\le|M_{k-1}|$.

We now bound the running time. Consider an update in an epoch with $\nbar\ge n_*$. During the epoch $\nbar/2\le n\le2\nbar$, so $k=O(\log(nu))$ and $m=O(n^{3/4})$. By \cref{lem:update-time}, the update itself costs
\[
  O\big(m\,k^3\log^3n\big)=O\big(n^{3/4}\log^6(nu)\big).
\]
An update in an epoch with $\nbar<n_*$ costs $O(1)$.

It remains to pay for starting epochs. We charge the start of an epoch to the updates of the previous epoch. If the previous epoch started with $\nbar_{\mathsf{old}}\ge n_*$ frequencies and had $q_{\mathsf{old}}$ updates, then the new snapshot has $\nbar\le\nbar_{\mathsf{old}}+q_{\mathsf{old}}\le2\nbar_{\mathsf{old}}$ frequencies, and every update of the previous epoch was made with $n\ge\nbar_{\mathsf{old}}/2$. By \cref{lem:epoch-start}, each of these updates is charged
\begin{align*}
  O\Big(\frac{\nbar k^4\log\nbar}{q_{\mathsf{old}}}\Big)
  &=O\Big(\frac{\nbar_{\mathsf{old}}\,k^4\log n}{\nbar_{\mathsf{old}}^{1/4}}\Big)
    && \why{$\nbar\le2\nbar_{\mathsf{old}}$ and $q_{\mathsf{old}}=\Theta(\nbar_{\mathsf{old}}^{1/4})$}\\
  &=O\big(n^{3/4}k^4\log n\big)
    && \why{$\nbar_{\mathsf{old}}\le2n$}\\
  &=O\big(n^{3/4}\log^5(nu)\big).
\end{align*}
If the previous epoch had $\nbar_{\mathsf{old}}<n_*$, it had one update, the new snapshot has $O(1)$ frequencies, and the charge is $O(k^4)=O(\log^4 u)$. Every update is charged at most once. Adding the two costs proves the amortized bound $O(n^{3/4}\log^6(nu))$. If $u\le n^{O(1)}$, then $\log(nu)=O(\log n)$. \hfill$\square$

\begin{remark}[Worst-case time]
\label{rem:worst-case}
Within an epoch, every update costs $O(n^{3/4}\log^6(nu))$ in the worst case, since it rebuilds all pieces from scratch. Only the start of an epoch is expensive. A natural approach to a worst-case bound is to spread this work over the previous epoch, building the next structure in the background, as in the block-based framework of Mitzenmacher and Seddighin~\cite{mitzenmacher2020}. This requires the snapshot to be taken before the epoch starts, so that the updates made in the meantime must also be handled; we do not carry out this deamortization here, and leave it as a possible extension.
\end{remark}

\section{Frequencies of Arbitrary Size: Cutting by Value}
\label{sec:value-bands}

The algorithm of \cref{thm:bounded} uses $k=\Theta(\log(nu))$ package-merge levels, and its running time is polynomial in $k$. When $\log u$ is polynomial in $n$, this is no longer sublinear. In this and the next four sections we remove the dependence on $u$ and prove our main theorem.

\begin{theorem}
\label{thm:main}
There is a deterministic algorithm that maintains a multiset $A$ of positive integer frequencies under insertions and deletions, and reports $\MinimumEncodedLength(A)$ after every update. Starting from an empty multiset, its amortized time per update is $\softO(n^{0.9985})$, where $n$ is the current number of frequencies, for frequencies of any size. If the frequencies are polynomially bounded in $n$, its amortized time per update is $O(n^{3/4}\log^6n)$.
\end{theorem}

The second bound is the special case in which the whole computation fits into a single band of the decomposition below. Such a band receives no input from smaller values, and it is handled exactly by the algorithm of \cref{sec:warmup,sec:deletions,sec:analysis}. All the new machinery of this part of the paper is needed only because a band can receive a long input from below. The bound $0.9985$ is far from optimized; we chose parameters that keep the analysis simple.

This section cuts the whole computation into \emph{bands} of values, so that the bands communicate only through short lists. \Cref{sec:static-bands} handles a band that does not change during an epoch. \Cref{sec:prefix-paths,sec:fast-paths} handle the few large bands that may change, and \cref{sec:unbounded-analysis} puts everything together.

\subsection{Queues}

Throughout this section, fix the multiset $A$ and run Huffman's algorithm on it. We break ties so that among equal values a frequency is taken before a merged entry, and merged entries of equal value are taken in the order in which they were created; then the sums of the merges are nondecreasing over time. For a number $\tau>0$, let
\begin{align*}
  c_A(\tau)&=\text{the number of frequencies of $A$ smaller than $\tau$},\\
  c_H(\tau)&=\text{the number of merges whose sum is smaller than $\tau$},\\
  m(\tau)&=c_A(\tau)-c_H(\tau).
\end{align*}
Stop Huffman's algorithm right before the first merge whose sum is at least $\tau$, and let $Q(\tau)$ be the sorted list of the entries smaller than $\tau$ that are still present, frequencies and merged entries alike. We call $Q(\tau)$ the \emph{queue} at $\tau$. Every merge removes two entries and adds one, so $|Q(\tau)|=m(\tau)$.

\begin{observation}
\label{obs:queue-half}
At most one entry of $Q(\tau)$ is smaller than $\tau/2$. If $m(\tau)\ge2$, the two smallest entries of $Q(\tau)$ have sum at least $\tau$.
\end{observation}

\begin{proof}
At the stopping time, all present entries that are not in $Q(\tau)$ are at least $\tau$, since a merged entry smaller than $\tau$ would come from a merge with sum smaller than $\tau$, which would be in $Q(\tau)$ or used by a later merge. So if $m(\tau)\ge2$, the next merge of Huffman's algorithm takes the two smallest entries of $Q(\tau)$, and its sum is at least $\tau$ by the choice of the stopping time. In particular, $Q(\tau)$ cannot contain two entries smaller than $\tau/2$.
\end{proof}

The queues compose exactly.

\begin{lemma}[Composition]
\label{lem:composition}
Let $\tau<\tau'$ and let $W$ be the list of frequencies of $A$ in $[\tau,\tau')$. Start with the entries of $Q(\tau)$ and $W$, and repeatedly merge the two smallest present entries as long as there are at least two and their sum is smaller than $\tau'$. Then the entries smaller than $\tau'$ at the end form exactly $Q(\tau')$, and the merges performed are exactly the merges of Huffman's algorithm on $A$ whose sum lies in $[\tau,\tau')$.
\end{lemma}

\begin{proof}
Consider the run of Huffman's algorithm on $A$ at the moment it stops for $\tau$. The present entries are $Q(\tau)$, the frequencies in $[\tau,\tau')$, and entries that are at least $\tau'$. As long as the next merge has sum smaller than $\tau'$, both of its entries are smaller than $\tau'$, so the merge is a merge of the restricted process, and conversely. Both processes stop at the same moment, and the entries smaller than $\tau'$ then coincide.
\end{proof}

So if we choose thresholds $1=\tau_0<\tau_1<\dots<\tau_z$ with $\tau_z>\sum_{f\in A}f$, the optimal cost $\MinimumEncodedLength(A)$ is the sum, over the bands $[\tau_{i-1},\tau_i)$, of the costs of the merges performed in \cref{lem:composition}. A band receives the queue $Q(\tau_{i-1})$ from below and passes the queue $Q(\tau_i)$ upward.

\subsection{Queues are short on average}

The queues are useful only if they are short. A single queue can be long, but the following lemma shows that the queues at the powers of two are short in total.

\begin{lemma}
\label{lem:queue-sum}
For every multiset $A$ of $n$ frequencies,
\[
  \sum_{e\ge0}\max\big(0,\ m(2^e)-1\big)\le 2n-1.
\]
\end{lemma}

\begin{proof}
By \cref{obs:queue-half}, all entries of $Q(2^e)$ except at most one lie in $[2^{e-1},2^e)$. Every entry that ever appears in Huffman's algorithm, frequency or merged entry, lies in exactly one interval $[2^{e-1},2^e)$, and there are $n$ frequencies and $n-1$ merged entries. Charging each queue entry in $[2^{e-1},2^e)$ to itself proves the claim.
\end{proof}

The subtraction of one is necessary: a single large entry can stay in the queue through arbitrarily many powers of two without any frequency nearby.

We also need to know how the queues change under updates. The next inequality controls the number of merges below a threshold from the counts below half of it. All original and merged entries, sorted with the tie rule above, form one sequence in which the children of the merges are consecutive disjoint pairs, in the order in which they are merged. If $c=c_A(\tau/2)+c_H(\tau/2)$ entries are smaller than $\tau/2$, then all pairs among the first $c$ entries have sum smaller than $\tau$, all pairs after them have sum at least $\tau$, and at most one pair straddles. Hence
\begin{equation}
\label{eq:half-count}
  \Big|c_H(\tau)-\tfrac12\big(c_A(\tau/2)+c_H(\tau/2)\big)\Big|\le\tfrac12.
\end{equation}

\begin{lemma}[Stability]
\label{lem:queue-stability}
Let $A'$ be obtained from $A$ by $h$ insertions and deletions, and let $m'(\tau)$ be the queue size for $A'$. Then $|m(\tau)-m'(\tau)|\le2h+2$ for every $\tau$. If moreover no inserted or deleted frequency lies in $[\tau/2^p,\tau)$, then $|m(\tau)-m'(\tau)|\le 2^{-p}(2h+2)+2$.
\end{lemma}

\begin{proof}
Let $\epsilon(\tau)=\max_{\tau''\le\tau}|c_H(\tau'')-c'_H(\tau'')|$. The counts $c_A$ and $c'_A$ differ by at most $h$ everywhere, so by~\eqref{eq:half-count},
\[
  \epsilon(\tau)\le\tfrac12\big(h+\epsilon(\tau/2)\big)+1,
\]
which gives $\epsilon(\tau)\le h+2$ by induction, and $|m(\tau)-m'(\tau)|\le h+(h+2)$.

For the second claim, write $\Delta$ for the change from $A$ to $A'$ and let $x_j=\Delta c_H(\tau/2^j)-\Delta c_A(\tau/2^j)=-\Delta m(\tau/2^j)$. Since no update lies in $[\tau/2^p,\tau)$, the change $\Delta c_A(\tau/2^j)$ is the same number $a$ for all $0\le j\le p$. Applying~\eqref{eq:half-count} to $A$ and to $A'$ at $\tau/2^j$ gives
\begin{align*}
  x_j
  &=\Delta c_H(\tau/2^j)-a\\
  &=\tfrac12\big(a+\Delta c_H(\tau/2^{j+1})\big)-a\pm1
    && \why{\eqref{eq:half-count} twice}\\
  &=\tfrac12x_{j+1}\pm1,
\end{align*}
for $0\le j<p$. So $|x_0|\le2^{-p}|x_p|+2\le2^{-p}(2h+2)+2$ by the first claim.
\end{proof}

The values in the queues can change completely after one update; only their number is stable.

\subsection{Choosing the bands}

Let $\nbar$ be the number of frequencies at the start of an epoch, and let $q$ be the number of updates in the epoch. We use two parameters $d$ and $q$ that are polynomial in $\nbar$ and fixed in \cref{sec:unbounded-analysis}; for now we only need $d\ge\lceil\log(2q+2)\rceil$.

We consider thresholds that are powers of two whose exponents are congruent to some offset $o$ modulo $d$. By \cref{lem:queue-sum}, the snapshot sum of $\max(0,m(2^e)-1)$ over all $e$ is less than $2\nbar$, so there is an offset $o$ for which this sum over the exponents $e\equiv o\pmod d$ is at most $2\nbar/d$. To find $o$ without looking at empty exponents, run Huffman's algorithm on the snapshot once and sort all original and merged entries. Each entry $w$ contributes one event at the exponent $\lfloor\log w\rfloor+1$, with sign $+1$ for a frequency and $-1$ for a merged entry, and the running signed count is $m(2^e)$. At an exponent without events, the count is at most one. So it suffices to aggregate the events by residue, which takes $\softO(\nbar)$ time.

Next, we group the cells. A cell of the grid with at least $d$ snapshot frequencies becomes a band of its own; we call it a \emph{standard band}. Between such cells, we group consecutive cells greedily until a group contains at least $d$ snapshot frequencies, and then start a new group. Groups have fewer than $2d$ snapshot frequencies but may span arbitrarily many cells. Runs of empty cells are skipped by arithmetic. The lowest threshold is $1$, and the highest is a power of two larger than $(\nbar+q)u$.

\begin{lemma}
\label{lem:bands}
There are $O(1+\nbar/d)$ bands, and every interior threshold is a grid point. During the epoch, the total size of all queues at the thresholds is
\[
  \sum_{\text{thresholds }\tau}m(\tau)=O\big(1+\nbar/d+q^2\big).
\]
\end{lemma}

\begin{proof}
Every standard band, and every group except possibly the last group of each run of cells between two standard bands, contains at least $d$ snapshot frequencies. There are at most $1+\nbar/d$ runs, which gives the first claim. At the snapshot, the queues sum to $O(1+\nbar/d)$ by the choice of $o$, counting one for each threshold. Let $p=\lceil\log(2q+2)\rceil$. By \cref{lem:queue-stability} with $h\le q$, a threshold $\tau$ such that no update of the epoch lies in $[\tau/2^p,\tau)$ has $|m(\tau)-\bar m(\tau)|\le3$, where $\bar m$ refers to the snapshot. An update of value $y$ lies in $[\tau/2^p,\tau)$ only if $\tau\in(y,2^py]$, and since $d\ge p$, at most two grid points lie in this range. So at most $2q$ thresholds are affected during the epoch, and each of them has $|m(\tau)-\bar m(\tau)|\le2q+2$ by the first part of \cref{lem:queue-stability}. Summing over all thresholds gives the bound.
\end{proof}

We call a band \emph{dirty} if a frequency inserted or deleted during the epoch lies in the band or in the $\lceil\log(2q+2)\rceil$ binary exponents right below it, and \emph{clean} otherwise. Each update makes $O(1)$ bands dirty.

\subsection{Three kinds of bands}

After every update, we process the bands from the lowest to the highest. Each band receives its incoming queue, computes its outgoing queue and the cost of its merges, and passes the queue up. The answer is the sum of the costs. We treat three kinds of bands differently.

\begin{itemize}
\item Clean small bands, with at most $\nbar^{0.83}$ snapshot frequencies, use a static index built at the start of the epoch (\cref{sec:static-bands}). The index processes a band in time nearly linear in the sizes of its two queues.
\item Dirty small bands are processed by running Huffman's algorithm on the incoming queue and the frequencies of the band, which are kept sorted. There are $O(q)$ dirty bands, so this costs $O(q\,\nbar^{0.83})$ plus the sizes of their queues.
\item Large bands, with more than $\nbar^{0.83}$ snapshot frequencies, are at most $\nbar^{0.17}$ in number. They may be dirty, and we handle all of them with the algorithm of \cref{sec:prefix-paths,sec:fast-paths}, whether they are dirty or not.
\end{itemize}

A group whose snapshot queue is larger than $2d$ is always processed directly, in time linear in its queue and its fewer than $2d$ frequencies. This cost is charged to the queue.

\begin{remark}
\label{rem:why-not-simple}
One may hope to handle a large dirty band with the algorithm of \cref{sec:deletions}, treating its incoming queue as inserted frequencies. Then every entry of the queue becomes an event at every level of the band, so the work is at least the size of the queue times the number of levels. The queue of a single band can have about $\nbar/d$ entries, and the band has about $d$ levels, so this product can be close to $\nbar$. This is why large bands need a different idea. (The remark only motivates the approach and is not used in the proofs.)
\end{remark}

\section{Bands Without Updates}
\label{sec:static-bands}

In this section we fix a clean band $[\tau,\tau')$ of an epoch. Its frequencies $W$ do not change during the epoch, but its incoming queue $Q=Q(\tau)$ may be completely different after every update. We show how to compute the outgoing queue $Q(\tau')$ and the cost of the merges of the band in time nearly linear in $|Q|+|Q(\tau')|$, independently of the number of binary exponents that the band spans.

Write $m=|Q|$, $m'=|Q(\tau')|$, and $w=|W|$. We may assume $m,w>0$: if $m=0$ the result is the same for the whole epoch and is computed once, and if $w=0$ we run the merges of \cref{lem:composition} directly on $Q$, in time $O(m)$. For $0\le j<m+w$, let $c_j$ be the total cost of the first $j$ merges of \cref{lem:composition} on $Q\cup W$, \emph{ignoring} the stopping rule, so $c_0=0$. We call $c_j$ a \emph{forest cost}, since the first $j$ merges form a forest with $m+w-j$ trees. Let $j_-$ and $j_+$ be the numbers of these merges whose sums are smaller than $\tau'/2$ and $\tau'$.

\subsection{From forest costs to the outgoing queue}

\begin{lemma}
\label{lem:recover-queue}
Given $c_j$ for all $j_0\le j\le j_+$, where $j_0=\max(0,j_--1)$, the outgoing queue $Q(\tau')$ and the cost of the band can be computed in $O(1+m+m'+j_+-j_0)$ time. Moreover, $j_+-j_0\le 2m'+2$.
\end{lemma}

\begin{proof}
The $j$th merged entry is $c_j-c_{j-1}$. The band performs the merges $1,\dots,j_+$, so its cost is $c_{j_+}$, and $Q(\tau')$ consists of the $m'=m+w-j_+$ largest entries among $Q$, $W$ and the merged entries $1,\dots,j_+$. The entries consumed by the merges $1,\dots,j_+$ are the $2j_+$ smallest of these entries, so a merged entry among $1,\dots,j_0$ is among the $m'$ largest only if it survives. By \cref{obs:queue-half}, at most one merged entry smaller than $\tau'/2$ survives. If merged entry $i<j_-$ survived, then merged entry $j_-$, which is not smaller and was created later, could not have been consumed while entry $i$ was present, so it would survive too, a contradiction. Hence among the first $j_-$ merged entries only entry $j_-$ can survive. So it suffices to merge $Q$, $W$ and the merged entries $j_0+1,\dots,j_+$ backwards from their largest entries, until $m'$ entries are found. The lists $Q$ and $W$ are sorted, and the merged entries are sorted by the tie rule.

For the second claim, every merged entry in $[\tau'/2,\tau')$ lies on a path to some entry of $Q(\tau')$. Along a path, the sum at least doubles within two merges, so at most two such entries lie on any path and they are comparable; two incomparable entries in $[\tau'/2,\tau')$ cannot lie below the same entry of $Q(\tau')$, since their sum would already be at least $\tau'$. So $j_+-j_-\le2m'$.
\end{proof}

So everything reduces to computing $O(1+m')$ forest costs.

\subsection{A tie rule that works at every stopping time}

We break ties between equal sums by a secondary objective. Give every entry of $Q$ the pair $(f,1)$ and every frequency of $W$ the pair $(f,0)$, add pairs componentwise when merging, and compare pairs lexicographically. Among equal pairs, leaves come first, and merged entries are taken in the order in which they were created. For a forest, let $z$ be the sum of the depths of the entries of $Q$ in it.

\begin{lemma}
\label{lem:forest-ties}
For every $j$, the forest of the first $j$ merges minimizes the pair $(c_j,z)$ lexicographically among all forests with $m+w-j$ trees whose leaves are $Q\cup W$.
\end{lemma}

\begin{proof}
We prove a slightly more general statement, for leaves with arbitrary weights $(f,s)$ with $f>0$ and $s\ge0$, where the cost of a forest is the sum of weight times depth, a pair compared lexicographically; for our weights this cost is $(c_j,z)$. We use induction on $j$. The case $j=0$ is clear, since the only forest with $N$ trees on $N$ leaves has cost $(0,0)$. Let $j>0$, and take an optimal forest $F$ with $N-j$ trees, where $N=m+w$. Since $j>0$, some tree has an internal node, so there are two sibling leaves $a,b$ of maximum depth. Let $x,y$ be the two leaves of smallest weight, which the greedy run merges first. Exchanging $x$ with $a$ and $y$ with $b$ does not increase the cost, because the weights of $x,y$ are not larger and the depths of $a,b$ are not smaller. Contracting the siblings $x,y$ into one leaf of weight $w_x+w_y$ gives a forest with $N-j$ trees on $N-1$ leaves, that is, with $j-1$ merges, and its cost is smaller by exactly $w_x+w_y$. The greedy forest is related in the same way to the greedy forest of the contracted instance, which is optimal by induction. Hence the greedy forest is optimal. The argument does not use how ties among equal pairs are broken.
\end{proof}

In particular, one run of the merges gives optimal forests for every $j$ simultaneously, also with respect to the secondary objective. Different ways of breaking ties among merged entries of equal sum may give different depths, even with the same cost. For example, the leaves $(4,4,4,4,8,8,16)$ can be merged so that the four leaves $4$ get depth $4$ and the two leaves $8$ get depth $2$, or so that all of them get depth $3$, at the same cost $128$; the two trees differ only in which of the two merged entries of sum $16$ is paired with the leaf $16$ (the one with the two leaves $8$ below it, or the one with four leaves $4$ below it). We therefore fix the order of creation, as above, and we note that it agrees with the order of the sums.

\begin{observation}
\label{obs:run-order}
The pairs taken by the merges of \cref{lem:forest-ties} are nondecreasing in the lexicographic order. Consequently, at every step the run merges the first two remaining entries of the list of all entries sorted by sum, where leaves come before merged entries of equal sum, and merged entries of equal sum come in the order of their creation.
\end{observation}

\begin{proof}
A merged entry is the sum of two pairs that were the smallest present, and the second component of a pair is nonnegative, so it is not smaller than either of them, nor than any entry that was present at that time; by induction, the pairs taken are nondecreasing. So merged entries are created in nondecreasing order of their pairs, and among merged entries of equal sum the order of creation is the order of the second components, with ties broken by creation in both orders. The entries of $Q$ are smaller than $\tau$, and all other entries are at least $\tau$ (\cref{obs:queue-half}), so ties of sums occur only among the frequencies of $W$ and the merged entries. A frequency of $W$ has second component $0$, so it never comes after a merged entry of equal sum. Hence the lexicographic order of the remaining entries agrees with the stated order.
\end{proof}

\subsection{The depths of the incoming entries}

Entries of $Q$ have values in $[\tau/2,\tau)$, except possibly one smaller entry (\cref{obs:queue-half}). We call the entries in $[\tau/2,\tau)$ \emph{regular}. Any two regular entries have ratio smaller than two. If $m\ge2$ and there is a small entry, it is merged first with the smallest regular entry and shares its depth afterwards.

\begin{lemma}
\label{lem:incoming-depths}
In the forest of \cref{lem:forest-ties}, there are numbers $\ell\ge0$, $0\le p\le m$ and $0\le e\le\min(2,p)$ such that, assigning depths to the entries of $Q$ from the largest to the smallest (entries of equal value in a suitable order, which does not change the cost), $m-p$ entries have depth $\ell$, then $p-e$ entries have depth $\ell+1$, and then $e$ entries have depth $\ell+2$.
\end{lemma}

\begin{proof}
If $m=1$, take $p=e=0$. Let $m\ge2$. In a lexicographically optimal forest, a strictly larger entry is never deeper than a smaller one, since exchanging them would decrease the cost. Let $\ell$ be the smallest depth of a regular entry, attained by an entry of value $a<\tau$. Every other regular entry has a value $b$ with $a/2<\tau/2\le b$.

Suppose that some regular entry of value $b$ has depth $\delta\ge\ell+3$. Give both this entry and the entry $a$ the depth $\ell+1$, and keep all other depths. Since $2\cdot2^{-\ell-1}\le2^{-\ell}+2^{-\delta}$, the sum of $2^{-\mathrm{depth}}$ over all leaves does not increase, so as in the proof of \cref{lem:forest-formula} below there is a forest with exactly $m+w-j$ trees whose depths are at most these. The first coordinate of its cost is smaller by at least $(\delta-\ell-1)b-a\ge2b-a>0$, a contradiction. Similarly, if two regular entries $b,b'$ had depth $\ell+2$, giving them and the entry $a$ the depth $\ell+1$ keeps the sum, since $2^{-\ell}+2\cdot2^{-\ell-2}=3\cdot2^{-\ell-1}$, and decreases the cost by $b+b'-a>0$, again a contradiction. So the regular entries have depths $\ell$, $\ell+1$ and $\ell+2$, at most one of them has depth $\ell+2$, and the larger ones are not deeper.

Finally, let $s<\tau/2$ be the small entry, if it exists. By \cref{obs:queue-half}, $s$ and the smallest regular entry $r$ have sum at least $\tau$, and every frequency of $W$ is at least $\tau>r$. So the greedy run merges $s$ and $r$ first, and $s$ has the same depth as $r$. Since $s$ is strictly smaller than every regular entry, no regular entry is deeper than $s$, so this is the largest depth of a regular entry. This gives the claimed shape, with $e\le2$.
\end{proof}

\subsection{Forest costs as cheapest coins}

Fix a \emph{depth cap} $k$ such that every forest that we consider has depth at most $k-3$. The forests that we consider are those of the first $j$ merges for $j\le j_++\lceil m'/2\rceil+1$, and all their merged entries are smaller than $2\tau'$, since they merge entries smaller than $\tau'$. In a standard band, every leaf except the small entry is at least $\tau/2$, the small entry has the depth of its sibling, and the value at least doubles within two merges along a path (\cref{lem:depth}, whose proof applies to any run of Huffman's algorithm). Since $\tau'=2^d\tau$, the depth is at most $2d+5$, and we take $k=2d+40$. In a group we take $k=4d+40$: a clean group has fewer than $2d$ frequencies and, since groups with long queues are processed directly, at most $2d+3$ incoming entries, and a forest on fewer than $4d+3$ leaves has depth less than $4d+3$.

Let $\phi$ be the cheapest-coin function of \cref{sec:oracle} for the lists $C_0=C_1=\dots=C_{k-1}=W$; that is, $\phi(x)$ is the cheapest set of coins of total width exactly $x$, where every frequency of $W$ provides one coin of each width $1,2,\dots,2^{k-1}$. A leaf of depth $\delta$ corresponds to its coins of the widths $2^{k-1},\dots,2^{k-\delta}$, whose total width is $2^k-2^{k-\delta}$. In a forest with $m+w-j$ trees in which every internal node has two children, the sum of $2^{-\delta}$ over all leaves is $m+w-j$, so its leaves use total width exactly $(m+w)2^k-(m+w-j)2^k=j2^k$.

\begin{lemma}[Forest costs]
\label{lem:forest-formula}
For $0\le j<m+w$, the pair $(c_j,z)$ of \cref{lem:forest-ties} is the lexicographic minimum, over all $\ell,p,e$ as in \cref{lem:incoming-depths} with $\ell+2\le k$, of
\begin{align*}
  x&=(j-m)\,2^k+(4m-2p-e)\,2^{k-\ell-2},\\
  \Big(\phi(x)+\ell\cdot\low_m(Q)+\low_p(Q)+\low_e(Q),\ \ m\ell+p+e\Big).
\end{align*}
\end{lemma}

\begin{proof}
The entries of $Q$ with the depths of \cref{lem:incoming-depths} use total width
\[
  m2^k-\big((m-p)2^{-\ell}+(p-e)2^{-\ell-1}+e\,2^{-\ell-2}\big)2^k=m2^k-(4m-2p-e)2^{k-\ell-2},
\]
and they cost $\ell\cdot\low_m(Q)+\low_p(Q)+\low_e(Q)$, since the smallest entries are the deepest. So the optimal forest gives a coin selection of total width $j2^k$ whose cost is the expression above, and the minimum is at most $(c_j,z)$. Conversely, a selection of coins for $W$ of width $x$ can be turned into depths of the frequencies of $W$ by replacing the coins of each frequency by its widest ones, which does not increase the cost, and these depths together with the depths of $Q$ satisfy Kraft's inequality~\cite{kraft1949,mcmillan1956} for a forest with at most $m+w-j$ trees. In detail: if the coins of $W$ have total width $x$, then after the replacement the leaves of $W$ have depths $\delta$ with $\sum_W(2^k-2^{k-\delta})\ge x$, so the sum of $2^{-\mathrm{depth}}$ over all leaves is at most $w-x2^{-k}+(4m-2p-e)2^{-\ell-2}=m+w-j$. Assigning consecutive dyadic subintervals of $[0,m+w-j)$ to the leaves, from the shallowest to the deepest, gives a forest with at most $m+w-j$ trees and these depths. Suppressing unary nodes, and then removing roots of trees with at least two leaves until there are exactly $m+w-j$ trees, only decreases depths, so the pair does not increase. This is possible because $m+w-j\le m+w$. By \cref{lem:forest-ties}, the resulting pair is at least $(c_j,z)$.
\end{proof}

\subsection{Few depths suffice}

\Cref{lem:forest-formula} has $O(k)$ choices of $\ell$. We need only $O(1)$ of them. Along any path of the forest, the merges with sums in $[\tau'/2,\tau')$ are at most two, so from $j_0$ to $j_+$ the depth of every entry of $Q$ grows by at most three. Indeed, the merges $j_0+1,\dots,j_+$ are merge $j_-$ and merges with sums in $[\tau'/2,\tau')$, and a path contains at most two of the latter, since the value at least doubles within two merges. Let $\ell_0=\lfloor z_{j_0}/m\rfloor$. By \cref{lem:incoming-depths}, $z_{j_0}=m\ell+p+e$ with $0\le p+e\le m+2$, so the smallest depth $\ell$ at $j_0$ lies in $[\ell_0-2,\ell_0]$. Depths only grow with $j$, so for every $j\in[j_0,j_+]$ the smallest depth lies in $[\max(0,\ell_0-2),\ell_0+3]$.

To find $j_-$, $j_+$ and $\ell_0$, we use that the band is clean: by \cref{lem:queue-stability}, the numbers $m$, $j_+=m+w-m(\tau')$ and $j_-=m+|W\cap[\tau,\tau'/2)|-m(\tau'/2)$ are within $3$, $6$ and $6$ of their values at the snapshot. At the start of the epoch, for each of the $O(1)$ possible values of $m$ and each $j$ within $8$ of the snapshot values of $j_-$ and $j_+$, and each $p,e$, the first coordinate in \cref{lem:forest-formula} is, as a function of the unknown number $\low_m(Q)$, the lower envelope of $O(k)$ lines with slopes $\ell$. We store these envelopes. After an update, we evaluate them for the actual $m$ and $\low_m(Q)$ in $O((m+1)\log k)$ time per candidate $j$, which gives $c_j$ and $z_j$ there. The marginal costs $c_j-c_{j-1}$ then identify $j_-$ and $j_+$ by comparison with $\tau'/2$ and $\tau'$.

\subsection{All forest costs in a window}

Fix one of the $O(1)$ depths $\ell$ and one $e\in\{0,1,2\}$. Consider the matrix whose rows are indexed by $j\in[j_0,j_+]$, whose columns are indexed by $p$, and whose entries are the first coordinate in \cref{lem:forest-formula}.

\begin{lemma}
\label{lem:monge}
The leftmost minimizing column of a row is nondecreasing in the row. Hence the row minima of all rows can be found with $O((m+m'+1)\log\nbar)$ evaluations of $\phi$.
\end{lemma}

\begin{proof}
Going from row $j$ to row $j+1$ adds $2^k$ to $x$, so the change in an entry is $\phi(x+2^k)-\phi(x)$, which is nondecreasing in $x$ by \cref{lem:sorted-differences} applied at width $2^k$. Since $x$ decreases in $p$, the matrix is Monge~\cite{aggarwal1987}, and the secondary coordinate does not depend on $j$. The feasible columns of a row form an interval whose endpoints are nondecreasing in $j$. Therefore an inversion of the leftmost minimizers would make two crossing entries feasible and violate the Monge inequality with our tie rule. The standard divide-and-conquer search for row minima of such matrices~\cite{aggarwal1987} evaluates the middle row on all feasible columns and recurses on the two halves with the column range cut at its minimizer; the column ranges at one depth of the recursion overlap only at their ends.
\end{proof}

\subsection{Evaluating the coin function without paying for the height}

A query of $\phi$ with the oracle of \cref{lem:oracle} costs $O(k\log\nbar)$, which would bring back a factor of the height. The arguments of \cref{lem:forest-formula} have a special form, which we exploit. Let $c=\lceil\log(8(\nbar+q+1))\rceil+1$. All arguments are of the form
\[
  x=t\,2^k+y\,2^a,\qquad 0\le a\le k,\quad 0\le y\le 8(\nbar+q+1),
\]
for some integer $t$.

\begin{lemma}[Skipping levels]
\label{lem:skip}
After $\softO(w(k+1)^3)$ preprocessing, $\phi$ can be evaluated at every argument of the above form in $O(\log^2\nbar)$ time.
\end{lemma}

\begin{proof}
Fix $a$. In the query of \cref{lem:oracle}, consider a level $i\ge a+c$. There the remaining target has the form $z2^i+y2^a$ with an integer $0\le z\le2w$, and the term $y2^a$ is smaller than $2^{i-1}$. By \cref{lem:thresholds} the thresholds at level $i$ are at least $2^i$ apart, so for fixed $(i,z)$ the number of coins chosen at level $i$ changes at most once as $y$ grows. We view the pairs $(i,z)$ as the vertices of a layered graph, where each vertex has an outgoing edge to $(i-1,2(z-j))$ with cost $\low_j(W)$, and $j$ depends on $y$ through one breakpoint. There are $O(wk)$ vertices and breakpoints.

We build a balanced binary tree over the range of $y$. At a node of this tree with range $R$, a vertex whose edge does not change on $R$ is \emph{fixed}. We contract maximal paths of fixed vertices, storing their endpoint and total cost, and pass only the other vertices, with edges redirected through the contracted paths, to the children. A vertex that reaches a node of the tree has a breakpoint in its range, and the ranges at one depth are disjoint, so each depth stores $O(wk)$ records and the whole tree $O(wk\log\nbar)$. A query follows one root-to-leaf path of the tree, using one stored shortcut per node.

The at most $c$ levels between $a$ and $a+c$ are evaluated directly with the thresholds. Below level $a$ the remaining target is a multiple of $2^a$ and at most $2^aw$, so we tabulate these $O(w)$ values with the oracle. Summing over all $a\le k$ gives the preprocessing bound.
\end{proof}

\begin{lemma}[Static transfer]
\label{lem:static-transfer}
Let $\bar m$ be the size of the incoming queue of the band at the snapshot. After $\softO\big((w+\bar m+1)(k+1)^4\big)$ preprocessing at the start of the epoch, a clean band computes its outgoing queue and its cost in $\softO(1+m+m')$ time after every update.
\end{lemma}

\begin{proof}
Locate $j_-$, $j_+$ and $\ell_0$ as explained above, then find all forest costs in $[j_0,j_+]$ with \cref{lem:monge} for each of the $O(1)$ choices of $\ell$ and $e$, evaluating $\phi$ by \cref{lem:skip}. The window has $O(1+m')$ rows by \cref{lem:recover-queue}, which finishes the computation. The preprocessing consists of the thresholds of the oracle, the index of \cref{lem:skip}, and the envelopes. The first two cost $\softO(w(k+1)^3)$. For the envelopes, there are $O(1)$ values of $m$ and of $j$, and $O(\bar m+1)$ choices of $p$ and $e$, since $m$ is within $3$ of $\bar m$. Each envelope has $O(k+1)$ lines, and each line needs one evaluation of $\phi$, in $\softO(k+1)$ time by \cref{lem:oracle}. So the envelopes cost $\softO((\bar m+1)(k+1)^2)$, and the total is within the stated bound.
\end{proof}

Summed over all clean bands of an epoch, the sizes $w$ add up to at most $\nbar$, and the sizes $\bar m$ add up to $O(1+\nbar/d+q^2)$ by \cref{lem:bands}, and so does the number of bands. This is $O(\nbar)$ for the parameters of \cref{sec:unbounded-analysis}, where $q^2\le\nbar$. So the preprocessing of all clean bands costs $\softO(\nbar(k+1)^4)$ in total, with $k=O(d)$ for a small band.

\section{Bands With Updates: Prefix Paths}
\label{sec:prefix-paths}

We now turn to the large bands. A large band may contain updates, and it receives a long incoming queue that changes after every update. \Cref{rem:why-not-simple} explains why the incoming queue must not be treated as a set of inserted frequencies at every level. In this section we derive a formula in which the queue appears only once.

Fix a large band $[\tau,\tau')$ with $\tau'\le2^d\tau$. Let $Q$ be its incoming queue, with $m$ entries, let $W$ be the current frequencies of the band, and let $n_B=m+|W|$. We run the merges of the band to the end, without the stopping rule of \cref{lem:composition}; the band then uses only the forest costs up to $j_+$, as in \cref{lem:recover-queue}. Every leaf of the band, except possibly the small entry of $Q$, is at least $\tau/2$, the small entry has the depth of its sibling (see the proof of \cref{lem:incoming-depths}), every merged entry is at most the total sum $(\nbar+q)\tau'$, and the value at least doubles within two merges along a path (\cref{lem:depth}). So the local tree has height at most $2\log\big(2(\nbar+q)2^d\big)+1\le k-3$, where
\[
  \lambda=\lceil\log(8\nbar+8)\rceil\qquad\text{and}\qquad k=2d+2\lambda+12.
\]

\subsection{One sorted stream}

Let $Z$ be the sorted list of all entries of the band: the leaves $Q\cup W$ and all merged entries, including the root, where leaves come before merged entries of equal value. Children are merged in consecutive pairs of $Z$. For $0\le t\le 2n_B-2$, let
\begin{align*}
  \pi(t)&=\low_t(Z),\\
  \chi(t)&=2\cdot\big(\text{the number of merged entries among the first $t$ entries of $Z$}\big).
\end{align*}
The $p$th merged entry equals $\pi(2p)-\pi(2p-2)$, since its children are the entries $2p-1$ and $2p$ of $Z$, and so the sum of the first $p$ merged entries is $\pi(2p)$. In particular, the forest cost $c_j$ of \cref{sec:static-bands} is $\pi(2j)$. The first $t$ entries of $Z$ consist of the $j(t)=t-\chi(t)/2$ smallest leaves and the $\chi(t)/2$ smallest merged entries, and the children of these merged entries are the first $\chi(t)$ entries of $Z$. So $\chi(t)<t$ for $t>0$, and
\begin{equation}
\label{eq:stream-split}
  \pi(t)=\min_{j+p=t}\Big(\low_j(Q\cup W)+\pi(2p)\Big),
\end{equation}
where $j$ and $p$ range over $0\le j\le n_B$ and $0\le p\le n_B-1$. Indeed, every pair $(j,p)$ describes $t$ distinct entries of $Z$, whose sum is at least $\pi(t)$, and the pair $(j(t),\chi(t)/2)$ attains $\pi(t)$. Moreover, $j(t)$ is the largest minimizing $j$: a split with more leaves replaces a merged entry of the prefix by a leaf outside the prefix, and such a leaf is strictly larger, since leaves come first among equal values. The map $\chi$ is nondecreasing.

No merge of the band has sum smaller than $\tau$, so the first $m$ entries of $Z$ are the entries of $Q$, and $\pi(t)=\low_t(Q)$ for $t\le m$. For $t>m$, the prefix contains all of $Q$. Let the \emph{generation} $\mathsf{gen}(t)$ be the smallest $g\ge0$ with $\chi^g(t)\le m$, and let the \emph{base rank} be $\beta(t)=\chi^{\mathsf{gen}(t)}(t)$. Since $\chi$ is nondecreasing, so is $\mathsf{gen}$, and the sets $G_i=\{t:\mathsf{gen}(t)=i\}$ are consecutive intervals $G_0=[0,m],G_1,G_2,\dots$; by definition, $\chi$ maps $G_i$ into $G_{i-1}$ for $i\ge1$. Within a generation the base rank is a composition of nondecreasing maps, hence nondecreasing, and in positive generations it is even, since $\chi$ only takes even values.

\begin{observation}
\label{obs:generations}
The largest depth in the forest of the first $j$ merges and $\mathsf{gen}(2j)$ differ by at most one. In particular there are at most $k$ generations, and the ranks $2j$ for $j_0\le j\le j_+$ lie in $O(1)$ generations.
\end{observation}

\begin{proof}
Let $F$ be the forest of the first $j$ merges and $D$ its largest depth. The first $2j$ entries of $Z$ are the entries of positive depth in $F$, and, exactly as in \cref{lem:depth-path}, $\chi^i(2j)$ is the number of entries of depth larger than $i$ in $F$. So $\chi^D(2j)=0\le m$, which gives $\mathsf{gen}(2j)\le D$. Conversely, if $g=\mathsf{gen}(2j)$, the first $\chi^g(2j)\le m$ entries are entries of $Q$, which are leaves of the band, so $\chi^{g+1}(2j)=0$ and $D\le g+1$. Between $j_0$ and $j_+$ every depth grows by at most three, as shown in \cref{sec:static-bands}, so $\mathsf{gen}(2j)$ takes at most five values there. Finally, $D\le k-3$.
\end{proof}

The intervals $G_i$ are found one after the other. If $G_{i-1}$ ends at $e$, then $t\in G_i$ if and only if $t>e$ and $\chi(t)\le e$, that is, the first $t$ entries contain at most $\lfloor e/2\rfloor$ merged entries. So $G_i$ ends right before the position of merged entry number $P=\lfloor e/2\rfloor+1$, which is $P$ plus the number of leaves not larger than this entry. Its value is the sum of the entries at positions $2P-1$ and $2P$, both at most $e+2$. Each of these two entries is either a leaf, or a merged entry with some number $p'$ whose children are earlier, so that $2p'\le e$ and its value $\pi(2p')-\pi(2p'-2)$ is determined by $\pi$ on the previous generations. Which of the two cases occurs is decided by comparing the next leaf with the next merged entry, as in Huffman's algorithm.

\subsection{Rank discrepancy}

At the start of an epoch, we compute the stream of the band for the snapshot. We use it to locate everything in the current stream.

\begin{lemma}[Rank discrepancy]
\label{lem:rank-discrepancy}
Suppose that the current multiset differs from the multiset of a stored stream by $h$ updates. Then for every value $y$, the numbers of entries of the two streams smaller than $y$ differ by $O(h+1)$, and the same holds for ``at most $y$''. The maps $\chi$ of the two streams at a common rank differ by $O(h+1)$.
\end{lemma}

\begin{proof}
We first count leaves. The entries of the global run that are consumed below $\tau$ are the first $2c_H(\tau)$ entries of the sorted sequence of all frequencies and merged entries. So for $y\le\tau$ the number of entries of $Q$ smaller than $y$ is $\max\big(0,\ c_A(y)+c_H(y)-2c_H(\tau)\big)$. The proof of \cref{lem:queue-stability} shows that $c_A$ and $c_H$ change by at most $h$ and $h+2$, so this number changes by $O(h+1)$; for $y>\tau$ it is $m$, which changes by $O(h+1)$ as well. The number of frequencies of $W$ smaller than $y$ changes by at most $h$. So the number of leaves smaller than $y$ changes by at most some $\ell_h=O(h+1)$, for every $y$.

Next we count merged entries. In the band, the merged entries are the sums of the consecutive pairs of $Z$, so, as in~\eqref{eq:half-count}, the number of merged entries smaller than $y$ is within $\frac12$ of half the number of entries smaller than $y/2$. Let $\epsilon(y)$ be the largest change, over $y'\le y$, of the number of merged entries smaller than $y'$. Then $\epsilon(y)\le\frac12(\ell_h+\epsilon(y/2))+1$, and since there are no merged entries below $\tau$, induction over $y$ gives $\epsilon(y)\le\ell_h+2$. The same argument applies to ``at most $y$''.

For $\chi$, the number of leaves in a prefix of length $t$ is
\[
  \max_y\ \min\Big(\#\{\text{leaves}\le y\},\ t-\#\{\text{merged entries}<y\}\Big),
\]
where $y$ also ranges over $-\infty$. Indeed, for every $y$, either all leaves up to $y$ are in the prefix, or a leaf up to $y$ is outside it; in the latter case every merged entry of the prefix is smaller than $y$, since leaves come first among equal values, so the prefix has at least $t-\#\{\text{merged entries}<y\}$ leaves. So every term is at most the number of leaves of the prefix, and $y$ equal to the value of the last entry of the prefix attains it. This maximum changes by at most the larger of the two discrepancies, and $\chi(t)$ is twice $t$ minus it.
\end{proof}

\subsection{One core list for all levels}

We now replace the frequencies of $W$ by a fixed list, as in \cref{sec:deletions}, with one important difference: we use \emph{the same} core list at every level. Cut the positions of the snapshot stream into blocks of $b$ consecutive positions. In every block, remove the $q+1$ smallest and the $q+1$ largest frequencies of $W$ and keep the rest as the \emph{core} of the block. Since an epoch has $q$ updates, in every block with a nonempty core at least one of the removed frequencies on each side survives until the end of the epoch. Entries of $Q$ never belong to a core. The concatenation of the cores is one sorted list $C$, fixed for the whole epoch. At most $O(q(1+\nbar/b))$ frequencies are left out of $C$, which is much less than $\nbar^{0.83}$, so $C$ is nonempty.

A block is \emph{damaged} if its core is nonempty and one of its frequencies was deleted; its \emph{survivors} are its frequencies that were not deleted. Exactly as in \cref{sec:deletions}, every current leaf of the band is of one of three kinds: an \emph{extra} leaf, which is an entry of $Q$, an inserted frequency, or a surviving frequency outside all damaged blocks and outside $C$; a survivor of a damaged block; or a core entry of an undamaged block. A rank $t$ is \emph{exceptional} if its $j(t)$ smallest leaves contain a nonempty proper part of the survivors of some damaged block, and \emph{ordinary} otherwise. Exceptional ranks are evaluated directly. For $t>m$, the $j(t)$ smallest leaves contain all of $Q$.

\begin{lemma}
\label{lem:events-large}
Summed over all large bands, the number of ranks at which some count or offset of the replacement rules changes, the number of block ends, and the number of directly evaluated ranks is
\[
  \nu=O\big(q\,\nbar/b+\nbar^{0.17}q(b+q+1)\big).
\]
\end{lemma}

\begin{proof}
The counts and offsets change only at the ranks of extra leaves, at the ends of damaged blocks, and at the rank $m$. Consider a large band with $w$ snapshot frequencies and an incoming queue of size $\bar m$ at the snapshot. Its snapshot run starts with $w+\bar m$ leaves and creates $w+\bar m-1$ merged entries, so its stream has $2(w+\bar m)-1$ positions, which form
\[
  \Big\lceil\frac{2(w+\bar m)-1}{b}\Big\rceil=O\Big(1+\frac{w+\bar m}{b}\Big)
\]
blocks. Each block has at most $2q+2$ trimmed frequencies, and the band has at most $q$ inserted frequencies. Over the at most $\nbar^{0.17}$ large bands, $\sum w\le\nbar$, and $\sum\bar m=O(1+\nbar/d+q^2)=O(\nbar)$ by \cref{lem:bands} at the snapshot, since $q^2\le\nbar$. So the number of trimmed frequencies is $O(q\nbar^{0.17}+q\nbar/b)$, and the first term is absorbed by the term $\nbar^{0.17}q(b+q+1)$ of the bound. By \cref{lem:rank-discrepancy}, a surviving frequency moves by $O(q)$ positions in the stream during the epoch, so the survivors of one damaged block occupy $O(b+q)$ consecutive ranks, and so do the exceptional ranks of this block. There are at most $q$ damaged blocks per band. Summing over the at most $\nbar^{0.17}$ large bands, whose snapshot sizes add up to at most $\nbar$, gives the bound.
\end{proof}

\subsection{A prefix formula with a free base rank}

For $a\ge1$, let $\phi_a$ be the cheapest-coin function of \cref{sec:oracle} for the lists $C_0=C_1=\dots=C_{a-1}=C$: every entry of $C$ provides one coin of each width $1,2,\dots,2^{a-1}$, and $\phi_a(x)$ is the cheapest cost of total width exactly $x$, or $+\infty$. We build the thresholds of \cref{lem:thresholds} for all $a\le k$.

Let $t$ be an ordinary rank, and call a damaged block \emph{full} at $t$ if all its survivors are among the $j(t)$ smallest leaves. As in \cref{def:triple}, let
\begin{align*}
  \delta(t)&=\big(\text{number of extra leaves among the $j(t)$ smallest}\big)+\sum_{\text{full }Y}e_Y,\\
  v(t)&=\big(\text{cost of the extra leaves among the $j(t)$ smallest}\big)+\sum_{\text{full }Y}v_Y.
\end{align*}

\begin{lemma}[Offsets]
\label{lem:offsets}
Let $t$ be ordinary, and let $L$ be the current leaves of the band. For every set $J\subseteq C$, there are $|J|+\delta(t)$ distinct leaves in $L$ of total cost at most $\cost(J)+v(t)$; in particular $\low_{|J|+\delta(t)}(L)\le\cost(J)+v(t)$. Moreover, there is a set $J_t\subseteq C$ with $|J_t|=j(t)-\delta(t)$ and $\cost(J_t)+v(t)=\low_{j(t)}(L)$.
\end{lemma}

\begin{proof}
This is the level-$i$ part of the proof of \cref{lem:representation}, with the $j(t)$ smallest leaves in place of the $j$ smallest frequencies. For the first claim, keep the entries of $J$ in undamaged blocks, replace the entries of $J$ in a damaged block by survivors with \cref{lem:rules} (the full rule for full blocks, the empty rule otherwise), and add the extra leaves among the $j(t)$ smallest. For the second claim, the $j(t)$ smallest leaves consist of extra leaves, all survivors of the full blocks, and core entries of undamaged blocks, since $t$ is ordinary; replacing the survivors of every full block by its core gives $J_t$.
\end{proof}

Now follow the path $t_0=t$, $t_1=\chi(t_0)$, $t_2=\chi(t_1),\dots$ and stop after $a\ge1$ steps, either at the base, when $t_a\le m$, or at the first rank $t_a$ that is evaluated directly. We call $p=t_a$ the \emph{endpoint} of the formula. It is \emph{free} if the path stops at the base, and then $p=\beta(t)$; it is \emph{fixed} otherwise, and then $p>m$, and $\beta(t)=\beta(p)$ is a different rank. Let
\[
  \delta_{\mathsf{path}}=\sum_{j=0}^{a-1}2^{a-j}\delta(t_j),\qquad v_{\mathsf{path}}=\sum_{j=0}^{a-1}v(t_j).
\]
If the endpoint is free, every even $\kappa\in[0,m]$ is \emph{admissible} and we put $b_0(\kappa)=\low_\kappa(Q)$. If it is fixed, the only admissible value is $\kappa=p$, and $b_0(p)=\pi(p)$. In both cases, the \emph{winning endpoint} $\kappa^*$ is $\beta(t)$ if the endpoint is free and $p$ if it is fixed. Whenever a rank $p$ is evaluated directly, we store its record $\big(\pi(p),\beta(p),\chi(p)\big)$, so that a formula with the fixed endpoint $p$ can report $\beta(t)=\beta(p)$. Since $p>m$, we have $\beta(p)=\beta(\chi(p))$, and $\chi(p)$ lies in the previous generation, which is processed first.

\begin{lemma}[Prefix formula]
\label{lem:prefix-formula}
With the notation above,
\begin{equation}
\label{eq:prefix-formula}
  \pi(t)=v_{\mathsf{path}}+\min_{\kappa}\Big(b_0(\kappa)+\phi_a\big(2^{a-1}t-\delta_{\mathsf{path}}/2-\kappa/2\big)\Big).
\end{equation}
If the endpoint is free, the smallest minimizing $\kappa$ is the base rank $\beta(t)$. In both cases, for the winning endpoint $\kappa=\kappa^*$, choosing at every level the largest optimal number of coins follows the actual path $t_0,t_1,\dots$: at depth $i$ it takes $j(t_i)-\delta(t_i)$ coins.
\end{lemma}

\begin{proof}
We compare with an auxiliary family of lists. For a sorted list $B$, let $M^B_{-1}=B$ and $M^B_i=\merge\big(L,\pairs(M^B_{i-1})\big)$ for $i\ge0$, and let $\sigma^B_i$ be the prefix sums of $M^B_i$. Consider counts $n_0,\dots,n_{a-1}\in[0,n_B]$ and $\kappa\in[0,|B|]$ with
\begin{equation}
\label{eq:aux-width}
  \sum_{i=0}^{a-1}n_i\,2^{a-1-i}+\kappa/2=2^{a-1}t,
\end{equation}
and their cost $\sum_i\low_{n_i}(L)+\low_\kappa(B)$. Here $n_i$ is the number of leaves used at the level of width $2^{a-1-i}$, and $\kappa$ the number of entries of $B$ used at width $1/2$. The proof of \cref{lem:package-merge} applies verbatim, with $B$ in place of the empty list $M_{-1}$, and shows that the smallest such cost is $\sigma^B_{a-1}(t)$, and $+\infty$ if $t>|M^B_{a-1}|$. If $B$ is a prefix of $Z$, then by induction on $i$ every list $M^B_i$ has at most $|Z|$ entries and its $r$th entry is at least $Z[r]$: this holds for $B$, the $p$th package of $M^B_{i-1}$ is then at least $Z[2p-1]+Z[2p]$, which is the $p$th merged entry, and $Z$ is the merge of $L$ with all merged entries. Hence $\sigma^B_{a-1}(t)\ge\pi(t)$ whenever it is finite.

Now take any allowed $\kappa$ and any coins $J_0,\dots,J_{a-1}\subseteq C$, where $J_i$ is used at width $2^{a-1-i}$ and their total width is the argument of $\phi_a$ in~\eqref{eq:prefix-formula}. Let $n_i=|J_i|+\delta(t_i)$. By \cref{lem:offsets}, $n_i\le n_B$ and $\low_{n_i}(L)\le\cost(J_i)+v(t_i)$, and the counts satisfy~\eqref{eq:aux-width} by the definition of $\delta_{\mathsf{path}}$. With $B=Z[1..m]=Q$ at the base, or $B=Z[1..t_a]$ at a fixed endpoint, where $b_0(\kappa)=\low_\kappa(B)$, we get
\[
  v_{\mathsf{path}}+\sum_i\cost(J_i)+b_0(\kappa)\ \ge\ \sum_i\low_{n_i}(L)+\low_\kappa(B)\ \ge\ \sigma^B_{a-1}(t)\ \ge\ \pi(t).
\]
So every term of the minimum is at least $\pi(t)$. For the converse, take $\kappa=t_a$ and $J_i=J_{t_i}$ from \cref{lem:offsets}. Since $t_{i+1}=2(t_i-j(t_i))$, a telescoping sum gives $\sum_ij(t_i)2^{a-1-i}=2^{a-1}t-t_a/2$, so these coins have exactly the width in~\eqref{eq:prefix-formula}, and the term equals $\sum_i\low_{j(t_i)}(L)+\pi(t_a)=\pi(t)$ by~\eqref{eq:stream-split} along the path. This proves~\eqref{eq:prefix-formula}.

Now consider a minimizing term, with admissible $\kappa$ and counts $n_i$ as above, and the corresponding list $B$. Let $u_0=t$ and $u_{i+1}=2(u_i-n_i)$, so $u_a=\kappa$. Since the counts from level $i$ on are feasible for width $u_i2^{a-1-i}$, we have $u_i\le|Z|$, and $u_{i+1}\le2n_B-2$ as it is even. So~\eqref{eq:stream-split} gives $\pi(u_i)\le\low_{n_i}(L)+\pi(u_{i+1})$ for every $i$. Since $\pi(\kappa)=\low_\kappa(B)$ for both choices of $B$, summing gives
\[
  \pi(t)\le\sum_i\low_{n_i}(L)+\low_\kappa(B)\le\text{the term}=\pi(t).
\]
So every inequality is an equality, and $n_i$ is a minimizing $j$ in~\eqref{eq:stream-split} at $u_i$. As $j(u_i)$ is the largest one, $u_{i+1}\ge2(u_i-j(u_i))=\chi(u_i)$. By induction $u_i\ge t_i$ for all $i$, since $\chi$ is nondecreasing. If the endpoint is free, this gives $\kappa=u_a\ge t_a=\beta(t)$, and as $\beta(t)$ itself attains the minimum, it is the smallest minimizer.

Finally, fix $\kappa=\kappa^*$, so that the argument of $\phi_a$ is fixed, and only the coin choices vary. The oracle of \cref{lem:thresholds} takes the largest optimal number of coins at the top level. Every optimal choice of coins gives a minimizing term with this $\kappa$, so $u_1\ge t_1$ by the above, that is, $|J_0|\le j(t_0)-\delta(t_0)$, and the actual path attains this. So the oracle takes $|J_0|=j(t_0)-\delta(t_0)$. The same argument applies to the remaining levels, since an optimal completion of an optimal first choice is again optimal, and the completions compared all end at the same $\kappa^*$.
\end{proof}

\begin{example}
\label{ex:prefix-formula}
Let $Q=(4,5,6,7)$, $W=(8,10,15,20)$ and $C=(10,15)$. The first twelve entries of $Z$ are
\[
  4,\ 5,\ 6,\ 7,\ 8,\ \mathbf{9},\ 10,\ \mathbf{13},\ 15,\ \mathbf{17},\ 20,\ \mathbf{23},
\]
where merged entries are in bold, so $\pi(12)=137$. The path is $12\to8\to4$, so $a=2$. At $t=12$ the prefix has eight leaves, two of which are core coins, so $(\delta,v)=(6,50)$; at $t=8$ it has six leaves, one of which is a core coin, so $(\delta,v)=(5,30)$. Hence $\delta_{\mathsf{path}}=4\cdot6+2\cdot5=34$ and $v_{\mathsf{path}}=80$. For $\kappa=0,2,4$ the targets are $7,6,5$. The first exceeds the total width $6$ of the coins. The other two give
\[
  80+9+50=139\qquad\text{and}\qquad 80+22+35=137,
\]
so the minimum is $137=\pi(12)$, attained at the base rank $\kappa=4$. The top level uses two coins of width two, and indeed $\chi(12)=2(12-2-6)=8$.

If instead the formula is cut at the rank $8$, then $a=1$, the endpoint $p=8$ is fixed, $\delta_{\mathsf{path}}=2\cdot6=12$ and $v_{\mathsf{path}}=50$. The only admissible value is $\kappa=8$, with $\pi(8)=62$, and the target is $12-6-4=2$, so
\[
  50+\pi(8)+\phi_1(2)=50+62+25=137.
\]
The endpoint $8$ is not the base rank of $12$; the formula reports the base rank $\beta(12)=\beta(8)=4$ from the record of the rank $8$.
\end{example}

\subsection{Pieces}

We partition every generation into \emph{pieces}: maximal intervals of ranks on which the piece of $\chi(t)$ in the previous generation is the same and all counts of the events of \cref{lem:events-large} are the same. On a piece, the offsets $\delta(t_j)$ and $v(t_j)$ along the path do not depend on $t$, and we store their whole history. As in \cref{lem:bisection-full}, every event creates a new piece boundary once, and the boundary propagates to at most $k$ generations, so there are $O(\nu k)$ pieces in total.

The formula~\eqref{eq:prefix-formula} is exact, but evaluating it naively costs $\Omega(m)$ candidates $\kappa$ and $\Omega(k)$ levels per rank. The next section reduces both costs.

\section{Evaluating Prefix Paths Quickly}
\label{sec:fast-paths}

In this section we show how to read the forest costs $\pi(2j)$, $j_0\le j\le j_+$, of a large band from the formula~\eqref{eq:prefix-formula}. Two costs have to be avoided. The first is the number of candidates for the base rank $\kappa$, which can be as large as $m$ for every rank $t$. The second is the number of levels $a$, which can be as large as $k$ for every evaluation of $\phi_a$.

Besides the epochs of length $q$, we use \emph{short epochs} of $q'$ updates, and three more parameters: the number $r$ of levels that one jump skips, the size $\gamma$ of the groups in which candidates are discarded, and the spacing $\eta$ of auxiliary landmarks. All are fixed in \cref{sec:unbounded-analysis}; we only need $r>20\lambda$, $k>13r$, $d>30r$, $q'<q$, and $\gamma$ at least a large constant times $kq'$. At the start of every short epoch we compute the sorted list of every large band explicitly; we call it the \emph{reference list} and write $\chi_0$ and $\delta_0$ for its map and offsets.

The section proceeds in four steps. First, we retire candidates for the base rank that are never attained, so that every rank has few candidates left; this already gives a slow way to evaluate $\pi$, $\beta$ and $\chi$ at any single rank (\cref{lem:retired,lem:retire-search,lem:slow}). Second, we use these slow evaluations to locate the ranks at which a path must stop early, the cuts (\cref{lem:safeguards,lem:cut-count}). Third, away from the cuts, the choices of the next $r$ levels can be predicted from the reference list, and we build jump indexes that skip $r$ levels at once (\cref{lem:threshold-table,lem:prediction,lem:jumps}). Finally, these jumps accelerate the evaluation of the rows that the band must read (\cref{lem:row,lem:read-band}).

\subsection{Two tools}

The first tool evaluates a run of consecutive targets of one coin function much faster than one by one.

\begin{lemma}[Consecutive targets]
\label{lem:consecutive}
After $\softO((|C|+1)k^2)$ preprocessing, the values $\phi_a(x),\phi_a(x+1),\dots,\phi_a(x+z-1)$ for $z\le4\nbar+4$ consecutive feasible targets can be computed in $\softO(k+z)$ time. If the two extreme targets have already been followed down to the first level at which their counts differ, the remaining time is $\softO(z)$.
\end{lemma}

\begin{proof}
All functions $\phi_a$ use the same list $C$ at every level, so one oracle with $k$ levels serves all $a\le k$ (\cref{rem:prefix-levels}). Follow the two extreme targets down the oracle together as long as they choose the same number of coins; all targets in between then choose the same number as well, and the whole interval is translated by the same amount. At a level of width larger than $4\nbar+4$, at most one threshold can split the interval, since thresholds are at least the width apart (\cref{lem:thresholds}). At the first split, each of the two new intervals has an endpoint at a threshold or right before it. For every threshold and its predecessor, we precompute their downward paths: for every number of further levels, the accumulated cost, the translation, and the largest interval around the endpoint that follows the same choices. These intervals are computed level by level: after $h$ levels all targets of the interval are translated by the same amount, so the targets that also agree at level $h+1$ form the part of the interval between two consecutive thresholds of that level, found by binary search. This takes $\softO(k)$ time per endpoint, and $\softO((|C|+1)k^2)$ for the $O((|C|+1)k)$ endpoints. The intervals are nested, so a binary search finds the next split of any interval anchored at such an endpoint, and every split again produces anchored intervals. There are fewer than $z$ splits. The last $O(\lambda)$ levels, where widths are small, are scanned per target.
\end{proof}

The second tool counts the values of a composition of monotone maps that are known only up to an error.

\begin{lemma}[Image count]
\label{lem:image-count}
Consider $j$ nondecreasing integer maps, and for each of them a nondecreasing lower map and a nondecreasing upper map that bracket it and differ by at most $e$ at every argument. Let $f$, $l$ and $h$ be the compositions of the true, lower and upper maps. Then for every $x$, the interval $[l(x),h(x)]$ contains at most $2j(e+1)+1$ distinct values of $f$. Moreover, for every number $y$, the arguments $x$ with $l(x)\le y\le h(x)$ form an interval, on which $f$ takes at most $4j(e+1)+2$ distinct values.
\end{lemma}

\begin{proof}
Write $g_i$, $l_i$, $h_i$ for the $i$th true, lower and upper map, so that $l_i\le g_i\le h_i$ and $h_i-l_i\le e$, and let $f'$, $l'$, $h'$ be the compositions of the first $j-1$ maps. We use induction on $j$; for $j=0$ the interval is a single point. Let $j\ge1$ and fix $x$, and consider a value $f(x')=g_j(f'(x'))$ in $[l(x),h(x)]=[l_j(l'(x)),h_j(h'(x))]$. If $f'(x')\in[l'(x),h'(x)]$, then by induction there are at most $2(j-1)(e+1)+1$ possible values of $f'(x')$, hence of $f(x')$. If $f'(x')<l'(x)$, then $f(x')\le g_j(l'(x))$, since $g_j$ is nondecreasing, and $f(x')\ge l_j(l'(x))\ge g_j(l'(x))-e$; so $f(x')$ is one of the $e+1$ values $g_j(l'(x))-e,\dots,g_j(l'(x))$. The point $l'(x)$ need not be a value of $f'$, so we count all of them. Symmetrically, $f'(x')>h'(x)$ adds at most $e+1$ values. In total there are at most $2(j-1)(e+1)+1+2(e+1)=2j(e+1)+1$ values.

For the second claim, the sets $\{x:l(x)\le y\}$ and $\{x:h(x)\ge y\}$ are a prefix and a suffix of the domain, since $l$ and $h$ are nondecreasing, so their intersection is an interval $[x_1,x_2]$. For $x\in[x_1,x_2]$, the value $f(x)$ lies between $f(x_1)$ and $f(x_2)$. The values that are at most $y$ lie in $[l(x_1),h(x_1)]$, since $f(x)\ge f(x_1)\ge l(x_1)$ and $y\le h(x_1)$, and the values that are at least $y$ lie in $[l(x_2),h(x_2)]$. The first claim, applied at $x_1$ and $x_2$, gives at most $4j(e+1)+2$ values.
\end{proof}

\Cref{lem:image-count} also applies when a true map is given only on the arguments that are actually visited, after extending it as follows. Let $g_i$ be such a map, with lower and upper maps $l_i$ and $h_i$. At an unvisited integer $x$, let $v$ be the value of $g_i$ at the last visited argument before $x$, and set
\[
  \hat g_i(x)=\max\big\{l_i(x),\ \min\{v,h_i(x)\}\big\},
\]
and $\hat g_i(x)=l_i(x)$ before the first visited argument; at visited arguments $\hat g_i=g_i$. Then $l_i\le\hat g_i\le h_i$. Within a gap between two visited arguments $x_1<x_2$, the map $\hat g_i$ is nondecreasing, since $v$ is fixed and both bounds are nondecreasing. It is at least $g_i(x_1)$, since $h_i(x)\ge h_i(x_1)\ge g_i(x_1)=v$, and at most $g_i(x_2)$, since $l_i(x)\le l_i(x_2)\le g_i(x_2)$ and $v\le g_i(x_2)$. So $\hat g_i$ is nondecreasing on all integers, and the lemma applies with the same error parameter $e$.

\subsection{Corridors and retiring candidates}

In a short epoch, the current $\chi$ differs from $\chi_0$ by at most $e_0=O(q'+1)$ at every rank, by \cref{lem:rank-discrepancy}, where we extend $\chi_0$ beyond the end of the reference list by its last value. For a rank $t$ of generation $i\ge1$, define $l(t)$ by applying $i$ times the map $x\mapsto\chi_0(x)-e_0$, clipped at each step to the current generation below, and $h(t)$ in the same way with $\chi_0(x)+e_0$. Since $\chi$ maps every generation into the previous one, the clipped maps still bracket $\chi$, so $l(t)\le\beta(t)\le h(t)$; both maps are nondecreasing, and each is computed in $O(k)$ time from the stored array $\chi_0$. We call $[l(t),h(t)]$ the \emph{corridor} of $t$. By \cref{lem:image-count} with $e=2e_0$ and $j\le k$, a corridor contains $O(kq')$ distinct values of $\beta$ on any one generation.

The candidates for the base rank are the even numbers in $[0,m]$. We keep a set of \emph{active} candidates for every generation, starting with all of them, and \emph{retire} candidates that are never attained, as follows. At every generation, cut the sorted active candidates into consecutive groups of $\gamma$, where a final group with fewer than $\gamma$ candidates is never marked. A group of $\gamma$ candidates is \emph{marked} if some corridor of this generation contains it entirely; two binary searches decide this. If no group of the generation is marked, we skip its retirement. In a marked group, we keep only the candidates that are attained as $\beta(t)$ for some $t$ of this generation. This is safe: for $t\in G_{i+1}$ with $i\ge1$ we have $\beta(t)=\beta(\chi(t))$ and $\chi(t)\in G_i$, so every base rank attained in a later generation is already attained in generation $i$. A marked group lies inside a corridor, so it keeps $O(kq')$ candidates, and we choose $\gamma$ so that this is at most $\gamma/2$.

\begin{lemma}
\label{lem:retired}
After the retirement of a generation, every corridor of this generation contains at most $2\gamma+O(kq')$ active candidates, and it contains $\beta(t)$ for every rank $t$ of this or a later generation whose corridor it is. Over all generations and bands, there are $O(m_{\mathsf{all}}/\gamma)$ marked groups, where $m_{\mathsf{all}}$ is the total size of the incoming queues of all large bands.
\end{lemma}

\begin{proof}
A corridor is an interval of candidates. Every group that lies inside it is marked, and keeps only attained candidates, of which the corridor contains $O(kq')$; at most two further groups meet the corridor. Base ranks are never retired, as shown above. Every marked group has $\gamma$ candidates and keeps at most $\gamma/2$, so it retires at least $\gamma/2$ candidates. A band has at most $m/2+1$ candidates in total, which gives the bound.
\end{proof}

To find the attained candidates of the marked groups without scanning all ranks of a generation, we use that $\beta$ is nondecreasing within a generation. The procedure $\mathsf{Search}([a,b],[\mathit{lo},\mathit{hi}])$ receives an interval of ranks of the generation and an interval of candidates that contains $\beta(t)$ for every $t\in[a,b]$. It stops in the following three cases. If $a>b$, there is nothing to do. If $\mathit{lo}=\mathit{hi}$, then $\beta(t)=\mathit{lo}$ for every $t\in[a,b]$, so $\mathit{lo}$ is attained, and it records $\mathit{lo}$. If every candidate of a marked group in the closed interval $[\mathit{lo},\mathit{hi}]$ has already been recorded, there is nothing left to find; we test this in $O(\log\nbar)$ time with a balanced tree over the candidates of the marked groups that stores the number of unrecorded candidates in every subtree. Otherwise it takes the middle rank $t$, computes $\beta(t)$ by evaluating~\eqref{eq:prefix-formula} over the active candidates in $[\mathit{lo},\mathit{hi}]$ that lie in the corridor of $t$ (if the endpoint $p$ of the formula is fixed, no candidates are needed, and $\beta(t)=\beta(p)$ is read from the record of $p$), records $\beta(t)$, and calls $\mathsf{Search}([a,t-1],[\mathit{lo},\beta(t)])$ and $\mathsf{Search}([t+1,b],[\beta(t),\mathit{hi}])$. We start with all ranks of the generation and all active candidates.

\begin{lemma}
\label{lem:retire-search}
$\mathsf{Search}$ records every attained candidate that lies in a marked group. For a generation with $R$ marked groups, it evaluates $O(\gamma R\log\nbar)$ candidates in total, and $O\big((R\,kq'+g)\log\nbar\big)$ runs of consecutive even candidates, where $g$ is the number of gaps in the active list of this generation.
\end{lemma}

\begin{proof}
The candidate interval passed to a call contains $\beta(t)$ for all its ranks, since $\beta$ is nondecreasing, so every evaluation is correct by \cref{lem:prefix-formula} and the argument in the proof of \cref{lem:slow}. Let $v$ be an attained candidate in a marked group, attained at a rank $t^*$, and suppose that $v$ is never recorded. Every call whose rank interval contains $t^*$ has a candidate interval that contains $v=\beta(t^*)$. Such a call does not stop: its rank interval is nonempty, its candidate interval is not the single candidate $v$, since then $v$ would be recorded, and it contains the unrecorded candidate $v$ of a marked group. So it evaluates its middle rank, which is not $t^*$, since $\beta(t^*)=v$ would be recorded, and it calls itself on the half that contains $t^*$. The rank intervals shrink, so this cannot go on forever, a contradiction.

At one depth of the recursion, the candidate intervals have disjoint interiors. A call that stops costs $O(1)$, and there are at most two of them for every call of the previous depth that does not stop. A call that does not stop contains an unrecorded candidate of a marked group, so it either has its candidate interval inside one marked group, or its interval crosses the boundary of a marked group; there are $O(R)$ calls of the second kind per depth, and the calls of the first kind inside one group are at most one more than the number of attained values in it, which is $O(kq')$. A call of the first kind evaluates only candidates of its group, and these are disjoint for different calls. A call of the second kind evaluates the candidates of marked groups in its interval, again disjoint, and at most $2\gamma$ candidates of unmarked groups, since every group inside the corridor is marked. So one depth evaluates $O(\gamma R)$ candidates, in $O(R\,kq'+g)$ runs, and there are $O(\log\nbar)$ depths.
\end{proof}

\subsection{The slow interface}

The retirement gives a first, slow way to evaluate $\pi$. We process the generations in increasing order. For generation $i$, we first find its interval, as in \cref{sec:prefix-paths}, then its pieces, by bisection over its ranks as in \cref{lem:bisection-full}, and then we retire its candidates. Every step only evaluates $\pi$ and $\chi$ on the previous generations, or on generation $i$ itself through~\eqref{eq:prefix-formula} with the pieces of generation $i$.

\begin{lemma}[Slow interface]
\label{lem:slow}
After the retirement of its generation, $\pi(t)$, $\beta(t)$ and $\chi(t)$ can be computed for any rank $t$ in $\softO(\gamma k)$ time, and a prescribed number of at most $k$ steps of the path from $t$ can be followed in $\softO(\gamma k^2)$ time. Building the generations, the pieces and the retirement for all large bands costs
\[
  \softO\Big(m_{\mathsf{all}}+(\nu+\nbar^{0.17})\gamma k^3+\big(m_{\mathsf{all}}/\gamma\big)k^3q'\Big)
\]
per update.
\end{lemma}

\begin{proof}
For a rank $t$, use~\eqref{eq:prefix-formula} with the stored history of its piece. If the endpoint $p$ of the formula is fixed, the only admissible value is $\kappa=p$; the formula gives $\pi(t)$ in $\softO(k)$ time, and $\beta(t)=\beta(p)$ is read from the stored record of $p$. If the endpoint is free, restrict the minimum to the active candidates in the corridor of $t$, of which there are $O(\gamma+kq')$ by \cref{lem:retired}. Every term of~\eqref{eq:prefix-formula} is at least $\pi(t)$, and $\beta(t)$ is among these candidates and attains $\pi(t)$, so the restricted minimum is $\pi(t)$, and its smallest minimizer is $\beta(t)$ by \cref{lem:prefix-formula}. The candidates form $O(\gamma+kq')$ runs, each handled with \cref{lem:consecutive} in $\softO(k)$ time plus its length. In both cases, by \cref{lem:prefix-formula}, the oracle's count at the top level for the winning endpoint $\kappa^*$ is $j(t)-\delta(t)$, which gives $\chi(t)=2(t-j(t))$. When a rank $t$ is evaluated directly, we store its record $(\pi(t),\beta(t),\chi(t))$.

For the cost, a generation has $O(1+\text{number of its pieces})$ piece boundaries, and each is found with $O(\log\nbar)$ tags, each of which needs $\chi$ at one rank, that is, a binary search over packages of the previous generation, with $O(\log\nbar)$ slow evaluations. There are $O((\nu+\nbar^{0.17})k)$ pieces in total, which gives the second term. Deciding whether a group is marked takes two binary searches over the ranks of the generation, since the corridor ends are nondecreasing, with $O(k)$ time per corridor; this is $\softO(k)$ per group and $\softO((m_{\mathsf{all}}/\gamma+\nbar^{0.17})k^2)$ in total, which is dominated by the last term. By \cref{lem:retire-search,lem:retired}, the evaluated candidates sum to $\softO(m_{\mathsf{all}})$ over all generations. Every marked group leaves $O(kq')$ candidates, so every active list has $O((m_{\mathsf{all}}/\gamma)kq')$ gaps, and each run costs $\softO(k)$ to start, which gives $\softO((m_{\mathsf{all}}/\gamma)k^2q')$ per generation. Active candidates are stored as ordered runs with subtree sizes, with persistent versions for earlier generations.
\end{proof}

The slow interface is fast enough to locate the exceptional ranks and the cuts below, but too slow for every forest cost that the band must output. The rest of this section removes the factor $\gamma k$ for the ranks that are read.

\subsection{The geometry of one descent}

Consider the descent of a target through the oracle of $\phi_a$. At remaining length $a$, write the target as $x=y\,2^{a-1}$, so that $y$ is a \emph{normalized} target, and let $j_a(y)$ be the number of coins that the oracle takes at the top level, interpolated by flooring between grid points. One level maps
\[
  y\longmapsto2\big(y-j_a(y)\big).
\]
For integers, the map $f_a(z)=2(z-j_a(z))$ is nondecreasing and $2$-Lipschitz, and the floor of the next true normalized target differs from $f_a(\lfloor y\rfloor)$ by at most two.

\begin{lemma}[Length parameter]
\label{lem:length-parameter}
At a fixed normalized target $y\ge0$, the lengths $a$ for which $y$ is feasible form a suffix, and on it $j_a(y)$ is nonincreasing in $a$. For $a\ge2\lambda$, it takes only $O(1)$ distinct values.
\end{lemma}

\begin{proof}
The target $x$ is feasible for $\phi_a$ if and only if $0\le x\le|C|(2^a-1)$ (\cref{obs:domain}), that is, $0\le y\le2|C|(1-2^{-a})$, and this range grows with $a$.

The proof of \cref{lem:sorted-differences} describes the top level explicitly. Write the integer target as $x=\rho+h2^{a-1}$ with $0\le\rho<2^{a-1}$, and let $b_0,b_1,\dots,b_{a-2}$ be the binary digits of $\rho$, from the lowest. Let $L_0=C$, and for $i=0,\dots,a-2$ let $L_{i+1}=\merge\big(C,\pairs(\mathsf{drop}_{b_i}(L_i))\big)$, where $\mathsf{drop}_1$ removes the first entry of a list and $\mathsf{drop}_0$ does nothing. Then the successive increments of $\phi_a$ along the progression $\rho,\rho+2^{a-1},\rho+2\cdot2^{a-1},\dots$ are the entries of $L_{a-1}$, and the top level takes as many coins as there are entries of $C$ among the first $h$ entries of $L_{a-1}$, entries of $C$ coming first on ties. Indeed, this is exactly the induction in the proof of \cref{lem:sorted-differences}: the increments of $g_\ell$ with step $2^{\ell+1}$ along a progression are the sums of consecutive pairs of the increments with step $2^\ell$, starting at the first or the second one according to the next digit, and merging with $C$ adds the coins of the next level. The number of entries of $C$ among the first $h$ entries of $\merge(C,E)$ is $\max_v\min\big(\#\{C\le v\},\,h-\#\{E<v\}\big)$, which can only decrease when the entries of $E$ decrease or new entries are added.

Now compare the lengths $a$ and $a+1$ at the same normalized target $y$. The integer targets are $x$ and $x'=2x+b$ with $b\in\{0,1\}$, so $x'=\rho'+h2^a$ with the same $h$ and $\rho'=2\rho+b$, whose digits are $b,b_0,b_1,\dots$. So the list sequence for $a+1$ starts with $L'_1=\merge(C,\pairs(\mathsf{drop}_b(C)))$, which is entrywise at most $L_0=C$ and not shorter, and then applies the same operations as the sequence for $a$. All three operations preserve ``entrywise at most and not shorter'', so the final list for $a+1$ is entrywise at most $L_{a-1}$, and the top count for $a+1$ is at most the top count for $a$.

For the last claim, compare a length $a\ge2\lambda$ with a longer length $a'$. As above, both sequences apply the same $a-1$ operations, starting from $C$ and from a list of the form $\merge(C,P)$ with $|P|\le|C|$. For a value $v$, the numbers of entries smaller than $v$ in these two starting lists differ by at most $|C|$. Dropping the first entry changes such a count by at most one, a pairing roughly halves it, as in~\eqref{eq:half-count}, and merging with $C$ adds the same number to both. So the discrepancy $D$ after one operation is at most $D/2+2$, and after $\lambda\ge\log(8|C|)$ operations it is at most $5$. Hence the top counts for all lengths $a'\ge a$ differ from the one for $a$ by at most $5$, and since they are nonincreasing in $a'$, they take at most six values.
\end{proof}

\begin{lemma}[Spent width]
\label{lem:spent-width}
For every $j\ge1$, the total width spent by the first $j$ levels of the descent is nondecreasing in the integer target. In particular, the whole sequence of choices of the first $j$ levels is constant on an interval of targets whenever its spent widths agree at the two endpoints.
\end{lemma}

\begin{proof}
Compare the targets $x$ and $x+1$, and let $D_i\ge0$ be the difference of their spent widths after $i$ levels, so $D_0=0$. All widths above the level of width $w'$ are multiples of $2w'$, so $D_i$ is a multiple of $2w'$, say $D_i=2cw'$, and the remaining targets before this level differ by $1-2cw'$. If $c=0$, the remaining target of $x+1$ is larger by one, and its count is not smaller, since counts are nondecreasing in the target (\cref{lem:thresholds}). If $c\ge1$, its remaining target is smaller by $2cw'-1<2cw'$, and since consecutive thresholds at this level are at least $w'$ apart, its count is smaller by at most $2c$. In both cases $D_{i+1}=D_i+(\text{difference of the counts})\cdot w'\ge0$. So the spent widths are nondecreasing, by induction on the levels and then on the targets. If the spent widths after every level $i\le j$ agree at two targets, they agree at every target in between, and so do the counts, which are the differences of consecutive spent widths divided by the widths.
\end{proof}

These facts hold because every level uses the same list $C$. This is the reason for using one core list at all levels.

\subsection{Normalized targets along a path}

Fix a rank $t$ whose formula~\eqref{eq:prefix-formula} has length $a$, its path $t_0=t,t_1,\dots,t_a$, and a candidate $\kappa$. For $0\le i\le a$, the \emph{normalized target} at depth $i$ is
\[
  y_i(\kappa)=t_i-\sum_{l=i}^{a-1}2^{i-l}\delta(t_l)-\kappa\,2^{i-a}.
\]
For $i=0$, this is the argument of $\phi_a$ in~\eqref{eq:prefix-formula} divided by $2^{a-1}$, and the oracle of $\phi_{a-i}$, started at the target $y_i2^{a-i-1}$, describes the levels from depth $i$ on. By \cref{lem:prefix-formula}, the oracle takes $c_i=j(t_i)-\delta(t_i)$ coins at depth $i$ for the winning endpoint $\kappa=\kappa^*$, and since $t_{i+1}=2(t_i-c_i-\delta(t_i))$,
\[
  y_{i+1}(\kappa)=2\big(y_i(\kappa)-c_i\big).
\]
The same holds for every candidate as long as its counts agree with those of $\kappa^*$, that is, up to the first split of the candidate interval. Two candidates have normalized targets that differ by at most $m2^{i-a}$.

\subsection{The reference list and marks}

At the start of every short epoch, we compute the sorted list $Z_0$ of every large band explicitly, with the same core list $C$ and the damaged blocks at that time, and its maps $\chi_0$, $j_0$ and $\delta_0$; this is the \emph{reference list}. We write $m_0$ for the size of its incoming queue. During the short epoch, the current list changes by at most $q'$ updates in the band, and its incoming queue changes; by \cref{lem:queue-stability} and \cref{lem:rank-discrepancy} there is a number $e_0=O(q'+1)$ such that $|m-m_0|\le e_0$, $|\chi(u)-\chi_0(u)|\le e_0$ at every common rank $u$, and for every leaf or value $x$ the numbers $\mathsf{pos}(x)$ and $\mathsf{pos}_0(x)$ of entries that precede $x$ in the current and in the reference list differ by at most $e_0$. Here a leaf precedes another leaf if it comes earlier in the order of leaves, which is the same in both lists, and a merged entry precedes a leaf or value if it is smaller.

For a current rank $u>m$, a leaf $x$ lies \emph{below} $u$ if $\mathsf{pos}(x)<u$, and similarly below a reference rank. The leaves of the current list below $u$ are its $j(u)$ smallest leaves. We define the \emph{signed count}
\[
  \varsigma(u)=(m-m_0)+\#\{\text{added leaves below $u$}\}-\#\{\text{removed leaves below $u$}\},
\]
where the added leaves are the frequencies of the band that are in the current list but not in the reference list, and the removed leaves those in the reference list but not in the current one. So $|\varsigma(u)|\le\Sigma$ for some $\Sigma=O(q'+1)$.

The \emph{marks} are the following leaves: every extra leaf of either list that is not an entry of the incoming queue, every added or removed leaf, and the first and the last survivor of every damaged block of either list. A current position $p$ is \emph{marked} if $p=\mathsf{pos}(x)$ for a mark $x$, if $p\le m+1$, or if $p$ lies between $\mathsf{pos}(x)$ and $\mathsf{pos}(x')$ for the first and the last survivor $x,x'$ of a damaged block of either list. We distinguish the marks, which are leaves, from the marked positions, which are ranks. Over all large bands, there are $O(\nu)$ marks, since the added and removed leaves of a short epoch are $O(\nbar^{0.17}q')$. Apart from the prefix $[0,m+1]$, the marked positions are the positions of marks and the positions in the \emph{span} of a damaged block, that is, between its first and its last survivor. By the proof of \cref{lem:events-large}, and since $|\mathsf{pos}(x)-\mathsf{pos}_0(x)|\le e_0$, every span has $O(b+q)$ positions. A band has at most $q$ damaged blocks in each of the two lists, so the spans of all large bands contain $O(\nbar^{0.17}q(b+q))=O(\nu)$ positions. Hence there are $O(\nu)$ marked positions outside the prefixes. The function $\delta$ changes only at marked positions, and so does $\varsigma$; the analogous statements hold for $\delta_0$ with the positions $\mathsf{pos}_0$.

Fix a constant $c_1$, and let $D=c_1(q'+1)$ with $D>e_0+2\Sigma+1$.

\begin{lemma}[Shift]
\label{lem:shift}
Let $u$ be a current rank such that no position in $[u-D,u+D]$ is marked, and let $z=u-2\varsigma(u)$. Then $u$ and $z$ are ordinary ranks, $z>m_0$, every mark lies below both $u$ and $z$ or below neither, and
\[
  \delta(u)=\delta_0(z)+\varsigma(u).
\]
\end{lemma}

\begin{proof}
Let $x$ be a mark. If $\mathsf{pos}(x)<u-D$, then $\mathsf{pos}_0(x)\le\mathsf{pos}(x)+e_0<u-D+e_0\le z+2\Sigma-D+e_0<z$, so $x$ is below both ranks. If $\mathsf{pos}(x)>u+D$, then $\mathsf{pos}_0(x)>u+D-e_0\ge z-2\Sigma+D-e_0>z$, so $x$ is below neither. Since positions up to $m+1$ are marked, $u>m+D$, and so $z\ge u-2\Sigma>m+e_0\ge m_0$. A rank is exceptional only if the first survivor of some damaged block lies below it and the last one does not. For $u$ this would put $u$ between the two positions, which are marked; for $z$ it would put the two marks on different sides of $z$, but then, by the above, also on different sides of $u$.

Now compare the two offsets. Every leaf of the incoming queue lies below both ranks, which accounts for $m-m_0$. Every other leaf that is not in a block with a removed leaf or a damaged block is either a core entry, which counts for neither offset, or an extra leaf, which is a mark and is in both lists or is an added leaf. Common extra leaves contribute equally, and an added leaf below the ranks contributes $+1$ to $\delta(u)$ only.

It remains to consider a block $B$ that is damaged in one of the lists or has a removed leaf. In a list where $B$ is damaged, its contribution to the offset at an ordinary rank is the number of its present frequencies outside the core minus the number of its deleted core entries if it is full, and $0$ otherwise. In a list where $B$ is undamaged, it is the number of its frequencies outside the core that lie below the rank. At most $q$ frequencies are removed during the whole epoch, which contains the current short epoch and all earlier ones, so $B$ keeps at least one of its $q+1$ smallest and one of its $q+1$ largest frequencies in the current list, where it is damaged; its first and last current survivors $x,x'$ are marks, and every core entry of $B$ lies between them. If $x$ were below $u$ and $x'$ not, $u$ would be exceptional. Every removed leaf of $B$ is a mark, and so are the first and last reference survivors of $B$ if $B$ is damaged in the reference list; all of them lie on the same side of both ranks, and $z$ is not exceptional. The common frequencies of $B$ lie between $x$ and $x'$.

If $x$ and $x'$ are both below the ranks, $B$ is full for $u$, and its core entries and common frequencies are below both ranks. If $B$ is damaged in the reference list, all its removed leaves are below $z$, since otherwise $z$ would be exceptional, so $B$ is full for $z$ as well, and the two contributions differ by minus the number of its removed leaves. If $B$ is undamaged in the reference list, its reference contribution counts its common and its removed frequencies outside the core below $z$, while the current one counts its common frequencies outside the core minus its removed core entries, all of which lie below. Again the difference is minus the number of removed leaves below the ranks.

If $x$ and $x'$ are both above the ranks, $B$ contributes $0$ to $\delta(u)$, and its core entries and common frequencies are above both ranks. If $B$ is damaged in the reference list, no removed leaf is below $z$, since otherwise $z$ would be exceptional, so it contributes $0$ to $\delta_0(z)$ too. If it is undamaged there, it contributes the number of its removed frequencies outside the core below $z$. In both cases the difference is minus the number of removed leaves of $B$ below the ranks.

Adding up gives $\delta(u)-\delta_0(z)=(m-m_0)+\#\{\text{added below}\}-\#\{\text{removed below}\}=\varsigma(u)$.
\end{proof}

\subsection{Corridors of a state}

For a current rank $u$ and a depth $l\ge0$, let $[\mathsf L_l(u),\mathsf H_l(u)]$ be obtained from $[u,u]$ by applying $l$ times the maps $x\mapsto\chi_0(x)-e_2$ and $x\mapsto\chi_0(x)+e_2$ to the two ends, where $e_2=e_0+4\Sigma$. Both ends are nondecreasing in $u$.

\begin{lemma}
\label{lem:state-corridor}
Let $u=u_0,u_1,\dots$ be the path of $u$ in the current list, with $\varsigma(u_i)=\varsigma(u)$ for all $i\le l$, and let $z=u-2\varsigma(u)$. Then $u_l\in[\mathsf L_l(u),\mathsf H_l(u)]$, and both $u_l-2\varsigma(u)$ and $\chi_0^l(z)$ lie in $[\mathsf L_l(u)-2\Sigma,\mathsf H_l(u)+2\Sigma]$.
\end{lemma}

\begin{proof}
The first claim holds because $|\chi(x)-\chi_0(x)|\le e_0\le e_2$ and both bracketing maps are nondecreasing; it implies the claim for $u_l-2\varsigma(u)$. For the third, $\chi_0$ is nondecreasing and $2$-Lipschitz, since one more entry adds at most one merged entry. So $\chi_0(z)\ge\chi_0(u-2\Sigma)\ge\chi_0(u)-4\Sigma\ge\mathsf L_1(u)$, and by induction, if $\chi_0^i(z)\ge\mathsf L_i(u)$, then $\chi_0^{i+1}(z)\ge\chi_0(\mathsf L_i(u))\ge\mathsf L_{i+1}(u)$. The upper bound is symmetric.
\end{proof}

The \emph{physical test} of a state $u$ at depth $l$ fails if some marked current position lies in $[\mathsf L_l(u)-D-e_0-2\Sigma,\ \mathsf H_l(u)+D+e_0+2\Sigma]$.

\subsection{Landmarks}

Let $f_{a}(w)=2(w-j_{a}(w))$ for integers $w$, where $j_a(w)$ is the number of coins that the oracle of $\phi_a$ takes at the top level for the target $w2^{a-1}$. The feasible integers $w$ form an interval $[0,w_{\max}]$ by \cref{obs:domain}, and outside it we extend $j_a$ by its value at the nearer end: $j_a(w)=j_a(0)=0$ for $w<0$, and $j_a(w)=j_a(w_{\max})$ for $w>w_{\max}$. On the feasible interval, counts increase by at most one when the normalized target increases by one, and outside it they are constant. So for every integer $w$,
\[
  f_a(w+1)-f_a(w)=2\big(1-(j_a(w+1)-j_a(w))\big)\in\{0,2\},
\]
that is, the extended map $f_a$ is nondecreasing and $2$-Lipschitz on all integers. For a real normalized target $y$ at length $a$, the oracle takes $j_a(\lfloor y\rfloor)$ or $j_a(\lfloor y\rfloor)+1$ coins, so the floor of the next normalized target lies in $[f_a(\lfloor y\rfloor)-2,f_a(\lfloor y\rfloor)+1]$. Accordingly, for an integer interval $I$ and a length $a$, let $\mathsf F_a(I)=[f_a(\min I)-4,\ f_a(\max I)+3]$. If $I$ contains $\lfloor y\rfloor+[-2,2]$, then $\mathsf F_a(I)$ contains $\lfloor y'\rfloor+[-2,2]$ for the next normalized target $y'$, and $\mathsf F_a$ is monotone under inclusion.

Recall the \emph{landmark spacing} $\eta$; the multiples of $\eta$ are \emph{landmarks}. For a rank $t$ of an original piece, a length $a$ at most the length of its original formula, and the corresponding numbers $R_0=\sum_{l<a}2^{-l}\delta(t_l)$, let $I_0=[\lfloor t-R_0\rfloor-3,\lfloor t-R_0\rfloor+2]$ and $I_{j+1}=\mathsf F_{a-j}(I_j)$. For every candidate, $\lfloor y_j\rfloor+[-2,2]\subseteq I_j$, by induction, since $0\le t-R_0-y_0<1$ for $2^a>4\nbar$. The \emph{landmark test} of $t$ at length $a$ and depth $j$ fails if $I_j$ contains a landmark.

\subsection{Cuts}

The formula~\eqref{eq:prefix-formula} may be stopped early at any rank $t_i$ of the actual path, using the exact value $\pi(t_i)$ there, so that $t_i$ becomes a fixed endpoint; \cref{lem:prefix-formula} still holds, with the same proof. We call this a \emph{cut} at $t_i$. A cut rank is evaluated directly with \cref{lem:slow}, and its record $(\pi(t_i),\beta(t_i),\chi(t_i))$ is stored. We prescribe the following cuts.
\begin{itemize}
\item For every state $u$ whose original formula has length more than $12r$, and every $0\le l\le6r$ such that the physical test of $u$ at depth $l$ fails, a cut at $u_l$.
\item For every rank $t$, every length $a>12r$ of its original formula, and every $1\le j\le r$ such that the landmark test fails, a cut at $t_j$.
\end{itemize}
The formula of a rank then stops at the first prescribed cut on its path, at the first exceptional rank, or at the base, whichever comes first. We compute the resulting formulas generation by generation: the formula of $t$ is that of $\chi(t)$, one level longer, unless $t$ itself is a cut. So every generation is cut into \emph{refined pieces}, on which the length and the endpoint of the formula and all offsets up to it are fixed. We also refine the pieces at the positions where $\varsigma$ changes, so that every refined piece stores the depths at which $\varsigma$ changes along its paths.

\begin{lemma}[Safeguards]
\label{lem:safeguards}
Let $t$ be a rank whose refined formula has length $a$, and let $i$ be a depth with $a-i>12r$. Then the physical tests of $t_i$ pass at all depths $l\le6r$, and the landmark tests of $t_i$ at length $a-i$ pass at all depths $j\le r$.
\end{lemma}

\begin{proof}
The refined formula of $t_i$ is the rest of the formula of $t$, so it has length $a-i>12r$, and the original formula of $t_i$ is at least as long. If a test of $t_i$ failed at depth $l\le6r$, there would be a prescribed cut at depth $i+l<a$ on the path of $t$, and the formula of $t$ would stop there. For the landmark tests we also use that the test was made for every length, in particular for the length $a-i$ that the refined formula of $t_i$ has.
\end{proof}

\begin{lemma}
\label{lem:cut-count}
The number of prescribed cuts is $\rho=O\big((\nbar/\eta+\nu k)k^2r^2+\nu k\,r^2q'\big)$, and they are found, and the refined pieces built, in $\softO((\rho+\nu k)\gamma k^2)$ time per update.
\end{lemma}

\begin{proof}
We first reduce the physical tests to $O(\nu)$ marked positions. Let $u$ be a state whose original formula has length more than $12r$, and let $l\le6r$. Then $u_l$ is not the endpoint of the original formula, which stops at the base or at an exceptional rank, so $u_l>m$. The window of the physical test of $u$ at depth $l$ is an interval that contains $u_l$, so it meets the prefix $[0,m+1]$ if and only if it contains the single position $m+1$. So it suffices to consider $m+1$ and the $O(\nu)$ marked positions outside the prefixes, each position of a span counted individually.

Consider one such position $p$, one depth $l\le6r$ and one generation. Since $\mathsf L_l$ and $\mathsf H_l$ are nondecreasing, the states whose test at depth $l$ catches $p$ form an interval. The map $u\mapsto u_l$ is a composition of $l$ nondecreasing maps $\chi$, each bracketed by $\chi_0\pm e_2$, so by the argument of the second part of \cref{lem:image-count}, with the interval of $p$ widened by $D+e_0+2\Sigma$ on both sides, the cut ranks $u_l$ take $O(le_2+D+\Sigma)=O(rq')$ values, each on a run of consecutive states. A run produces a cut only if it contains a state whose original formula has length more than $12r$. The original formula has a fixed length on every original piece, and the pieces of a generation are sorted, so this is decided by a binary search among the pieces. Summed over the $O(\nu)$ positions, the $O(r)$ depths and the $O(k)$ generations, this gives $O(\nu kr^2q')$ cuts.

For the landmark tests, fix an original piece, a length $a$ and a depth $j$. On a piece the offsets are fixed, so $t-R_0$ is $t$ minus a constant, and the ends of $I_j$ are nondecreasing in $t$. So the ranks whose interval $I_j$ contains a given landmark form an interval. On the piece, the shifted ranks $s_j=t_j-\lfloor R_j\rfloor$, with $R_j=\sum_{l\ge j}2^{j-l}\delta(t_l)$, are nondecreasing in $t$, they differ from $\lfloor y_j\rfloor$ by at most two, and so the map $s_j\mapsto s_{j+1}$ is bracketed by $f_{a-j}$ plus and minus a constant. As above, the cut ranks $t_j$ take $O(j+1)$ values on the interval. It suffices to inspect the landmarks between the extreme values of $\lfloor t_j-R_j\rfloor$ on the piece and one more on either side: if an interval $I_j$ contains a landmark farther out, it contains the nearer one too. As $t_j$ is nondecreasing on the piece, the spans of these values over the pieces of one generation add up to $O(\nbar)$, which gives $O(\nbar/\eta+\text{number of pieces})$ landmarks for every generation, length and depth. There are $O(\nu k)$ original pieces, $O(k)$ generations, $O(k)$ lengths and $r$ depths, which gives the first term.

We account separately for discovering the cuts and for propagating them. To discover the cuts, every interval of states is found by binary search, with $O(k)$ time per corridor. The runs inside it are found by binary search as well, and every probe follows $l\le6r$ steps of a path with \cref{lem:slow}, in $\softO(\gamma kr)$ time. The landmark cuts are found in the same way, since the ranks of a piece whose interval $I_j$ contains a given landmark form an interval, and the runs of $t_j$ inside it are found by following $j\le r$ steps. So the discovery costs $\softO(\rho\gamma kr)$.

To propagate the cuts, note that every cut creates $O(1)$ new boundaries of refined pieces in its generation, and so do the $O(\nu k)$ boundaries of the original pieces. A boundary at a rank $s$ of generation $g$ is a boundary in generation $g+1$ at the smallest rank $t$ with $\chi(t)\ge s$, which is found by a binary search over the ranks of generation $g+1$, with $O(\log\nbar)$ slow evaluations of $\chi$, in $\softO(\gamma k)$ time. A new refined piece copies the history of the refined piece of its preimage, extended by one level, in $O(k)$ time. Every boundary propagates through at most $k$ generations, so propagating all of them costs
\[
  O(\rho+\nu k)\cdot k\cdot\softO(\gamma k+k)=\softO\big((\rho+\nu k)\gamma k^2\big).
\]
Together with the discovery, this is $\softO((\rho+\nu k)\gamma k^2)$, since $r\le k$.
\end{proof}

\subsection{An index for targets near a threshold}

At a length $a$, consider a threshold $\theta$ of the top level of $\phi_a$, in normalized units. Let $T_0=[\lfloor\theta\rfloor-1,\lfloor\theta\rfloor+1]$ and $T_{j+1}=\mathsf F_{a-j}(T_j)$. If one of $T_1,\dots,T_r$ contains a landmark, we do not build a table for $(\theta,a)$. Otherwise each $T_j$ has fewer than $\eta$ elements, and we build a table for all integer targets whose normalized value lies in $[\theta-2^{-2r},\theta+2^{-2r}]$.

\begin{lemma}[Tables near a threshold]
\label{lem:threshold-table}
On the range of a table, the sequence of counts of the next $r$ levels takes $O(r\eta)$ different values, each on an interval of targets. For every cell we store the counts, their total cost, and the sum $o=\sum_{l<r}2^{r-l}c_l$ of the counts $c_l$. All tables are built in $\softO(\nbar\eta k^2r^2)$ time at the start of an epoch. Moreover, if a state $u$ of a refined formula with more than $12r$ remaining levels has a normalized target within $2^{-2r}$ of $\theta$, for some candidate, then the table for $(\theta,a)$ exists, where $a$ is the remaining length.
\end{lemma}

\begin{proof}
On the range, the floor of the normalized target after $j$ levels lies in $T_j$, by the same induction as for landmarks. The spent width after $j$ levels is nondecreasing in the target by \cref{lem:spent-width}, and it is a multiple of the width $w_j$ of level $j$. The range of targets has length $2^{a-2r}\le w_j$ for $j\le r$, and the remaining targets after $j$ levels lie in an interval of length $|T_j|w_j$, so the spent width takes $O(|T_j|+2)=O(\eta)$ values. By the second part of \cref{lem:spent-width}, the counts are constant between consecutive changes of the spent widths, which gives the cells. We find every change by binary search over the targets, with $O(k)$ probes of $r$ direct levels each. There are $O(|C|)$ thresholds per level and $k$ levels.

For the last claim, let $y$ be the normalized target of $u$ for that candidate. Then $|\lfloor y\rfloor-\lfloor\theta\rfloor|\le1$, so $T_0\subseteq\lfloor y\rfloor+[-2,2]\subseteq I_0$, where $I_0$ is the interval of the landmark test of $u$ at length $a$. Since $\mathsf F$ is monotone under inclusion, $T_j\subseteq I_j$ for every $j$, and the landmark tests of $u$ pass by \cref{lem:safeguards}.
\end{proof}

\subsection{Jumps away from thresholds}

At the start of every short epoch, we compute for every reference rank $z$ the predicted normalized target
\[
  \hat y(z)=z-\sum_{l=0}^{4r-1}2^{-l}\delta_0\big(\chi_0^l(z)\big),
\]
a dyadic number with at most $4r$ fractional bits.

\begin{lemma}[Prediction]
\label{lem:prediction}
Let $u$ be a state of a refined formula with $a>12r$ remaining levels, such that $\varsigma$ is constant on the next $4r$ states $u_0=u,u_1,\dots,u_{4r-1}$, and let $z=u-2\varsigma(u)$. For a candidate $\kappa$, let $y(\kappa)$ be the normalized target at $u$ defined in the previous subsection, along the actual path. Then the winning endpoint $\kappa^*$ satisfies
\[
  |y(\kappa^*)-\hat y(z)|\le16\nbar\,2^{-4r}+\Sigma\,2^{1-4r},
\]
and every candidate $\kappa$ satisfies $|y(\kappa)-\hat y(z)|\le2^{-3r}$. Moreover, $u_l-2\varsigma(u)=z_l$ for all $l<4r$, where $z_0=z$ and $z_{l+1}=2(z_l-c_l-\delta_0(z_l))$ with the actual counts $c_l$.
\end{lemma}

\begin{proof}
By \cref{lem:safeguards}, the physical tests of $u$ pass at all depths $l<4r$. By \cref{lem:state-corridor}, $u_l$ lies in the corridor, so no position within $D$ of $u_l$ is marked, and \cref{lem:shift} gives $\delta(u_l)=\delta_0(u_l-2\varsigma)+\varsigma$, writing $\varsigma=\varsigma(u)$. Together with $u_{l+1}=2(u_l-c_l-\delta(u_l))$, this gives the second claim by induction. Also by \cref{lem:state-corridor}, both $z_l$ and $\chi_0^l(z)$ lie in the reference interval $[\mathsf L_l(u)-2\Sigma,\mathsf H_l(u)+2\Sigma]$. If $\delta_0$ took different values on this interval, the reference position of some mark would lie in it, and the current position of that mark would lie within $e_0$ of it, in a range that the physical test excludes. So $\delta_0(\chi_0^l(z))=\delta_0(z_l)=\delta(u_l)-\varsigma$, and
\begin{align*}
  y(\kappa^*)-\hat y(z)
  &=\Big(u-\sum_{l=0}^{a-1}2^{-l}\delta(u_l)-\kappa^*2^{-a}\Big)-\Big(z-\sum_{l=0}^{4r-1}2^{-l}\big(\delta(u_l)-\varsigma\big)\Big)\\
  &=2\varsigma-\varsigma\sum_{l=0}^{4r-1}2^{-l}-\sum_{l=4r}^{a-1}2^{-l}\delta(u_l)-\kappa^*2^{-a}
    && \why{$u-z=2\varsigma$}\\
  &=\varsigma\,2^{1-4r}-\sum_{l=4r}^{a-1}2^{-l}\delta(u_l)-\kappa^*2^{-a}.
\end{align*}
All offsets and all candidates are at most $4\nbar$, and $a>12r$, which gives the first bound. For another candidate $\kappa$, the definition of the normalized target gives $y(\kappa)-y(\kappa^*)=2^{-a}(\kappa^*-\kappa)$, so
\begin{align*}
  |y(\kappa)-\hat y(z)|
  &\le|y(\kappa)-y(\kappa^*)|+|y(\kappa^*)-\hat y(z)|
    && \why{triangle inequality}\\
  &\le4\nbar\,2^{-a}+16\nbar\,2^{-4r}+\Sigma\,2^{1-4r}
    && \why{$|\kappa-\kappa^*|\le4\nbar$}\\
  &\le2^{-3r}
    && \why{$a>12r$ and $2^r\ge2^{20\lambda}\gg\nbar+\Sigma$}.
\end{align*}
\end{proof}

We now build a graph of jumps. Its vertices are the pairs $(z,i)$ of a reference rank $z$ and a layer $0\le i<r$, and it depends on a parameter $A$, the remaining length at layer $0$, with $13r<A\le k$. At the vertex $(z,i)$, let $a=A-i$ and let $\mathcal I(z)$ be the interval of radius $2^{-3r}$ around $\hat y(z)$. Since $a-1\ge4r$, the ends of $\mathcal I(z)$ correspond to integer targets at length $a$. If $\mathcal I(z)$ contains a feasible target, let $g^-$ and $g^+$ be its smallest and largest feasible targets. If the oracle of $\phi_a$ takes the same number $c$ of coins at $g^-$ and $g^+$, the vertex has an edge to $(2(z-c-\delta_0(z)),i+1)$ with cost $\low_c(C)$; otherwise it is a \emph{stop}. As $A$ varies, the feasible range of $\mathcal I(z)$ and the two counts change only $O(1)$ times, by \cref{lem:length-parameter}, since $a>2\lambda$. As in \cref{lem:skip}, we build a balanced binary tree over $A$ and contract paths of fixed edges in every node, storing for every contracted path its end vertex, its total cost, its number $h$ of levels, and the sum $o=\sum_l2^{h-l}c_l$ of its counts. This takes $\softO(\nbar r^2)$ time per short epoch, including the predictions, and a query follows one root-to-leaf path.

\begin{lemma}[Jumps]
\label{lem:jumps}
Let $u$ be a state of a refined formula with $A>13r$ remaining levels such that $\varsigma$ is constant on its next $5r$ states, and let $z=u-2\varsigma(u)$. Then the query at $(z,0)$ with parameter $A$ either reaches layer $r$, or stops at some layer $i<r$. Up to that layer, its edges use exactly the counts of all candidates before the first split, and its vertices are $u_l-2\varsigma(u)$. At a stop, all normalized targets of the candidates lie within $2^{-2r}$ of a single threshold of the top level of $\phi_{A-i}$, and the table of \cref{lem:threshold-table} for this threshold exists.
\end{lemma}

\begin{proof}
We show by induction on the layer $i$ that, if the query reaches layer $i$, then all candidates took the same counts as the winning endpoint $\kappa^*$ on the levels above $u_i$, and the vertex is $z_i=u_i-2\varsigma(u)$. This holds for $i=0$. For a layer $i<r$, the state $u_i$ has more than $12r$ remaining levels and constant $\varsigma$ on its next $4r$ states, so \cref{lem:prediction} applies at $u_i$. By the induction hypothesis, the true normalized target of every candidate $\kappa$ at $u_i$ is $y(\kappa)$, as defined along the actual path, so all of them lie in $\mathcal I(z_i)$, and they are feasible. If the counts at $g^-$ and $g^+$ agree, all targets in between have the same count, since counts are nondecreasing in the target. So all candidates, including $\kappa^*$, take this count. The count of $\kappa^*$ is the actual count $c_i$, by \cref{lem:prefix-formula}, so the edge goes to $z_{i+1}$ by the second part of \cref{lem:prediction}, and the induction continues. Otherwise a threshold lies in $\mathcal I(z_i)$, which has length $2^{1-3r}<1$, so it is the only one, since thresholds are at least one normalized unit apart, and all targets lie within $2^{1-3r}\le2^{-2r}$ of it. The table exists by \cref{lem:threshold-table}.
\end{proof}

\subsection{Evaluating a row}

We call the evaluation of~\eqref{eq:prefix-formula} at one rank $t$ a \emph{row}. Its candidates are the active even base ranks between two bounds inherited from neighbouring rows.

\begin{lemma}[One row]
\label{lem:row}
A row whose candidates lie in a range of $z$ consecutive even numbers is evaluated, including the base rank $\beta(t)$, in $\softO(1+k/r+q'r+z)$ time.
\end{lemma}

\begin{proof}
At a fixed endpoint $p$, we evaluate a single target, and return the base rank $\beta(t)=\beta(p)$ stored in the record of $p$. Otherwise, after discarding infeasible candidates, the targets of the candidates lie in an interval of at most $z$ consecutive integers. We descend the two extreme targets together, keeping the current state $u$ of the path, its depth, and the exact normalized targets of the two extremes, which are determined by $u$ and the offsets stored in the refined piece. As long as the two extremes take the same counts, all candidates in between do, and the shared path is the actual path by \cref{lem:prefix-formula}. From a state $u$ we advance as follows.
\begin{itemize}
\item If at most $13r$ levels remain, or $\varsigma$ changes on the next $5r$ states, which the refined piece tells us, we take one direct step: one level of the oracle for both extremes, and $u\gets2(u-c-\delta(u))$.
\item Otherwise we query the jump index at $(u-2\varsigma(u),0)$ with $A$ the number of remaining levels. If it reaches layer $r$, we advance $r$ levels; the new state is the end vertex plus $2\varsigma(u)$, by \cref{lem:jumps}, and the cost and the new targets follow from the stored cost and from $o$.
\item If the query stops at layer $i$, we advance $i$ levels as above, find the threshold by binary search, and look up both extreme targets in its table. If they lie in the same cell, we advance $r$ more levels, computing the new state as $2^ru-o-\sum_{l<r}2^{r-l}\delta(u_l)$ with prefix sums of the offsets along the refined piece. Otherwise we take direct steps until the first split.
\end{itemize}
Every query that does not end in a split advances at least $r$ levels, which gives $O(k/r)$ queries. A direct step is taken either with at most $13r$ levels left, or within $5r$ states before a change of $\varsigma$. Since the ranks decrease along the path, $\varsigma$ changes at most once at each of the $O(q'+1)$ positions where it changes, so there are $O(q'r+r)$ direct steps. At the first split, we apply \cref{lem:consecutive} to the two anchored subintervals, which takes $\softO(z)$ time. From there on, no physical path is needed, since all remaining computations are static queries of $\phi_a$ with offsets that are already fixed.
\end{proof}

\subsection{Reading a band}

\begin{lemma}
\label{lem:read-band}
A large band computes its outgoing queue and its cost in $\softO((1+m+m')(1+k/r+q'r)+\gamma k)$ time, given the structures above.
\end{lemma}

\begin{proof}
We find $j_-$ and $j_+$ by binary search with the slow interface, comparing the merged entries $\pi(2j)-\pi(2j-2)$ with $\tau'/2$ and $\tau'$. By \cref{lem:recover-queue}, we must read $\pi(2j)$ for $j_0\le j\le j_+$, which are $O(1+m')$ rows in $O(1)$ generations (\cref{obs:generations}). In every positive generation, we evaluate the middle row with all active candidates, and recurse on the two halves with the candidates restricted by the minimizer of the middle row, which is valid because $\beta$ is nondecreasing. At one depth of the recursion the candidate ranges have disjoint interiors, so the candidates sum to $O(m+1+\text{number of rows})$ per depth. Generation zero uses the prefix sums of $Q$ directly. By \cref{lem:row}, the total time is as claimed. Finally, \cref{lem:recover-queue} gives the outgoing queue and the cost.
\end{proof}

\section{Running Time for Frequencies of Arbitrary Size}
\label{sec:unbounded-analysis}

We now prove \cref{thm:main}. At the start of every epoch, let $\nbar$ be the number of frequencies and set, rounding up,
\[
  d=\nbar^{0.009},\quad q=\nbar^{0.152},\quad q'=\nbar^{0.0045},\quad r=\nbar^{0.0015},\quad b=\nbar^{0.42},\quad \gamma=\nbar^{0.044},\quad \eta=\nbar^{0.10}.
\]
Then $k=2d+2\lambda+12=O(\nbar^{0.009})$. If $\nbar$ is smaller than a large enough constant, we run Huffman's algorithm after every update. If $\log u\le d$, then we use a single band that contains all frequencies, so its incoming queue is empty, and we process it with the algorithm of \cref{thm:bounded} during this epoch. Its cost per update is $O(\nbar^{3/4}\log^6(\nbar u))=O(\nbar^{0.81})$, and if $u\le\nbar^{O(1)}$ it is $O(\nbar^{3/4}\log^6\nbar)$ by \cref{thm:bounded}. Otherwise, the epoch has $q$ updates and is divided into short epochs of $q'$ updates.

The algorithm is correct: by \cref{lem:composition}, the costs of the bands add up to $\MinimumEncodedLength(A)$. Clean small bands are correct by \cref{lem:static-transfer}, dirty small bands are computed directly, and large bands are correct by \cref{lem:prefix-formula,lem:read-band}.

We now bound the running time. During an epoch, the current number of frequencies is $\Theta(\nbar)$. By \cref{lem:events-large},
\[
  \nu=O\big(q\nbar/b+\nbar^{0.17}q(b+q+1)\big)=O(\nbar^{0.742}),
\]
and by \cref{lem:bands}, the total size of the queues is
\[
  m_{\mathsf{all}}=O\big(1+\nbar/d+q^2+\nbar^{0.17}\big)=O(\nbar^{0.991}).
\]
The table below lists all costs per update, amortized over the epoch and up to factors polylogarithmic in $\nbar$, with their exponents. Work done at the start of an epoch is divided by $q$, and work done at the start of a short epoch is divided by $q'$.

\begin{center}
\renewcommand{\arraystretch}{1.25}
\begin{tabular}{lll}
\hline
Contribution & Cost per update & Exponent\\
\hline
Static indexes of clean small bands (\cref{lem:static-transfer}) & $\nbar d^4/q$ & $0.884$\\
Dirty small bands & $q\,\nbar^{0.83}+qd$ & $0.982$\\
Queues and number of bands (\cref{lem:bands}) & $m_{\mathsf{all}}$ & $0.991$\\
Oracles, envelopes, and threshold tables (\cref{lem:threshold-table}) & $\nbar\eta k^2r^2/q$ & $0.969$\\
Short references and jump index & $\nbar r^2/q'$ & $0.9985$\\
Pieces and point searches (\cref{lem:slow}) & $(\nu+\nbar^{0.17})\gamma k^3$ & $0.813$\\
Group tests (\cref{lem:retired}) & $(\nbar/\gamma+\nbar^{0.17})k^2$ & $0.974$\\
Retirement searches (\cref{lem:slow,lem:retire-search}) & $m_{\mathsf{all}}+(\nbar/\gamma)k^3q'$ & $0.991$\\
Cuts (\cref{lem:cut-count}) & $(\rho+\nu k)\gamma k^2$ & $0.983$\\
Reading the bands (\cref{lem:read-band}) & $m_{\mathsf{all}}(1+k/r+q'r)$ & $0.9985$\\
\hline
\end{tabular}
\end{center}

Here $\rho=O((\nbar/\eta+\nu k)k^2r^2+\nu kr^2q')=O(\nbar^{0.921})$ by \cref{lem:cut-count}. We check two entries in detail; the others are similar. For the last row,
\begin{align*}
  m_{\mathsf{all}}\Big(1+\frac kr+q'r\Big)
  &=\softO\big(\nbar^{0.991}\big)\cdot O\big(\nbar^{0.0075}+\nbar^{0.006}\big)
    && \why{$k/r=\softO(\nbar^{0.009-0.0015})$}\\
  &=\softO\big(\nbar^{0.9985}\big),
\end{align*}
and for the jump index, which is rebuilt every $q'$ updates in $\softO(\nbar r^2)$ time,
\begin{align*}
  \frac{\nbar r^2}{q'}
  &=\nbar^{1+0.003-0.0045}=\nbar^{0.9985}.
\end{align*}
The construction at the start of an epoch takes $\softO(\nbar^{1.121})$ time, dominated by the threshold tables, and it is paid by the $q$ updates of the previous epoch, as in the proof of \cref{thm:bounded}. When consecutive epochs use different algorithms, the shorter of the two epoch lengths is still $\Omega(\nbar^{0.152})$, so the same charging works. The largest exponent in the table is $0.9985$, which proves the first bound of \cref{thm:main}. If the frequencies are polynomially bounded, then $\log u\le d$ for every large enough $\nbar$, so every epoch uses the algorithm of \cref{thm:bounded}, which proves the second bound. \hfill$\square$

We made no attempt to optimize the exponent, and we believe that it can be improved considerably.

\section{Recovering the Codewords}
\label{sec:codewords}

So far our algorithm reports the optimal cost $\MinimumEncodedLength(A)$. In this section we show that it can also report the code itself. After every update, the algorithm fixes one optimal prefix-free code for the current multiset, and it can report the codeword of any character in this code. The code does not change between two updates, so all answers after one update are consistent.

\begin{theorem}
\label{thm:codewords}
The algorithm of \cref{thm:main} can additionally report, after every update and for any given character, its codeword $c$ in a fixed optimal prefix-free code for the current multiset, in $\softO(n^{0.991})+O(|c|)$ time per query. If the frequencies are polynomially bounded, a query takes $O(\log n)$ time. This does not change the amortized update time.
\end{theorem}

Recall that every character corresponds to one frequency $f_r$ of $A=(f_1,\dots,f_n)$, and that $r$ is its position in sorted order. Since $i$ often denotes a level in this section, we index frequencies by $r$. If $n\le1$, the single codeword is empty, so we assume $n\ge2$.

\subsection{Canonical codes}

Both of our algorithms first compute codeword lengths and then turn them into codewords in a standard way. Let $d_1,\dots,d_n$ be the lengths of an optimal prefix-free code such that $d_r$ is nonincreasing in $r$, that is, larger frequencies get shorter codewords. For every $r$, let
\[
  a_r=\sum_{r'=r+1}^{n}2^{\,d_r-d_{r'}}.
\]
The \emph{canonical} codeword of $f_r$ is the binary representation of $a_r$, written with exactly $d_r$ bits (with leading zeros). In other words, we order the frequencies from the largest to the smallest, and each $f_r$ receives the interval of length $2^{-d_r}$ inside $[0,1)$ that starts at $a_r2^{-d_r}$, right after the intervals of $f_n,\dots,f_{r+1}$.

\begin{lemma}
\label{lem:canonical}
These codewords are well defined, have lengths $d_1,\dots,d_n$, and form an optimal prefix-free code.
\end{lemma}

\begin{proof}
Every $r'>r$ has $d_{r'}\le d_r$, so $a_r$ is an integer. By Kraft's inequality~\cite{kraft1949,mcmillan1956}, $a_r2^{-d_r}+2^{-d_r}\le\sum_{r'}2^{-d_{r'}}\le1$, so $a_r<2^{d_r}$ and $d_r$ bits suffice. A binary word $c$ of length $d$ corresponds to the interval of numbers in $[0,1)$ whose first $d$ bits are $c$, and extending $c$ shrinks this interval. If the codeword of one frequency were a prefix of another, their intervals would overlap. But the intervals were laid out one after another, so they are disjoint. The lengths are those of an optimal code, so the code is optimal.
\end{proof}

\subsection{Polynomially bounded frequencies}

In this case all frequencies lie in a single band, which is handled by the algorithm of \cref{thm:bounded}. Consider an update in an epoch with $\nbar\ge n_*$, after the pieces $\Pi_0,\dots,\Pi_{k-1}$ have been built. The answer $\sigma_{k-1}(2n-2)$ is the cost of one particular set of coins, which we unfold level by level. Let $t_{k-1}=2n-2$, and for $i=k-1,k-2,\dots,0$ let
\[
  p_i=p(t_i),\qquad j_i=t_i-p_i,\qquad t_{i-1}=2p_i,
\]
where $p(\cdot)$ is the number of packages in a prefix of $M_i$, as in \cref{obs:split}. In words: the top prefix uses the $j_{k-1}$ smallest frequencies as fresh coins at level $k-1$, and $p_{k-1}$ packages, which stand for the first $2p_{k-1}$ entries of $M_{k-2}$; these in turn use the $j_{k-2}$ smallest frequencies at level $k-2$, and so on. Since $M_{-1}$ is empty, $t_{-1}=0$.

\begin{lemma}
\label{lem:lengths}
For $1\le r\le n$, let $d_r=|\{i:\ r\le j_i\}|$ be the number of levels at which $f_r$ is among the fresh coins used. Then $d_1,\dots,d_n$ are the codeword lengths of an optimal prefix-free code for $A$, and $d_r$ is nonincreasing in $r$.
\end{lemma}

\begin{proof}
Let $S$ be the set that contains, for every level $i$, the level-$i$ coins of $f_1,\dots,f_{j_i}$. The frequency $f_r$ has exactly $d_r$ coins in $S$. By \cref{obs:split}, for every level $i\ge0$,
\[
  \sigma_i(t_i)=\sigma_{i-1}(t_{i-1})+\low_{j_i}(A)
  \qquad\text{and}\qquad
  t_i\,2^i=t_{i-1}\,2^{i-1}+j_i\,2^i,
\]
where the second identity is $t_i=p_i+j_i$ multiplied by $2^i$, together with $t_{i-1}=2p_i$. Summing both identities over $i=0,\dots,k-1$, and using $t_{-1}=0$ and $\sigma_{-1}(0)=0$, we get
\begin{align*}
  \cost(S)
  &=\sum_{i=0}^{k-1}\low_{j_i}(A)=\sigma_{k-1}(2n-2)=\MinimumEncodedLength(A),
    && \why{\cref{cor:answer}}\\
  \width(S)
  &=\sum_{i=0}^{k-1}j_i\,2^i=(2n-2)\,2^{k-1}=(n-1)\,2^k.
\end{align*}
Since $f_r$ contributes $f_r\,d_r$ to the cost of $S$, we have $\sum_rf_r\,d_r=\MinimumEncodedLength(A)$. Since $S$ has width exactly $(n-1)2^k$, the second half of the proof of \cref{lem:coins} shows that $\sum_r2^{-d_r}\le1$ and $d_r\ge1$. By~\eqref{eq:kraft}, some prefix-free code has these lengths, and its encoded length is $\MinimumEncodedLength(A)$, so it is optimal. Clearly $d_r$ is nonincreasing in $r$.
\end{proof}

The length $d_r$ is a step function of $r$ with at most $k$ steps, at the values $j_0,\dots,j_{k-1}$. So the $k$ numbers $j_i$ describe all codeword lengths at once.

\begin{lemma}
\label{lem:codeword-query}
After $O(k^2\log^2 n)$ extra work per update, the codeword of any given character can be reported in $O(k+\log n)$ time.
\end{lemma}

\begin{proof}
After every update, we compute $p_i$, $j_i$ and $t_{i-1}$ for $i=k-1,\dots,0$. Each $p_i$ is found with \cref{obs:find-p}, using $\Pi_{i-1}$, in $O(k\log^2n)$ time, as in \cref{lem:eval}. This takes $O(k^2\log^2n)$ time in total. Then we sort the values $j_i$ in decreasing order, $j_{(1)}\ge j_{(2)}\ge\dots\ge j_{(k)}$, and set $j_{(0)}=n$ and $j_{(k+1)}=0$. All indices $r$ in the range $(j_{(c+1)},j_{(c)}]$ have the same length $d_r=c$. For every $c$ we store the contribution $(j_{(c)}-j_{(c+1)})\,2^{k-c}$ of the whole range, and the prefix sums of these contributions over $c$.

To answer a query for a character, we find the index $r$ of its frequency in $O(\log n)$ time by \cref{lem:access}. A binary search over the $j_{(c)}$ gives the range $c$ that contains $r$, so $d_r=c$. The indices $r'>r$ consist of all ranges with lengths smaller than $c$ and the $j_{(c)}-r$ indices of the same range that are larger than $r$. Therefore
\[
  a_r\,2^{k-c}=\Big(\sum_{c'<c}(j_{(c')}-j_{(c'+1)})\,2^{k-c'}\Big)+\big(j_{(c)}-r\big)\,2^{k-c},
\]
which takes $O(1)$ time from the stored sums. Writing $a_r$ with $c\le k$ bits takes $O(k)$ time.
\end{proof}

\subsection{Depths as a path in the sorted list}

For frequencies of arbitrary size, codewords can be as long as $n-1$, and we use a different description of the depths. Run Huffman's algorithm on $A$ with the tie rule of \cref{sec:value-bands}, and let $Z$ be the sorted list of all its $2n-1$ entries, frequencies and merged entries, where a frequency comes before a merged entry of equal value, and merged entries of equal value come in the order of their creation. This is the list of \cref{sec:prefix-paths} for the whole multiset, viewed as a single band with an empty incoming queue. As there, let $\chi(t)$ be twice the number of merged entries among the first $t$ entries of $Z$, and recall that the $p$th merged entry has the entries $2p-1$ and $2p$ of $Z$ as its children. Let
\[
  t_0=2n-2\qquad\text{and}\qquad t_{j+1}=\chi(t_j)\quad\text{for }j\ge0.
\]

\begin{lemma}[Depth path]
\label{lem:depth-path}
In the Huffman tree in which the $p$th merged entry has the entries $2p-1$ and $2p$ of $Z$ as children, the entries of depth larger than $j$ are exactly the first $t_j$ entries of $Z$, for every $j\ge0$. In particular, the entry at position $\rho$ of $Z$ has depth $|\{j\ge0:\ t_j\ge\rho\}|$, and the depths of the frequencies are nonincreasing in $r$.
\end{lemma}

\begin{proof}
This tree is the one built by Huffman's algorithm when it always merges the first two remaining entries of $Z$, so it is optimal. We prove the claim by induction on $j$. For $j=0$, the entries of positive depth are all entries but the root, which is the last entry of $Z$. Suppose the claim holds for $j$. The entries of depth larger than $j+1$ are the children of the merged entries of depth larger than $j$, which are the merged entries among the first $t_j$ entries of $Z$. Merged entries appear in $Z$ in the order in which they are created, so these are the first $t_{j+1}/2$ merged entries, and their children are the first $t_{j+1}$ entries of $Z$. The last claim holds because frequencies appear in $Z$ in sorted order.
\end{proof}

Other ways of breaking ties among merged entries of equal value may give other depths, as the example after \cref{lem:forest-ties} shows, so the tie rule is part of the definition. We fix the canonical code of the depths of \cref{lem:depth-path}. By \cref{lem:canonical}, it suffices to compute $d_r$ and $a_r$ for the queried frequency $f_r$.

\subsection{Two depths at every threshold}

The path $t_0,t_1,\dots$ can have $n-1$ steps. We now show that its passage through every threshold $\tau$ of \cref{sec:value-bands} is described by two numbers. Recall that the entries of $Z$ smaller than $\tau$ are the first $c_A(\tau)+c_H(\tau)$ entries, and that the first $2c_H(\tau)$ of them are the children of the merges below $\tau$, so the queue $Q(\tau)$ consists of the entries at the positions $2c_H(\tau)+1,\dots,c_A(\tau)+c_H(\tau)$. Let $j^*(\tau)$ be the first $j$ with $t_j\le c_A(\tau)+c_H(\tau)$, and let $\kappa(\tau)=t_{j^*(\tau)}-2c_H(\tau)$.

\begin{lemma}[Two depths]
\label{lem:two-depths}
We have $0\le\kappa(\tau)\le m(\tau)$. The $\kappa(\tau)$ smallest entries of $Q(\tau)$ have depth $j^*(\tau)+1$, and all other entries of $Q(\tau)$ have depth $j^*(\tau)$. Consequently, the frequencies that are at least $\tau$ satisfy
\[
  \sum_{f_r\ge\tau}2^{-d_r}=1-\big(2m(\tau)-\kappa(\tau)\big)\,2^{-j^*(\tau)-1}.
\]
\end{lemma}

\begin{proof}
Write $j^*=j^*(\tau)$. If $j^*>0$, then $t_{j^*-1}$ is larger than the number of entries below $\tau$, so the prefix of length $t_{j^*-1}$ contains all $c_H(\tau)$ merged entries below $\tau$, and $t_{j^*}\ge2c_H(\tau)$; if $j^*=0$, then $t_0=2n-2\ge2c_H(\tau)$ as well. The prefix of length $t_{j^*}$ contains only entries below $\tau$, hence at most $c_H(\tau)$ merged entries, so $t_{j^*+1}\le2c_H(\tau)$. By \cref{lem:depth-path}, an entry of $Q(\tau)$ at position $2c_H(\tau)+\rho$ is counted by every $t_j$ with $j<j^*$, by $t_{j^*}$ if and only if $\rho\le\kappa(\tau)$, and by no later $t_j$. This proves the claim about the depths.

Every frequency smaller than $\tau$ lies in the subtree of exactly one entry of $Q(\tau)$, and the sum of $2^{-d}$ over the leaves of a subtree whose root has depth $D$ is $2^{-D}$. The sum over all frequencies is $1$. Therefore the frequencies that are at least $\tau$ contribute
\[
  1-\sum_{e\in Q(\tau)}2^{-\mathrm{depth}(e)}=1-\big(m(\tau)-\kappa(\tau)\big)2^{-j^*}-\kappa(\tau)\,2^{-j^*-1}. \qedhere
\]
\end{proof}

\subsection{Computing the crossings}

After every update, we compute $j^*(\tau)$ and $\kappa(\tau)$ for all thresholds, from the top to the bottom. At the highest threshold, $Q$ contains only the root, so $j^*=0$ and $\kappa=0$. Now consider a band $[\tau,\tau')$ whose values at $\tau'$ are known. Its local list $Z_B$ consists of the incoming queue $Q=Q(\tau)$, its frequencies, and its merged entries, as in \cref{sec:prefix-paths}, and its local map $\chi_B$ satisfies
\[
  \chi(t)=2c_H(\tau)+\chi_B\big(t-2c_H(\tau)\big)
\]
for every global position $t$ in the range of the band. So the path enters the band at the local rank $2j_++\kappa(\tau')$, where $j_+$ is the number of merges of the band, and it follows the local path from there until it reaches a rank of at most $m=|Q|$. Hence
\begin{equation}
\label{eq:crossing}
  j^*(\tau)=j^*(\tau')+\mathsf{gen}\big(2j_++\kappa(\tau')\big),\qquad
  \kappa(\tau)=\beta\big(2j_++\kappa(\tau')\big),
\end{equation}
where $\mathsf{gen}$ and $\beta$ are the generation and the base rank of \cref{sec:prefix-paths}. If $m=0$, there are no frequencies below $\tau$ and we stop.

So every band has to evaluate one more rank. A large band evaluates the formula~\eqref{eq:prefix-formula} at this rank with \cref{lem:row}, which returns its base rank $\beta$: the smallest minimizing $\kappa$ if the endpoint is free, by \cref{lem:prefix-formula}, and the stored base rank of the endpoint if it is fixed; the generation is known from the generation intervals. A band that is processed directly simply follows its local path. For a clean small band, we use the static formula.

\begin{lemma}
\label{lem:clean-crossing}
For a clean small band, let $j''=j_++\kappa(\tau')/2$, and let $z$ be the second coordinate of the lexicographic minimum in \cref{lem:forest-formula} for $j''$. Then
\[
  z=m\cdot\big(j^*(\tau)-j^*(\tau')\big)+\kappa(\tau).
\]
Since $0\le\kappa(\tau)\le m$, this determines $j^*(\tau)$ and $\kappa(\tau)$, up to replacing $\kappa(\tau)=m$ by $\kappa(\tau)=0$ and $j^*(\tau)$ by $j^*(\tau)+1$, which describes the same depths.
\end{lemma}

\begin{proof}
The first $2j''$ entries of $Z_B$ are the children of the first $j''$ merges of the band, where we continue the merges of the band beyond $j_+$ by pairing up the smallest entries of $Q(\tau')$. In the forest $F$ of these $j''$ merges, the local path from $2j''$ describes the depths as in \cref{lem:depth-path}. So an entry $e$ of $Q$ has depth $\mathrm{depth}(e)-j^*(\tau')$ in $F$, where $\mathrm{depth}(e)$ is its depth in the whole tree, and by \cref{lem:two-depths} the sum of these depths is $m(j^*(\tau)-j^*(\tau'))+\kappa(\tau)$.

It remains to show that $F$ minimizes the pair (cost, sum of the depths of $Q$) lexicographically, so that this sum is $z$. By \cref{lem:forest-ties}, the run of the merges that breaks ties as in \cref{sec:static-bands} has this property. By \cref{obs:run-order}, this run merges at every step the first two remaining entries of $Z_B$, where leaves come before merged entries of equal value and merged entries of equal value come in the order of their creation. This is also the order of our run of Huffman's algorithm restricted to the band, with the tie rule of \cref{sec:value-bands}, so the two runs perform the same merges, and $F$ is the forest of our run.
\end{proof}

The value $z$ for one row costs $\softO(1+m)$ time with the index of \cref{lem:static-transfer}: the depth window of the anchor grows by at most one more level, since the merges after $j_+$ only pair up entries of $Q(\tau')$.

\subsection{Answering a query}

\begin{lemma}
\label{lem:codeword-general}
Given the crossings, the codeword of $f_r$ can be reported in $\softO(n^{0.991})+O(d_r)$ time.
\end{lemma}

\begin{proof}
Find the band $[\tau,\tau')$ that contains $f_r$, and let $j^*=j^*(\tau')$, $\kappa=\kappa(\tau')$ and $m'=m(\tau')$. Starting from the local rank $2j_++\kappa$, we follow the local path of the band, and let $u_0,u_1,\dots$ be its ranks. By \cref{lem:depth-path}, every rank $u_i$ is the global position $2c_H(\tau)+u_i$, and $f_r$ is counted by every $t_j$ with $j<j^*$. So if $\rho$ is the local position of $f_r$ and $s=|\{i:u_i\ge\rho\}|$, then $d_r=j^*+s$. For a large band, $s$ is at most its height $k=\softO(\nbar^{0.009})$, and every step uses the slow interface of \cref{lem:slow}, for $\softO(\gamma k^2)$ time in total. For a small band, we run its merges on its stored incoming queue in $O(m+|W|)$ time, which is $\softO(n^{0.991})$ by \cref{lem:bands}.

The frequencies larger than $f_r$ are those at least $\tau'$ and those of the band at positions after $\rho$. For the former we use \cref{lem:two-depths}. For the latter, let $\lambda_i$ be the number of frequencies of the band after position $\rho$ among the first $u_i$ local entries, and $\lambda_{-1}$ their total number; then exactly $\lambda_{i-1}-\lambda_i$ of them have depth $j^*+i$. Multiplying by $2^{d_r}$, we get
\begin{align*}
  a_r
  &=2^{d_r}\Big(1-\big(2m'-\kappa\big)2^{-j^*-1}\Big)+\sum_{i=0}^{s}\big(\lambda_{i-1}-\lambda_i\big)\,2^{d_r-j^*-i}
    && \why{\cref{lem:two-depths}}\\
  &=2^{d_r}-\big(2m'-\kappa\big)\,2^{s-1}+\sum_{i=0}^{s}\big(\lambda_{i-1}-\lambda_i\big)\,2^{s-i}.
    && \why{$d_r=j^*+s$}
\end{align*}
The last two terms are integers smaller than $2^{s+\log n+2}$. So the binary representation of $a_r$ consists of a run of ones followed by the binary representation of an integer with $O(s+\log n)$ bits, which we compute directly. Writing the $d_r$ bits takes $O(d_r)$ time.
\end{proof}

\begin{proof}[Proof of \cref{thm:codewords}]
For polynomially bounded frequencies, \cref{lem:lengths,lem:canonical,lem:codeword-query} give an optimal code that only changes when $A$ changes, and a query takes $O(k+\log n)=O(\log n)$ time; the extra work per update is $O(\log^4n)$. Otherwise, we fix the canonical code of the depths of \cref{lem:depth-path}, which is optimal by \cref{lem:canonical}. After every update, we compute the crossings with~\eqref{eq:crossing} and \cref{lem:clean-crossing}. This adds one rank per band, which costs no more than the bands already cost in \cref{sec:unbounded-analysis}. A query takes $\softO(n^{0.991})+O(d_r)$ time by \cref{lem:codeword-general}.
\end{proof}

\section*{AI methodology}

This paper is the result of more than a year of persistent effort. The authors first came across the problem through the celebrated paper of Knuth on dynamic Huffman coding~\cite{knuth1985dynamic}. In the early meetings, they were able to design algorithms with sublinear update time for special cases: when the height of the optimal tree is either very small or very large. At that point, the authors shifted to a different project, whose focus was on designing \MPC algorithms for Huffman coding~\cite{seddighin2026mpc}. Without using AI, they were able to devise Kraft decomposition techniques and to observe layered convexity, which led to an efficient \MPC algorithm. After wrapping up that project, the authors noticed that the newly devised techniques are useful for the dynamic Huffman coding problem as well. In particular, they showed that a truly sublinear update time is possible as long as the largest frequency is bounded by a particular polynomial in $n$ of degree larger than one. The new focus was then to generalize this bound to any polynomial, which became the subject of the authors' collaboration with AI (Astra~6.3) and led to the algorithm for polynomially bounded frequencies. Combining this algorithm with the authors' earlier observations for trees of large height then settled the problem completely. Claude was also used to double-check the ideas and to improve the presentation.

\FloatBarrier
\bibliographystyle{plainnat}
\bibliography{references}

\end{document}